\documentclass[a4paper,11pt]{article}
\pdfoutput=1

\usepackage{subcaption}
\usepackage{booktabs}
\usepackage{pgfplots}
\usetikzlibrary{arrows.meta}
\usepackage{jheppub}
\usepackage{etoolbox}
\usepackage{cleveref}

\newcommand{\tightcdots}{\mathinner{\cdotp\mkern-2mu\cdotp\mkern-2mu\cdotp}}

\newcommand{\continuedots}[1]{\tikz[baseline=(dots.base)]{
    \node[inner sep=0pt] (dots) {$\dots$};

    \coordinate[overlay] (base)
      at ([xshift=1em,yshift=1.2ex]dots.north east);

    \coordinate[overlay] (tail)
      at ([xshift=-8pt,yshift=7pt]base);

    \node[overlay,anchor=south west] (ref)
      at ([xshift=-1pt,yshift=-4pt]tail)
      {$\scriptstyle\eqref{#1}$};

    \draw[overlay,->,thin,shorten >=1pt]
      (tail) to[out=210,in=60]
      ([xshift=0pt,yshift=3pt]dots.north);
  }}

\newcommand{\continuedotsbelow}[1]{\tikz[baseline=(dots.base)]{
    \node[inner sep=0pt] (dots) {$\dots$};

    \coordinate[overlay] (base)
      at ([xshift=-1em,yshift=-1.2ex]dots.south west);

    \coordinate[overlay] (tail)
      at ([xshift=8pt,yshift=-7pt]base);

    \node[overlay,anchor=north east] (ref)
      at ([xshift=1pt,yshift=4pt]tail)
      {$\scriptstyle\eqref{#1}$};

    \draw[overlay,->,thin,shorten >=1pt]
      (tail) to[out=30,in=240]
      ([xshift=0pt,yshift=-3pt]dots.south);
  }}

\newcommand{\cO}{\mathcal{O}}
\newcommand{\cD}{\mathcal{D}}
\newcommand{\R}{R}
\newcommand{\cL}{\mathcal{L}}
\newcommand{\cJ}{\mathcal{J}}
\newcommand{\cT}{\mathcal{T}}
\newcommand{\rd}{\mathrm{d}}
\newcommand{\nn}{\nonumber}

\newcommand{\eps}{\varepsilon}

\newcommand{\Sint}{S_{\rm int}}
\newcommand{\Skin}{S_{\rm kin}}
\newcommand{\Ss}{S_{\rm int}^{(\rm s)}}
\newcommand{\Sh}{S_{\rm int}^{(\rm h)}}
\newcommand{\vev}[1]{\left\langle #1 \right\rangle}
\newcommand{\phib}{\bar\phi}

\newcommand{\cOPE}{C}
\DeclareMathSymbol{\smin}{\mathord}{AMSa}{"39}

\definecolor{hardcol}{RGB}{49,102,159}
\definecolor{softcol}{RGB}{176,72,66}
\definecolor{insertionblue}{RGB}{0,155,220}
\newcommand{\colorbrace}[3]{{\color{#1}\underbrace{\color{black}#2}_{\text{#3}}}}

\makeatletter
\let\jheptableofcontents\tableofcontents
\renewcommand{\tableofcontents}{\begingroup
  \patchcmd{\l@section}{\addvspace{1.0em \@plus\p@}}{\addvspace{1em}}{}{}
  \renewcommand{\baselinestretch}{1}
  \normalsize
  \jheptableofcontents
  \endgroup
}
\makeatother

\crefname{figure}{Fig.}{Figs.}
\crefname{equation}{Eq.}{Eqs.}
\crefname{section}{Sec.}{Sections}

\newcommand{\graphscale}{0.8}
\newcommand{\graphscaleGenk}{1.3}
\newcommand{\graphscaleEFT}{1.3}

\newcommand{\tgraph}[1]{\vcenter{\hbox{\scalebox{\graphscale}{\includegraphics{figures/two-point-phi-#1.pdf}}}}}
\newcommand{\dgraph}[1]{\vcenter{\hbox{\scalebox{\graphscale}{\includegraphics{figures/two-point-phi2-#1.pdf}}}}}
\newcommand{\dgraphcd}[1]{\vcenter{\hbox{\scalebox{1.2}{\includegraphics{figures/two-point-phi2-#1.pdf}}}}}
\newcommand{\cdgraph}[1]{\vcenter{\hbox{\scalebox{\graphscale}{\includegraphics{figures/form-factor-112-#1.pdf}}}}}
\newcommand{\cdgraphPerms}[1]{\vcenter{\hbox{\scalebox{1.2}{\includegraphics{figures/form-factor-112-#1.pdf}}}}}
\newcommand{\cdtwograph}[1]{\vcenter{\hbox{\scalebox{\graphscale}{\includegraphics{figures/form-factor-121-#1.pdf}}}}}
\newcommand{\ddgraph}[1]{\vcenter{\hbox{\scalebox{\graphscale}{\includegraphics{figures/form-factor-222-#1.pdf}}}}}

\newcommand{\Genkgraph}[1]{\vcenter{\hbox{\scalebox{\graphscaleGenk}{\includegraphics{figures/general-k-#1.pdf}}}}}

\newcommand{\EFTgraph}[1]{\vcenter{\hbox{\scalebox{\graphscaleEFT}{\includegraphics{figures/eft-#1.pdf}}}}}

\newcommand{\OPEgraph}[1]{\vcenter{\hbox{\scalebox{\graphscaleEFT}{\includegraphics{figures/momentum-#1.pdf}}}}}

\newcommand{\OPEposgraph}[1]{\vcenter{\hbox{\scalebox{\graphscaleEFT}{\includegraphics{figures/position-#1.pdf}}}}}

\title{Operator product expansion in perturbative CFTs from EFT matching}

\preprint{UUITP-34/26}

\author[1]{Ludvig Chen,}
\author[1]{Maria Derda,}
\author[2,3]{Jasper Roosmale Nepveu,}
\author[1,2,3,4]{Chia-Hsien Shen}
\affiliation[1]{Department of Physics and Astronomy, Uppsala University,
Box 516, SE-751 20 Uppsala, Sweden}
\affiliation[2]{Department of Physics and Center for Theoretical Physics, National Taiwan University, Taipei 10617, Taiwan}
\affiliation[3]{Max Planck-IAS-NTU Center for Particle Physics, Cosmology and Geometry, Taipei 10617, Taiwan}
\affiliation[4]{Physics Division, National Center for Theoretical Sciences, Taipei 10617, Taiwan}

\emailAdd{ludvig.chen@physics.uu.se}
\emailAdd{maria.derda@physics.uu.se}
\emailAdd{jasperrn@ntu.edu.tw}
\emailAdd{chshen@phys.ntu.edu.tw}

\abstract{
The operator product expansion (OPE) is a fundamental tool in quantum field theory that reduces the product of operators at short distances to a tower of local operators. In conformal field theory (CFT), the OPE coefficients and scaling dimensions form the CFT data that determine all correlation functions. We adapt an algorithm to compute OPE coefficients based on effective field theory matching, thereby establishing a systematic framework for their perturbative calculation in Euclidean CFTs. Using the method of regions, we show that the OPE coefficients to all orders are determined by propagator-type integrals only---the same family of integrals as for scaling dimensions. They therefore inherit intriguing number-theoretic properties of these integrals, such as cross-$\varepsilon$-order relations among different multiple zeta values. We apply our approach to the $\varepsilon$-expansion of the Ising CFT in $d=4-\varepsilon$ dimensions and more general Wilson--Fisher CFTs, obtaining a large set of new results. In particular, we extend the state of the art for the OPE coefficient $C_{\phi^2\phi^2\phi^2}$ by five loop orders to $\varepsilon^6$, and obtain analytic expressions for the OPE coefficients involving twist-two operators with arbitrary spin at $\varepsilon^3$ and for any three $\phi^k$-type operators up to $\varepsilon^2$. Our method simultaneously determines $L$-loop anomalous dimensions from $(L-1)$-loop propagator integrals, which we use to infer the five-loop anomalous dimensions of twist-two operators with arbitrary spin in the Ising CFT, as well as the Regge intercept at order $\varepsilon^5$. Our framework and results provide benchmarks to stimulate further development of complementary approaches, such as the numerical conformal bootstrap, semiclassical methods, and large-spin perturbation theory.}

\begin{document}
\maketitle
\flushbottom
\newpage

\section{Introduction and summary}

The computation of observables in quantum field theory
simplifies in the presence of a hierarchy of scales.
For instance, the high-energy degrees of freedom of heavy particles can be integrated out
at lower energies~\cite{Appelquist:1974tg}, leading to an effective field theory (EFT) with an infinite set of operators and their Wilson coefficients.
Similarly, the operator product expansion (OPE) factorizes short-distance and long-distance physics into OPE coefficients and matrix elements of local operators~\cite{Wilson:1969zs,Zimmermann:1972tv,Wilson:1972ee}; schematically
\begin{equation}\label{ref-001}
	\cO_i(x)\,\cO_j(y)	\, \xrightarrow{\; x\to y \;} \ \sum_k \tilde C_{ij}{}^k(x-y) \, \cO_k(y)\,.
\end{equation}
In such scenarios, the method of regions~\cite{Smirnov:1990rz,Beneke:1997zp,Smirnov:2002pj}
provides a consistent framework to separate the qualitatively different contributions of the different regimes, while simplifying the integrals that need to be calculated.

An important example of the OPE arises in the context of deep-inelastic scattering
in quantum chromodynamics (QCD), in which it factorizes perturbatively calculable coefficient functions
from non-perturbative parton distribution functions~\cite{Collins:1989gx}.
The relevant OPE is that of two electromagnetic currents into twist-two operators of arbitrary spin $\ell$,
 whose anomalous dimensions determine the scale dependence of parton distribution functions~\cite{Gribov:1972ri,Altarelli:1977zs,Dokshitzer:1977sg}.
Even though these OPE coefficients~\cite{Vermaseren:2005qc} and anomalous dimensions~\cite{Moch:2004pa,Vogt:2004mw}
were determined at three loops
more than 20 years ago, the phenomenologically relevant four-loop results are still incomplete.
At four loops,
the OPE coefficients have been computed for low spins~\cite{Moch:2022frw} and in the limit of a large number of flavors~\cite{Basdew-Sharma:2022vya}, while arbitrary-$\ell$ results exist for the anomalous dimensions of non-singlet (in quark flavor) twist-two operators~\cite{Gehrmann:2026qbl} and for one entry in the mixing matrix of the singlet operators~\cite{Gehrmann:2026dai}, with partial results for the remaining entries~\cite{Falcioni:2025hfz}.

The OPE plays an even more prominent role in conformal field theory (CFT), where it is
scheme independent and convergent~\cite{Pappadopulo:2012jk}.\footnote{OPE convergence has been established for unitary CFTs, while we will work with
Wilson--Fisher CFTs in non-integer dimensions, which are non-unitary~\cite{Hogervorst:2014rta,Hogervorst:2015akt}.
Our calculation concerns individual OPE coefficients in perturbation theory and does not rely on convergence of the full expansion.
}
Moreover, by repeated use of the OPE, any $n$-point function can be expressed in terms of only two- and three-point functions. In this way, a CFT is completely determined by
the OPE coefficients and its
spectrum (i.e.~scaling dimensions and spins), together called the \emph{CFT data}.
A celebrated way to leverage the constraining power of the OPE is through the conformal bootstrap~\cite{Rattazzi:2008pe,Poland:2018epd,Rychkov:2023wsd},
leading to predictions for CFT data at extreme precision, e.g.\ for $\phi^4$ Wilson--Fisher CFTs in three dimensions~\cite{Kos:2016ysd,Simmons-Duffin:2016wlq,Chester:2019ifh,Chester:2020iyt,Chang:2024whx}, which are the theories of interest to the present work.
Other non-perturbative methods for determining OPE coefficients
include the fuzzy-sphere regularization~\cite{Zhu:2022gjc,Hu:2023xak,Dey:2026cso,Fardelli:2026zas,Fitzpatrick:2026ldc}
and Monte Carlo
simulations~\cite{Caselle:2015csa,Hasenbusch:2017yxr,Hasenbusch:2020yhw,Ayyar:2023wub}.

Besides these approaches, OPE coefficients can be computed analytically when expanded in powers of a small variable.
The resulting expressions
can be compared with the bootstrap after appropriate resummation.
An important method is the $\eps$-expansion by Wilson and Fisher~\cite{Wilson:1971dc,Wilson:1973jj}, which
	treats the theory perturbatively in $d=4-\eps$ dimensions, enabling direct diagrammatic calculations, or analytic bootstrap methods~\cite{Alday:2015ewa,Gopakumar:2016wkt,Gopakumar:2016cpb,Dey:2016mcs,Dey:2017oim,Carmi:2020ekr} (see~\cite{Bissi:2022mrs} for a review),
	strengthened by the large-spin perturbation theory~\cite{Alday:2015eya,Alday:2016njk,Alday:2016jfr,Alday:2017zzv,Henriksson:2018myn} and the Lorentzian inversion
	 formula~\cite{Caron-Huot:2017vep}.
In an alternative approach, a subset of OPE coefficients can be extracted from renormalization-group equations, either perturbatively~\cite{Cardy:1996xt,Codello:2017hhh,Pagani:2020ejb} or numerically within the functional renormalization group approach~\cite{Rose:2021zdk}.
Other expansions, such as the large-$n$ expansion in the $O(n)$ model~\cite{Lang:1991kp,Lang:1993ct,Petkou:1994ad,Dey:2016mcs,Goykhman:2019kcj,Alday:2019clp,Bertucci:2022ptt} or semiclassical expansions at large multiplicity~\cite{Cuomo:2020rgt,Cuomo:2021ygt,Badel:2022fya}, can provide complementary insight into OPE coefficients and other CFT data.

\definecolor{loopcol}{RGB}{49,102,159}
\definecolor{spincol}{RGB}{34,134,126}
\definecolor{chargecol}{RGB}{175,117,37}
\definecolor{theorycol}{RGB}{133,91,151}

\begin{figure}[t]
    \centering
    \begin{tikzpicture}[
        objective/.style={
            rounded corners=2.5mm,
            draw=#1,
            fill=#1!10,
            line width=0.8pt,
            font=\normalfont\small,
            align=center,
            text width=42mm,
            minimum width=46mm,
            minimum height=16mm,
            inner xsep=2mm,
            inner ysep=1mm,
            outer sep=0pt
        }
    ]

    \pgfmathsetlengthmacro{\boxX}{min(5.3cm,0.5*\textwidth-26mm)}

    \node[align=center,font=\normalfont\normalsize,inner sep=1.5mm]
        (center) at (0,0.5)
        {\textbf{Perturbative OPE}\\ $\varepsilon$-expansion};

    \node[objective=loopcol] (loop) at (-\boxX,10mm) {\textcolor{loopcol}{\textbf{High loop order}}\\
        $\varepsilon^0,\ldots,\varepsilon^6$, Sec.~\ref{ref-081}
    };

    \node[objective=spincol] (spin) at (\boxX,10mm) {\textcolor{spincol}{\textbf{Arbitrary spin}}\\
        $\phi\, \partial_{\mu_1}\! \tightcdots \partial_{\mu_\ell}\phi$\,, Sec.~\ref{ref-109}
    };

    \node[objective=chargecol] (charge) at (-\boxX,-10mm) {\textcolor{chargecol}{\textbf{Arbitrary multiplicity}}\\
        $\langle\phi^{i}\phi^{j}\phi^{k}\rangle$\,, Secs.~\ref{ref-096}\,\&\,\ref{ref-140}
    };

    \node[objective=theorycol] (theory) at (\boxX,-10mm) {\textcolor{theorycol}{\textbf{Arbitrary symmetries}}\\
        $\lambda^{abcd}\phi^a\phi^b\phi^c\phi^d$\,, Sec.~\ref{ref-127}
    };

    \node[objective=gray,fill=black!3,line width=0.55pt,
          text width=36mm,minimum width=40mm,minimum height=11mm,
          font=\normalfont\footnotesize] (scaling) at (0,-1.2) {\textbf{Scaling dimensions}\\
        Sec.~\ref{ref-119}
    };

    \end{tikzpicture}
    \caption{Applications of our perturbative OPE framework in the $\eps$-expansion.}
    \label{ref-002}
\end{figure}
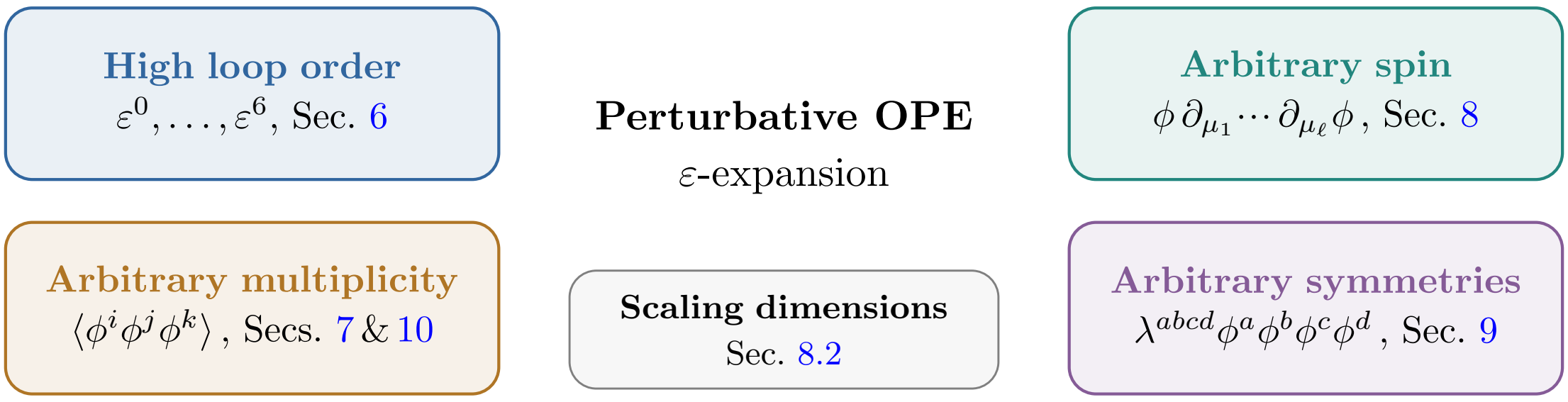

In this paper, we consider the diagrammatic calculation of OPE coefficients in Euclidean Wilson--Fisher CFTs in $d=4-\eps$ dimensions using the method of regions.
Despite well-established perturbative
techniques~\cite{Chetyrkin:1982zq,Chetyrkin:1983qlc,Tkachov:1983st,Gorishnii:1983su,Gorishnii:1986gn,LlewellynSmith:1987jx,Gorishnii:1989dd,Pivovarov:1991du}---ours closely resembles that of Ref.~\cite{Gorishnii:1983su}---a systematic determination of multiloop OPE coefficients for a broad class of operators remains lacking in CFT.
This is in sharp contrast with the perturbative calculation of scaling dimensions,
for which the state of the art in $\phi^4$ theories reaches high loop orders, e.g.~for the leading scalar operators~\cite{Bednyakov:2021ojn,Schnetz:2022nsc},
leading-twist operators~\cite{Derkachov:1997pf,Manashov:2017xtt,Henriksson:2018myn},
and for a larger part of the spectrum~\cite{Henriksson:2025hwi,Henriksson:2025vyi}. For instance, the scaling dimension of $\phi^2$ in the Ising CFT is known to seven loops, whereas (prior to the present work) the OPE coefficient $C_{\phi^2\phi^2\phi^2}$ was only known at one loop.
The underlying difficulties in the computation of OPE coefficients include the necessity to compute finite parts of integrals and to consistently define primary operators and their normalizations (both of which receive corrections in the $\eps$-expansion).

We develop a systematic framework to overcome these challenges based on formulating the computation of OPE coefficients as an EFT matching problem. The small distance $x-y$ defines a hard scale, while the other fields or operators in the correlation function define a soft scale.
The method of regions provides a systematic algorithm for the loop integration given the separation of scales.
OPE coefficients are associated with the hard region,
while the matrix elements of local operators reproduce the long-distance physics associated with the soft region,
\begin{equation}\label{ref-003}
	\langle \cO_i(x)\,\cO_j(y)	 \dots \rangle
    \, \xrightarrow{\; x\to y \;}
    \sum_k
	\colorbrace{hardcol}{\tilde C_{ij}{}^k(x-y)}{hard} \,
	\colorbrace{softcol}{\langle\cO_k(y)\dots \rangle \vphantom{\tilde C_{ij}{}^k}}{soft}\,.
\end{equation}
This is analogous to EFT matching, where the Wilson coefficients encode short-distance physics and the local operators are constructed from the infrared (IR) degrees of freedom.
Because the only length scale in the OPE coefficients is $x-y$ in CFT, they can be computed from massless propagator-type integrals, for which we employ \texttt{HyperlogProcedures}~\cite{Schnetz:HyperlogProcedures,Schnetz:2016fhy} and \texttt{Forcer}~\cite{Baikov:2010hf,Lee:2011jt,Ruijl:2017cxj}.
It was previously established that scaling dimensions can be computed from propagator-type integrals. Using the idea of EFT matching, we show that OPE coefficients are given by the same integral family in the $\eps$-expansion. As a consequence, all CFT data therefore inherit the number-theoretic properties of these integrals. In particular, the coefficients of even zeta values are not independent but fixed by the odd ones at lower orders in $\eps$~\cite{Broadhurst:1999xk, Baikov:2018wgs,Baikov:2019zmy,Kotikov:2019bqo,Volchanskiy:2026kep}.
As an example of our multiloop results, we extend the results for the OPE coefficient $C_{\phi^2\phi^2\phi^2}$ by five orders in perturbation theory to order $\eps^6$.
While we restrict to $\phi^4$ theories in this work, we emphasize that our methods can directly be applied to other perturbative CFTs, or more general quantum field theories (QFTs). In this way, our calculation and results also serve as a toy model for other OPEs.

\begin{table}[t]
	\centering
	\caption{
		Results for
        OPE coefficients and scaling dimensions in
		the Ising CFT. The LO column gives the first
		non-vanishing contribution in the \(\eps\)-expansion. The subscript ${\phi^k}$ refers to the primary operator $\cO_{\phi^k}$ that approaches $\phi^k$ as $\eps\to 0$, defined in \cref{ref-098} for general $k$ and in \cref{ref-074} for $k=4$ to higher orders. $\cJ_\ell$ are the twist-two operators with even spin $\ell$, defined in
        Eq.~\eqref{ref-110}.
	}
	\label{ref-004}
	\vspace{0.5em}
	\renewcommand{\arraystretch}{1.18}
	\setlength{\tabcolsep}{7pt}
	\begin{tabular}{@{}lccc@{}}
		\toprule
		OPE coefficient
		& LO
		& Previous results
		& This work \\
		\midrule
		\(\cOPE_{\phi\phi\phi^2}^2\)
		& \(2\)
		& \(\eps^3\)\,\cite{Gopakumar:2016wkt,Gopakumar:2016cpb}, \(\eps^4\)\,(numerical)\,\cite{Carmi:2020ekr}
		& \(\eps^6\) \\
		\(\cOPE_{\phi\phi\phi^4}^2\)
		& \(\tfrac{1}{54}\eps^2\)
		& \(\eps^3\)\,\cite{Carmi:2020ekr}
		& \(\eps^5\) \\
		\(\cOPE_{\phi^2\phi^2\phi^2}^2\)
		& \(8\)
		& \(\eps^1\)\,\cite{Henriksson:2020jwk,Henriksson:2022rnm}
		& \(\eps^6\) \\
		\(\cOPE_{\phi^2\phi^2\phi^4}^2\)
		& \(6\)
		& \(\eps^1\)\,\cite{Henriksson:2020jwk,Henriksson:2022rnm}
		& \(\eps^3\) \\
		\(\cOPE_{\phi^2\phi^4\phi^4}^2\)
		& \(32\)
		& \(\eps^0\)
		& \(\eps^4\) \\
		\(\cOPE_{\phi^4\phi^4\phi^4}^2\)
		& \(216\)
		& \(\eps^0\)
		& \(\eps^3\) \\[1mm]
         \(\cOPE_{\phi\phi\phi^4}^2/\cOPE_{\phi^2\phi^2\phi^4}^2\)
        & \(\tfrac{1}{324}\eps^2\)
        & \(\eps^3\)\,\cite{Carmi:2020ekr,Henriksson:2020jwk,Henriksson:2022rnm}
        & \(\eps^7\) \\[2mm]
		\(\cOPE_{\phi^{i}\phi^{j}\phi^{k}}\)
		&  \cref{ref-102}
		& $\eps^0$
		& $\eps^2$ (any $i,j,k$)\hspace{2.3mm}
		\\[1mm]
		\(\cOPE_{\phi^2\phi^2\cJ_{\ell}}^2\)
		& \(\tfrac{8\,\Gamma(1+\ell)^2}{\Gamma(1+2\ell)}\)
		& \(\eps^2\)\,(any $\ell$)\,\cite{Henriksson:2020jwk,Henriksson:2022rnm}
		& \begin{tabular}[c]{@{}l@{}}
			\(\eps^3\) (any \(\ell\))
			\\[-1mm]
			\(\eps^4\) up to \(\ell=16\)
		\end{tabular} \\[1mm]
		\midrule
		\multicolumn{4}{@{}l}{Scaling dimension} \\
		\midrule
		\(\Delta_{\cJ_{\ell}}\)
		& \(\ell+2\)
		& \(\eps^4\)\,(any $\ell$)\,\cite{Derkachov:1997pf}
		& \(\eps^5\) (any \(\ell\)) \\
		\bottomrule

	\end{tabular}
\end{table}

In addition to OPE coefficients, our framework simultaneously allows for an efficient calculation of scaling dimensions.
An OPE-based approach to renormalization was recently developed in Refs.~\cite{Huang:2024hsn,Huang:2025rdy,Zhang:2026bex}, which differs from our approach in that we consider the OPE in position space.
This allows for an important reduction in complexity: we extract five-loop scaling dimensions through the computation of only up to four-loop integrals.\footnote{
    While a similar reduction in complexity can be achieved using infrared rearrangement~\cite{Vladimirov:1979zm} and the R$^*$ operation~\cite{Chetyrkin:1982nn,Chetyrkin:1984xa,Smirnov:1985yck}, we emphasize that we do not follow this approach: instead of subtracting the spurious IR divergences introduced by the method of regions, we identify them as the ultraviolet counterterms of interest.
    A similar insight was recently applied to extract counterterms from matching EFTs
    through dimensional reduction~\cite{Chala:2025crd}.
    }
In this way, we extend the almost thirty-year-old four-loop result of Ref.~\cite{Derkachov:1997pf}
for the anomalous dimension of twist-two, spin-$\ell$ operators in the Ising model to five loops at arbitrary spin.
As these operators are in direct analogy to the twist-two operators that appear in the description of deep-inelastic scattering in QCD, their analytic dependence on spin provides a useful laboratory for testing ideas in this context, or in the study of light-ray operators in CFT~\cite{Kravchuk:2018htv,Caron-Huot:2022eqs}. In particular, we use the new scaling dimensions to determine the Regge intercept of the Ising model at order~$\eps^5$.

\subsection*{Summary of the results}

The versatility of the $\varepsilon$-expansion and our framework allow us to push the frontier in multiple directions, establishing important results for complementary calculations of OPE coefficients,
as we illustrate in Fig.~\ref{ref-002}.
An overview of the orders of previously known results together with our new results is presented in Table~\ref{ref-004} for the Ising CFT and in Table~\ref{ref-138} (in Sec.~\ref{ref-136}) for the critical $O(n)$ model.
All our results are included in an ancillary file.

\noindent
In more detail, we provide new results in the following directions:
\begin{itemize}
    \item \emph{High loop order} (Sec.~\ref{ref-081}). In the Ising CFT, we extend the simplest OPE coefficients $\cOPE_{\phi\phi\phi^2}$ and $\cOPE_{\phi^2\phi^2\phi^2}$ to six loops ($\eps^6$) from previous results at order $\eps^4$ and $\eps^1$, respectively.
    Using Pad\'e resummation, we demonstrate that these results are in good agreement with the numerical bootstrap.
    We also construct the primary operator $\cO_{\phi^4}$, which approaches $\phi^4$ in the free theory, taking into account its mixing with descendants, and we compute the coefficient
    $C_{\phi\phi\phi^4}$
    up to $\eps^4$,
    among other results.

    \item \emph{Arbitrary number of fields} (Secs.~\ref{ref-096} and \ref{ref-140}). In the Ising CFT, we construct primary operators $\cO_{\phi^k}$, including their mixing with descendants, and compute a closed formula for the OPE coefficient $\cOPE_{\phi^{i}\phi^{j}\phi^{k}}$ at order $\eps^2$ for an arbitrary number of fields $i$, $j$ and $k$.
    In the $O(n)$ model, we obtain an infinite family of OPE coefficients $\cOPE_{\phi_S^2 \phi^k_{T_k}\phi^k_{T_k}}$ for arbitrary $k$ and $n$ at four loops ($\eps^4$).

    \item \emph{Arbitrary spin} (Sec.~\ref{ref-109}). In the Ising CFT, we determine the OPE coefficient $\cOPE_{\phi^2 \phi^2 \cJ_\ell}$ for the twist-two spin-$\ell$ operators $\cJ_\ell$ to three loops as an analytic function of the spin, and to four loops for all even spins up to $\ell =16$. In addition, we infer the five-loop anomalous dimension of $\cJ_\ell$ with arbitrary spin from a finite number of data points. Analytically continuing this result to small spin allows us to extend the Regge intercept of the Ising model to order $\eps^5$.

    \item \emph{Arbitrary global symmetries} (Sec.~\ref{ref-127}). We compute the necessary expressions to extract OPE coefficients in $\phi^4$ theories with arbitrary global symmetries and operators in any representation. As an example, we extract explicit results for OPE coefficients involving the leading scalar operators in the vector, singlet and traceless-symmetric representations at four loops in the $O(n)$ model.

\end{itemize}

\subsection*{Organization of the paper}
This paper is organized as follows. In Sec.~\ref{ref-005}, we illustrate the perturbative OPE calculations using the method of regions in position space and momentum space, and in Sec.~\ref{ref-049}, we streamline an all-order path-integral-based proof of the OPE. In Sec.~\ref{ref-062} we review the necessary background of Wilson--Fisher CFTs.
Experts who are mainly interested in our methods and implementation are invited to jump to  Sec.~\ref{ref-076}, and those mainly interested in the results to Secs.~\ref{ref-081}--\ref{ref-140}.
The content of these sections is summarized in Fig.~\ref{ref-002}.
We conclude and discuss potential future directions in Sec.~\ref{ref-142}. This work includes three appendices: App.~\ref{ref-143} with an introduction to the method of regions and an EFT matching example that is in direct analogy to our OPE calculation; App.~\ref{ref-155} with details on the computation of $\phi^i\phi^j\phi^k$ OPE coefficients; and App.~\ref{ref-162} with a collection of large expressions that were omitted from the main text.
Besides this manuscript, our submission contains an ancillary file with all our results, and a supplementary archive with details on a calculation using \texttt{HyperlogProcedures}~\cite{Schnetz:HyperlogProcedures,Schnetz:2016fhy}, described in Sec.~\ref{ref-076}, included for reproducibility.

\paragraph{Notation.}
We work in dimensional regularization in $d=4-\eps$ Euclidean dimensions, using a modified version of the minimal subtraction (MS) scheme with renormalization scale
$\mu_\text{MS}^2 = \frac{e^{-\gamma_E}}{\pi}\mu^2$. Momentum-space integrals are sometimes abbreviated as $\int_k = \int\!\frac{\rd^dk}{(2\pi)^d}$\,.
We use the same symbol for a function and its Fourier transform, distinguishing them by their arguments.
We take $\cO(0)$ to mean $\cO(x=0)$.
Superscripts $^b$ and $^R$ denote bare and renormalized operators, respectively. At a conformal fixed point, we denote renormalized conformal primary operators by $\tilde \cO_i$ (without superscript) and write $\cO_i$ for the same primaries with unit-normalized two-point functions.
The OPE coefficients of operators $\tilde \cO_i$
are $\tilde C_{ij}{}^k$, which we refer to as \emph{unnormalized OPE coefficients}, while those of normalized primary operators $\cO_i$ are denoted $C_{ijk}$ and called \emph{normalized OPE coefficients}, which are scheme independent and symmetric in their indices.

\section{OPE coefficients from EFT matching}
\label{ref-005}
In this section, we will
discuss the diagrammatic calculation of OPE coefficients in perturbation theory, illustrating the similarities with EFT matching.
We give a basic introduction to the method of regions in Appendix~\ref{ref-144} and
we work through an analogous EFT matching calculation in Appendix~\ref{ref-148}, for comparison with this section.

The OPE in Eq.~\eqref{ref-001} holds when inserted into vacuum correlation functions with arbitrary other insertions, which we call \emph{spectator} fields or operators,
\begin{align}\label{ref-006}
	\langle \cO_i(x) \,  \cO_j(0) \,  \cdots \rangle \big\vert_{x\rightarrow 0}
	=
	\sum_k \tilde C_{ij}{}^k(x) \,
	\langle \cO_k(0) \,  \cdots \rangle \,,
\end{align}
where we choose the coordinates with $\cO_j$ at the origin.
The OPE was proven to all orders in perturbation theory as a short-distance asymptotic expansion, organized by operator dimension~\cite{Zimmermann:1972tv}; see also developments in Refs.~\cite{Chetyrkin:1982zq,Chetyrkin:1983qlc,Tkachov:1983st,Gorishnii:1983su,Gorishnii:1986gn,LlewellynSmith:1987jx,Gorishnii:1989dd,Pivovarov:1991du}.
We review an all-order formulation of the OPE from the modern perspective of the method of regions in Sec.~\ref{ref-049}.

Since the OPE coefficients $\tilde C_{ij}{}^k(x)$ can be computed through matching the two sides in Eq.~\eqref{ref-006}, we call this the \emph{matching equation}.
In analogy to EFT matching, the left-hand side of Eq.~\eqref{ref-006} can be seen as
the \emph{full theory} or the \emph{ultraviolet} (UV), and the right-hand side as the \emph{EFT} or the \emph{IR}, although we emphasize that both correlation functions are computed in the same theory in the OPE case.

The OPE limit naturally introduces a hierarchy of scales.
The \emph{hard scale} is given by the small separation $x$ between the operators $\cO_i(x)$ and $\cO_j(0)$, or its large Fourier conjugate momentum $q$.\footnote{
Identifying $q$ as a hard scale has
an exception in disconnected diagrams, where momentum conservation requires $q$ to equal the sum of a subset of soft external momenta $p$.
We exemplify this in Eq.~\eqref{ref-041} and provide more details in \cref{ref-076}.}
On the other hand, the \emph{soft scale} is given by the position scale $z$ of other spectator operator insertions in the correlation functions, or
by the momentum scale $p$ if we use momentum eigenstates.
We assume uniform scaling of all position or momentum components, restricting ourselves to the Euclidean OPE (rather than more general Lorentzian OPE limits).
The OPE limit involves the separation of hard and soft scales,
\begin{equation}
    x \ll z \sim \frac{1}{p} \quad \textrm{and}\quad  q \gg \frac{1}{z} \sim  p \,.
    \label{ref-007}
\end{equation}
Therefore, the OPE in position space or momentum space will be organized in terms of an expansion in the small ratio $x/z$ or $p/q$.

The hard and soft scales in the OPE are naturally compatible with the method of regions~\cite{Smirnov:1990rz,Beneke:1997zp,Smirnov:2002pj}, which is a prescription for evaluating dimensionally regulated Feynman integrals when the external scales are separated.
We need to integrate over the positions $y$ of the interaction vertices in position space, or integrate over the loop momenta $\ell$ of the internal lines in momentum space.
The method of regions prescribes the decomposition of each integral into a sum over regions.
The two relevant regions are
\begin{equation}
\begin{aligned}
    \textrm{hard:}\quad & y \sim x \sim \frac{1}{q}
    &\,\textrm{and}\quad & \ell \sim \frac{1}{x}\sim q \,, \\
    \textrm{soft:}\quad & y \sim z \sim \frac{1}{p}
    &\,\textrm{and}\quad & \ell \sim \frac{1}{z}\sim p \,.
\end{aligned}
\label{ref-008}
\end{equation}
For each region, one should first Taylor expand the integrand according to the scaling implied by~\eqref{ref-008}, and then integrate over the full domain. The procedure for the integration of internal position $y$ or momentum $\ell$ can be summarized as
\begin{align}
    \label{ref-009}
    \int \! \rd^d y \ \mathcal{I}(y) =&
    \int_\textrm{hard} \!\rd^d y \ \mathcal{I}(y)
    \hspace{3mm} +\int_\textrm{soft} \! \rd^d y \ \mathcal{I}(y)\,, \\
    \int\! \frac{\rd^d \ell}{(2\pi)^d} \ \widetilde{\mathcal{I}}(\ell) =&
    \int_\textrm{hard}\! \frac{\rd^d \ell}{(2\pi)^d} \ \widetilde{\mathcal{I}}(\ell)
    +\int_\textrm{soft} \! \frac{\rd^d \ell}{(2\pi)^d} \ \widetilde{\mathcal{I}}(\ell)\,,
\end{align}
where $\int_\textrm{hard}$ and $\int_\textrm{soft}$ denote the Taylor expansion according to Eq.~\eqref{ref-008}. In this way, each internal vertex or line splits into two terms.
Crucially, even though the integration domain remains to be from $-\infty$ to $\infty$ in both regions, this does not lead to double counting, since the integrals in the overlapping region are scaleless~\cite{Smirnov:1990rz,Beneke:1997zp,Smirnov:2002pj}.

While the number of terms increases due to the sum over regions, the integrals have fewer scales and are therefore much easier to evaluate.
For the case of the OPE, the hard-region integrals have only the scale $x$ or $q$. These single-scale integrals are the so-called massless propagator-type integrals.
In momentum space, they can be evaluated through four loops with~\texttt{Forcer}~\cite{Baikov:2010hf,Lee:2011jt,Ruijl:2017cxj}. In position space, a large class of these integrals can be evaluated using graphical functions, implemented in~\texttt{HyperlogProcedures}~\cite{Schnetz:HyperlogProcedures,Schnetz:2016fhy}.

In the following subsections,
we will illustrate the application of the method of regions in the OPE
in the
 massless $\mathbb{Z}_2$-symmetric single-scalar $\phi^4$ theory in ${d=4-\eps}$ dimensions with the action
\begin{align}\label{ref-010}
    S
    =& \int \! \rd^d y \left( \frac12 \partial_\mu \phi \partial^\mu \phi + \frac{16\pi^2}{4!}\lambda\,\mu_{\rm MS}^{\eps} \,\phi^4\, \right).
\end{align}
We will use the example of the $\phi\times\phi\to\phi^2$ OPE in both position- and momentum-space approaches.
Note that our discussion applies to general QFTs, although we later tune the coupling to a conformal fixed point to illustrate the simplifications in the final expression due to conformal symmetry.
In particular, the OPE coefficients are scheme dependent until we normalize by
the two-point functions and set $\lambda$ to the fixed-point value. We use renormalized operators given by
\begin{align}\label{ref-011}
    \mathcal{O}_i^\R = Z_{ij}\cO^b_j\,,
\end{align}
where $Z_{ij}$ encodes the counterterm matrix. The sum over $j$ includes operators with the same canonical (engineering) dimension in four dimensions and compatible Lorentz and global symmetry quantum numbers.

 \subsection{Position-space approach}\label{ref-012}

In position space, we choose the spectator fields of the correlation function to be one operator inserted at position $z$,
\begin{align}\label{ref-013}
	\langle \cO_i^\R(x) \,  \cO_j^\R(0) \,  \cO_m^\R(z) \rangle
	=
	\sum_k \tilde C_{ij}{}^k(x) \,
	\langle \cO_k^\R(0) \, \cO^\R_m(z) \rangle \,.
\end{align}
To perform the perturbative expansion, we use the standard trick to pull out the interacting part of the action, $\Sint =\int \! \rd^d y \,\cL_{\rm int}$, and evaluate the correlation functions with the extra $e^{-\Sint}$ in the free theory. Applying this trick to both sides of the above equation gives
\begin{align}\label{ref-014}
	\langle \cO_i^\R(x) \,  \cO_j^\R(0) \,  \cO_m^\R(z) \,
    e^{-\Sint}
    \rangle_0
	=
	\sum_k \tilde C_{ij}{}^k(x) \,
	\langle \cO_k^\R(0) \, \cO^\R_m(z) \, e^{-\Sint} \rangle_0 \,,
\end{align}
where $\langle \, \cdots \rangle_0$ denotes a free-theory correlation function. OPE coefficients can be extracted after evaluating both sides of Eq.~\eqref{ref-014} to the same perturbative order.

We need to integrate over the position of the interaction vertex at $y$. For the right-hand side of Eq.~\eqref{ref-014},
the integrals have only a single external scale $z$,
while the integrals for the left-hand side of Eq.~\eqref{ref-014} have two scales, $x$ and $z$.
In the OPE limit $x\ll z$,
we use the method of regions to split the $y$-integration into the hard and soft regions,
\begin{align}
    \langle \cdots \Sint
    \rangle_0  =& \int \rd^d y \,
    \langle \cdots \cL_{\rm int}
    \rangle_0
    = \int_{\rm hard} \rd^d y \,
    \langle \cdots \cL_{\rm int}
    \rangle_0
    +\int_{\rm soft} \rd^d y \,
    \langle \cdots \cL_{\rm int}
    \rangle_0 \,,
    \label{ref-015}
\end{align}
where one needs to expand the integrand according to the scaling in Eq.~\eqref{ref-008} before integration.
The same procedure applies to higher orders in perturbation theory: for a diagram with $N$ vertices, the decomposition into hard and soft regions yields $2^N$ terms (of which some are scaleless and thus zero). But the integrals after expansion have at most a single external scale, and are therefore propagator-type integrals.

As a concrete example, consider the $\phi\times\phi\to\phi^2$ OPE in the theory~\eqref{ref-010}, with the operators $\cO^b_\phi=\phi$ and $\cO^b_{\phi^2}=\frac12\phi^2$.
We choose the spectator to be $\cO^b_m=\cO^b_{\phi^2}$, such that Eq.~\eqref{ref-014} becomes
\begin{align}\label{ref-016}
	\langle \cO^\R_\phi(x) \, \cO^\R_\phi(0) \, \cO^\R_{\phi^2}(z) \,
	e^{-\Sint} \rangle_0
	=
	\tilde\cOPE_{\phi\phi}{}^{\phi^2}(x) \,
	\langle \cO^\R_{\phi^2}(0) \, \cO^\R_{\phi^2}(z) \, e^{-\Sint} \rangle_0
	+ \ldots \,,
\end{align}
where the ellipsis denotes terms that are suppressed by powers of $x/z$\,.
Both sides are evaluated with the free propagator in position space,
\begin{align}\label{ref-017}
	\langle \phi(x)\,\phi(y) \rangle_0
	\ = \ \OPEposgraph{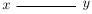}
	\ = \ \frac{\Gamma(\tfrac{d}{2}-1)}{4\pi^{d/2}} \frac{1}{(x-y)^{d-2}}
	\ \equiv \ G(x-y)\,.
\end{align}
Since the OPE of $\phi\times\phi\to\phi^2$ appears at the leading order of the $x/z$ expansion,
we can simply neglect the hard positions relative to the soft ones in the expansion in each region, effectively setting them to zero in propagators connecting hard and soft positions.
We will perturbatively compute $\tilde\cOPE_{\phi\phi}{}^{\phi^2}(x)$
as an expansion in small $\lambda$, absorbing the $x$-dependence in the definition of the OPE coefficient. For more general OPE channels, one may need to expand to a higher order in the $x/z$ expansion, such as for $\phi\times\phi\to\phi^4$. We will leave the full details of our framework to \cref{ref-076}.

\paragraph{Leading order.}
At leading order, $\lambda^0$, there is one diagram,
\begin{align}\label{ref-018}
	\OPEposgraph{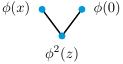} \ = \ G(x-z)\,G(z) \ = \ G(z)^2 + O(x/z)\,,
\end{align}
where the blue dots denote operator insertions.
There is no integral at this order, and the OPE limit is obtained by Taylor expanding the propagator $G(x-z)$ in $x\ll z$.
We compare this with the free two-point function on the right-hand side of Eq.~\eqref{ref-016},
\begin{align}\label{ref-019}
	\langle \cO^b_{\phi^2}(0) \, \cO^b_{\phi^2}(z) \rangle_0
	\ = \ \OPEposgraph{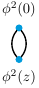} \ = \ \frac12\, G(z)^2\,,
\end{align}
where the $1/2$ is the symmetry factor.
From now on, we will only keep the operator labels in the diagrams when needed.
From the above we read off the OPE coefficient at leading order,
\begin{equation}\label{ref-020}
	\tilde \cOPE_{\phi\phi}{}^{\phi^2}(x)\big|_\text{LO}=2\,.
\end{equation}
We denote this matching diagrammatically as
\begin{align}
	\OPEposgraph{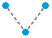} \ = \
	\left.\tilde \cOPE_{\phi\phi}{}^{\phi^2}(x)\right|_\text{LO}
	\OPEposgraph{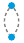} +O(x/z)\ ,
\end{align}
where the dashed gray lines denote soft propagators, in which the hard positions have been Taylor expanded.
We will use this notation to illustrate the diagrammatic matching at higher orders.

\paragraph{Next-to-leading order.}
At order $\lambda^1$, there is one diagram with the interaction vertex inserted at position $y$,
\begin{align}\label{ref-021}
	\OPEposgraph{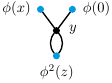} \ = \
	-8\pi^2\lambda\, \mu_{\rm MS}^{\eps} \int \rd^dy \; G(x-y)\,G(y)\,G(y-z)^2\,.
\end{align}
The method of regions splits the integral over $y$ into the soft and hard regions as per Eq.~\eqref{ref-015},
\begin{align}
	\OPEposgraph{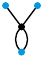} \ \longrightarrow \ \OPEposgraph{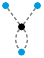} + \OPEposgraph{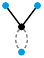}\,,
\end{align}
where solid black lines denote hard propagators, which connect two positions of order $x$.
When the internal vertex is in the soft region ($y\sim z$), all propagators are soft.
We should thus expand\footnote{
The method of regions prescribes that both $y$ and $y-z$ are counted as quantities of order $z$ in the soft region, such that neither $G(y)$ nor $G(y-z)$ is expanded. A separate region in which $y-z\sim x$ is not relevant, since no operator is inserted in this region. In other words, integrals in this region will be scaleless.
}
$G(x-y)= G(y)+O(x/y)$ as $x\ll y$,
\begin{align}\label{ref-022}
	\OPEposgraph{graph-2-region-1} \ &= \
	-8\pi^2\lambda\, \mu_{\rm MS}^{\eps} \int \rd^dy \; G(y)^2\,G(y-z)^2 + O(x/z)
	\nn\\
	&= \ \left.\tilde \cOPE_{\phi\phi}{}^{\phi^2}(x)\right|_\text{LO}
	\OPEposgraph{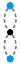} \, + O(x/z)\,,
\end{align}
which is the leading-order OPE coefficient times the order-$\lambda$ correction to the two-point function on the right-hand side of Eq.~\eqref{ref-016}.
The latter comes with the prefactor $-4\pi^2\lambda\, \mu_{\rm MS}^{\eps}$, so the factor 2 is supplied by Eq.~\eqref{ref-020}.
The soft region therefore provides no information on the OPE coefficient at order $\lambda$.

When the internal vertex is in the hard region ($y\sim x$), the diagram has both hard and soft propagators.
We should now expand $G(y-z) = G(z)+O(y/z)$ as $y\ll z$,
\begin{align}\label{ref-023}
	\OPEposgraph{graph-2-region-2} \ &= \
	-8\pi^2\lambda\, \mu_{\rm MS}^{\eps} \; G(z)^2 \int \rd^dy \; G(x-y)\,G(y) + O(x/z)
	\nn\\
	&= \ -\lambda\,\Gamma\left(-\tfrac{\eps}{2}\right)\,(\pi\mu_{\rm MS}^2 x^2)^{\eps/2} \
	\OPEposgraph{two-point-1-dashed} \, + O(x/z)
	\nn\\
	&= \ \lambda \left[ \frac{2}{\eps} + \log(\mu^2 x^2) + O(\eps) \right]
	\OPEposgraph{two-point-1-dashed} \, + O(x/z)\,,
\end{align}
where $\mu^2=\pi e^{\gamma_E}\mu_{\rm MS}^2$ is the scale of our modified $\rm MS$ scheme, and we used Eq.~\eqref{ref-019} and the single-scale integral
\begin{align}\label{ref-024}
	\int \rd^dy \; G(x-y)\,G(y)
	= \frac{\Gamma(\tfrac{d}{2}-2)}{16\pi^{d/2}} \frac{1}{x^{d-4}}\,.
\end{align}
The higher orders in $\varepsilon$ contribute finite terms when multiplied by additional counterterms,
and they also need to be kept when one is ultimately interested in the Wilson--Fisher fixed point in $d=4-\eps$ dimensions.

The dependence on the spectator insertion $\cO_{\phi^2}(z)$ has completely factored out of the hard region, which only depends on the scale $x$ and multiplies the tree-level two-point function~\eqref{ref-019}.
The integral~\eqref{ref-024} is the Fourier transform of $1/q^4$, so the hard region coincides with that of the momentum-space calculation performed below in Eq.~\eqref{ref-045}.

The regions differ in their divergences.
The full integral~\eqref{ref-021} is finite as $y\to0$ and as $y\to\infty$.\footnote{The remaining divergence, as $y\to z$, is the UV divergence of the spectator. It is removed by the renormalization of $\cO^\R_{\phi^2}(z)$, which is identical on both sides of Eq.~\eqref{ref-016}, and it resides entirely in the soft region.}
However, the soft region~\eqref{ref-022} has a UV divergence as $y\to0$, while the hard region~\eqref{ref-023} has an IR divergence as $y\to\infty$.
Since these two spurious divergences cancel in the sum of regions, we identify the pole in Eq.~\eqref{ref-023} as the leading-order OPE coefficient times the one-loop term in the counterterm to $\cO_{\phi^2}$,\footnote{
This is the counterterm for $\cO^R_k(0)$ in Eq.~\eqref{ref-013}. The counterterm for $\cO^R_m(z)$ appears on both sides of Eq.~\eqref{ref-013} and therefore has no net effect in the matching.
}
\begin{align}
	Z_{\phi^2} = 1+\delta Z_{\phi^2}^{(1)}+ O(\lambda^2)\,,
	\quad \text{with} \quad
	\delta Z_{\phi^2}^{(1)} = \frac{\lambda}{\eps}\,,
\end{align}
that is,
\begin{align}
    \label{ref-025}
	\OPEposgraph{graph-2-region-2} = \left(
	\left.\tilde \cOPE_{\phi\phi}{}^{\phi^2}(x)\right|_\text{NLO}
	+ \delta Z_{\phi^2}^{(1)} \, \left.\tilde \cOPE_{\phi\phi}{}^{\phi^2}(x)\right|_\text{LO}
	\right)
	\OPEposgraph{two-point-1-dashed}\,.
\end{align}
The remaining finite part of Eq.~\eqref{ref-023} determines the OPE coefficient at next-to-leading order,
\begin{equation}\label{ref-026}
	\tilde \cOPE_{\phi\phi}{}^{\phi^2}(x)\big|_\text{NLO} = \lambda \log (\mu^2 x^2)\,.
\end{equation}
Therefore, the OPE coefficient is only determined by the hard region, as anticipated in Eq.~\eqref{ref-003}.

\paragraph{Next-to-next-to-leading order.}

At order $\lambda^2$, there are two diagrams with interaction vertices at positions $y_1$ and $y_2$, which are decomposed into regions as follows:
\begin{align}
	\resizebox{0.95\hsize}{!}{$
	\OPEposgraph{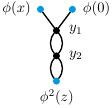} \!\!+\, \OPEposgraph{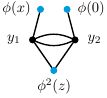} \longrightarrow
	\OPEposgraph{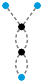}+
	\OPEposgraph{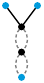}+
	\OPEposgraph{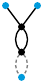}+
	\OPEposgraph{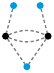}+
	2\,\OPEposgraph{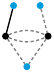}+
	\OPEposgraph{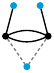}$}\,,
    \label{ref-027}
\end{align}
where each diagram includes its symmetry factor, and the factor 2 counts the regions in which either $y_1$ or $y_2$ is the hard vertex, which are equal at leading order in $x/z$.
The region of the first diagram with soft $y_1$ but hard $y_2$,
\begin{align}\label{ref-028}
	 \OPEposgraph{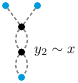} = 0\,,
\end{align}
is omitted because it is manifestly scaleless: no propagator connects two hard positions, such that the integrand has no relevant pole in $y_2$ after the expansion.
In addition to the diagrams in \eqref{ref-027}, there is an order $\lambda^2$ contribution from the counterterm insertion in the diagram at next-to-leading order,
\begin{align}
	\OPEposgraph{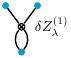} \longrightarrow
	\OPEposgraph{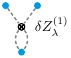} +
	\OPEposgraph{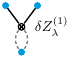}\,.
\end{align}

The position-space correlation function also contains self-energy corrections to the propagators that end on the spectator,
\begin{align}\label{ref-029}
	\OPEposgraph{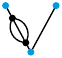} + \OPEposgraph{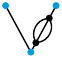} \longrightarrow
	\OPEposgraph{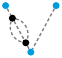} + \OPEposgraph{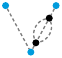} \ ,
\end{align}
which only receive contributions when both integrations are in the soft region.
They will not appear in the momentum-space approach below, since we will amputate the soft external legs.
In these diagrams, all regions with a hard vertex are scaleless, for example
\begin{align}\label{ref-030}
	\OPEposgraph{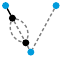} = 0\,, \qquad \text{and} \qquad
	\OPEposgraph{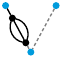} = 0\,,
\end{align}
because the hard scale $x$ does not enter the integral over the hard positions.
The divergences of these diagrams are removed by the renormalization of the elementary field, $\cO_\phi^\R = Z_\phi\,\phi$ with $Z_\phi = 1 + \delta Z_\phi^{(2)} + O(\lambda^3)$, which contributes $2\,\delta Z_\phi^{(2)}$ times the leading-order diagram~\eqref{ref-018} at order $\lambda^2$.
With these terms included, the full correlation function is UV (and IR) finite up to order $\lambda^2$.

We inspect different combinations of diagrams separately. The fully soft regions directly match up between the two sides of Eq.~\eqref{ref-016}, using the leading-order OPE coefficient,
\begin{align}
	&\OPEposgraph{graph-3-region-1}
	+ \OPEposgraph{graph-4-region-1}
	+ \OPEposgraph{graph-2-region-1-ct}
	+ \OPEposgraph{self-energy-1-region-1}
	+ \OPEposgraph{self-energy-2-region-1}
	\nn\\
	&\hspace{2cm}=
	\left.\tilde \cOPE_{\phi\phi}{}^{\phi^2}(x)\right|_\text{LO} \left(\,
	\OPEposgraph{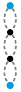} + \OPEposgraph{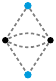} + \OPEposgraph{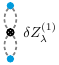} + \OPEposgraph{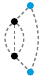} \right) ,
\end{align}
thus providing no information on the OPE coefficient at order $\lambda^2$.
Similarly, the next-to-leading-order matching gives
\begin{align}
	\OPEposgraph{graph-3-region-2} = \left(
	\left.\tilde \cOPE_{\phi\phi}{}^{\phi^2}(x)\right|_\text{NLO}
	+ \delta Z_{\phi^2}^{(1)} \, \left.\tilde \cOPE_{\phi\phi}{}^{\phi^2}(x)\right|_\text{LO}
	\right)
    \OPEposgraph{two-point-2-dashed}
    \,,
\end{align}
while the diagram
\begin{align}\label{ref-031}
	\OPEposgraph{graph-4-region-2} = 0\,,
\end{align}
vanishes because the integral over the hard vertex $y_1$ is scaleless after the Taylor expansion. For non-vanishing hard contributions, the vertices at $x$ and $0$ must be part of the same connected hard subgraph.

Finally, the new correction to the OPE coefficient is obtained by the fully hard diagrams,
\begin{align}\label{ref-032}
    &\OPEposgraph{graph-3-region-3}+
    \OPEposgraph{graph-4-region-3}+
    \OPEposgraph{graph-2-region-2-ct}+
    2\,\delta Z_\phi^{(2)}\OPEposgraph{graph-1-region}
    \nonumber\\
    &\qquad= \left(\left.\tilde \cOPE_{\phi\phi}{}^{\phi^2}(x)\right|_\text{N$^2$LO}
    + \delta Z_{\phi^2}^{(1)}\left.\tilde \cOPE_{\phi\phi}{}^{\phi^2}(x)\right|_\text{NLO}
    + \delta Z_{\phi^2}^{(2)}\left.\tilde \cOPE_{\phi\phi}{}^{\phi^2}(x)\right|_\text{LO}
    \right) \OPEposgraph{two-point-1-dashed}\,.
\end{align}
Importantly, the left-hand side is UV finite, but the hard-region expansion has introduced IR divergences, which translate into the counterterm $Z_{\phi^2}$.
In fact, the first diagram is scaleless in the hard region, since the hard scale $x$ does not enter the integral over $y_2$, and thus vanishes.
Nevertheless, the full counterterm $\delta Z_\lambda^{(1)}$ is included in the sum, because this zero involves the cancellation between IR and UV divergences,
\begin{align}
    \OPEposgraph{graph-3-region-3} \propto \ \frac{1}{\eps_\text{UV}} - \frac{1}{\eps_\text{IR}} = 0\,,
\end{align}
such that the IR divergence remains after renormalizing the UV.
The same holds for the scaleless self-energy diagrams in Eq.~\eqref{ref-030}, whose UV divergences are canceled by $\delta Z_\phi^{(2)}$.

In summary, up to order $\lambda^2$, we have illustrated that the OPE coefficient can be obtained from the all-hard region of the three-point function matched onto the tree-level two-point function:
\begin{align}\label{ref-033}
	(Z_\phi)^2 \left(\OPEposgraph{graph-1-region}
	+ \OPEposgraph{graph-2-region-2} +
	\OPEposgraph{graph-3-region-3}+\,
	\OPEposgraph{graph-4-region-3}+
	\OPEposgraph{graph-2-region-2-ct}\right)
		= \tilde \cOPE_{\phi\phi}{}^{\phi^2}(x) \, Z_{\phi^2}
		 \, \OPEposgraph{two-point-1-dashed}
		\,.
\end{align}
In the all-hard region, the propagators that end on the spectator are Taylor expanded such that the remaining integrals only depend on the single position, $x$, separating the two operators.
Moreover, we have illustrated how the soft regions match up consistently between both sides of the matching equation~\eqref{ref-016}, reproducing the corrections to the two-point function in the IR.

Although it is possible to perform the matching between the full correlation functions including both hard and soft regions,
the important observation is that
it is sufficient to extract the OPE from the subset of diagrams where all vertices are in the hard region, as was first pointed out in the eighties \cite{Chetyrkin:1982zq,Gorishnii:1983su,Gorishnii:1986gn}.
Such diagrams have only propagator-type integrals, which can be computed efficiently, as described in Sec.~\ref{ref-076}.

\paragraph{General procedure in position space.}
In general, to obtain the OPE coefficient of ${\cO_i^\R \times \cO_j^\R \rightarrow \cO_k^\R}$,
we need to compute the three-point function in Eq.~\eqref{ref-013}. Diagrammatically, it can be written as
\begin{align}
	\langle \cO_i^\R(x) \,  \cO_j^\R(0) \,  \cO_m^\R(z) \rangle
	= \sum_\Gamma \,
	\vcenter{\hbox{\includegraphics{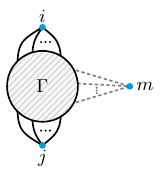}}}\,,
\end{align}
where we label the operator insertions by $i$, $j$, and $m$.
We need to integrate over all positions of the $N$ internal vertices in the graph $\Gamma$. We split the position of each vertex into the sum over hard and soft regions, such that there are $2^N$ terms.
In each term, we collect the vertices in the hard region, which are close to the origin, in a subgraph $\gamma$.
The remaining soft vertices, which are between the origin and $z$, are
collected in the remaining graph $\Gamma/\gamma$.
We can thus represent this decomposition into regions diagrammatically as
\begin{align}
    \langle \cO_i^\R(x) \,  \cO_j^\R(0) \,  \cO_m^\R(z) \rangle
    = \sum_{\Gamma} \sum_{\gamma}
    \vcenter{\hbox{\includegraphics{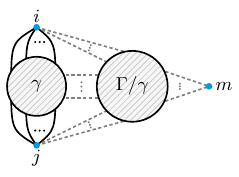}}} \,.
    \label{ref-034}
\end{align}

Using the method of regions, we can expand a soft propagator connecting $z'$ in the soft region and a point $x'$ in the hard region---these are the dashed-gray lines between $\gamma$ and $\Gamma/\gamma$ in \eqref{ref-034}---as
\begin{align}
    G(x'-z') = \frac{\Gamma(\tfrac{d}{2}-1)}{4\pi^{d/2}} \frac{1}{(x'-z')^{d-2}}
    =\frac{\Gamma(\tfrac{d}{2}-1)}{4\pi^{d/2}} \frac{1}{z'^{d-2}}
    \left(
    1
    +(d-2)\frac{x'\cdot z'}{z'^{2}} +\dots\right),
\end{align}
to the desired order in $x'/z'$, such that the hard position $x'$ only appears in the numerators after the expansion.
For the integrations of hard-vertex positions in $\gamma$, the integrand has the pole structure dictated by the hard propagators only. Therefore, the integrals are only sensitive to the external scale $x$, yielding propagator-type integrals.
For integration in the soft region, since the soft propagator $G(x'-z')$ has only poles in $z'$ after the expansion, the only scale is the soft external scale $z$. The soft integration is therefore also given by propagator-type integrals.
Schematically, we summarize this approach as
\begin{align}
    \mathcal{T}_{\gamma}\,\,\vcenter{\hbox{\includegraphics{figures/position-regions.pdf}}}
&=
	\sum \left[\vcenter{\hbox{\includegraphics{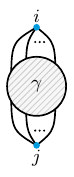}}}
	\circ	\vcenter{\hbox{\includegraphics{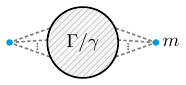}}}
    \right],
\end{align}
where $\mathcal{T}_{\gamma}$ denotes the Taylor expansion in the small hard-region positions $x'$.
The right-hand side is a sum arising from the expansion, in which each term factorizes into a hard-region integral with external scale $x$ and a soft-region two-point function diagram with scale $z$.
Although the integrands of individual terms can differ, as we have left implicit in the diagrams above, they all share the same pole structure as the propagators in the diagrams.
Diagrammatically, the Taylor expansion and hard-region integration contract the graph $\gamma$ to a single vertex at the origin.
After summing all diagrams and permutations,
these contact-term vertices
combine into the OPE coefficients multiplied by local operators, $\sum_k \tilde C_{ij}{}^k(x) \cO_k(0)$, and the remaining interactions form
their two-point functions with $\cO_m(z)$. The same factorization procedure has been used in~Ref.~\cite{Schnetz:2022nsc} in a different context.
One can evaluate all diagrams in the OPE by this procedure and extract the OPE coefficients by the matching equation~\eqref{ref-013}.

Importantly, the OPE coefficients are determined by the region in which all interaction vertices are close to the origin, such that $\gamma=\Gamma$, as illustrated in the previous $\phi\times\phi \rightarrow \phi^2$ example.
This reduces the proliferation of $2^N$ terms dramatically at higher orders, while
the resulting integrals are all simple propagator-type integrals.
We will prove this observation to all orders using the path integral formalism in Sec.~\ref{ref-049}.

However, we need to address
a possible caveat for the hard-region-only statement that does not appear in the $\phi\times\phi \rightarrow \phi^2$ example. The OPE may generate operators proportional to the full equation of motion (EOM), such as $\cO_{\rm EOM}=\phi(\partial^2\phi-\frac{16\pi^2}{3!}\lambda\,\mu_{\rm MS}^{\eps}\phi^3)$.
The OPE coefficients of such an EOM-proportional operator are not relevant in any correlation function away from the coincident limit. However, if we completely ignore the interactions in the soft region, the two-point function $\langle \cO_{\rm EOM}\, \cO^R_{m}(z) \rangle$ may be non-zero since we effectively have a free theory, e.g., $\langle \cO_{\rm EOM}(0)\, \phi^4(z) \rangle_0 \neq 0$.
This implies that the irrelevant OPE coefficients associated with such EOM operators cannot be distinguished from
the desired OPE coefficients if we perform matching with all vertices in the hard region.
To resolve this, we will use intuition from EFT matching in momentum space.
The caveat can be avoided by turning on the classical part of the soft-region interaction.\footnote{We consider an operator $\cO^R_{m}(z)$ that is not eliminated by the EOM.}
We refer to this as the ``hard-loop'' prescription. The matching equation in position space then becomes
\begin{align}
\label{ref-035}
	\left.\langle \cO_i^\R(x) \,  \cO_j^\R(0) \,  \cO_m^\R(z) \rangle\right|_\text{hard loops}
	&=
	\sum_k \colorbrace{hardcol}{\tilde C_{ij}{}^k(x)}{hard}
    \
\vcenter{\hbox{\includegraphics{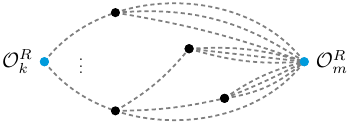}}}
\,,
\end{align}
where the two-point function on the right-hand side only includes diagrams that can be separated into two trees by cutting all propagators ending on $\cO_m^R$. For example, the following diagram should not be included,
\begin{align}
\vcenter{\hbox{\includegraphics{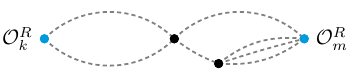}}}
\,,
\end{align}
since it contains a soft loop even after the cut. In other words, all the allowed loops have to pass through $\cO_m^\R$\,.

 \subsection{Momentum-space approach}
  \label{ref-036}
The general arguments in \cref{ref-012} translate directly to momentum space. The extraction of OPE coefficients from propagator-type diagrams in momentum space was first established in Refs.~\cite{Chetyrkin:1982zq,Chetyrkin:1983qlc}, and an alternative approach was given in Ref.~\cite{Gorishnii:1983su}. Our method is very close to the latter, which was recently also reviewed in~\cite[App.\,A]{Bhattacharya:2026rem}. This is our main method for the calculations in this work, and we illustrate it here with the same $\phi\times \phi\to \phi^2$ example, highlighting some differences to position space. We discuss technical details and further subtleties together with our implementation in \cref{ref-076}.

The operators $\cO_i$ and $\cO_j$ are inserted with a large momentum and we take $n$ spectator fields with soft momenta $p_i$,
\begin{align}\label{ref-037}
    \langle \cO^R_i(q)\,\cO^R_j(-q-{\textstyle\sum
    p_i})\,\phi^R(p_1)\cdots\phi^R(p_n) \rangle =
    \sum_k \tilde C_{ij}{}^k(q)\,\langle \cO^R_k(-{\textstyle\sum
    p_i})\,\phi^\R(p_1)\cdots\phi^\R(p_n) \rangle,
\end{align}
where we used momentum conservation in both correlation functions, taking out an overall momentum-conserving delta function.
We will also amputate the external legs with momenta $p_i$, since these leg corrections are identical on both sides. We further introduce the shorthand
\begin{equation}
\label{ref-038}
	|p_1,\dots,p_n\rangle \equiv  \phi^\R(p_1)\cdots  \phi^\R(p_n)|0\rangle\,,
\end{equation}
but we emphasize that $p_i$ is generally off shell.

We will use the same symbol for operators and OPE coefficients in momentum space as for their position-space counterparts.
In particular, we emphasize that the OPE coefficient
$\tilde C_{ij}{}^k(q)$ is directly related to $\tilde C_{ij}{}^k(x)$ through a Fourier transform, which can straightforwardly be computed using
\begin{align}
	\int \frac{\rd^dq}{(2\pi)^d} \frac{e^{iqx}}{q^{2\alpha}}
	= \frac{\Gamma(\tfrac{d}{2}-\alpha)}{\pi^{d/2}4^\alpha \Gamma(\alpha)} \frac{1}{x^{2(d/2-\alpha)}}\,,
\end{align}
keeping the $\eps$-dependence in the exponent $\alpha$ before the Fourier transform.

  Since $\phi\times\phi\to\phi^2$ is the leading order in the $\phi\times\phi$ OPE, the Taylor expansion in small external momenta amounts to setting them to zero. \cref{ref-037} with $n=2$ in the hard region results in the simple prescription for obtaining the unnormalized OPE coefficient,
 \begin{equation}
 \label{ref-039}
 	\tilde\cOPE_{\phi\phi}{}^{\phi^2}(x) = \frac{1}{Z_{\phi^2}}\,\int_q e^{iqx}
 	\langle 0| \, \cO^R_\phi(q) \,  \cO^R_\phi(-q) \, |p_1=0,p_2=0\rangle\,,
 \end{equation}
 where we introduced the shorthand $\int_q = \int\frac{\rd^d q}{(2\pi)^d}$\,,
and the limit $p_1=p_2=0$ leads to the leading-order contribution in the hard-region expansion.
We chose the operators $\mathcal{O}^b_\phi(x) = \phi(x)$ and $\mathcal{O}^b_{\phi^2}(x) = \frac12 \phi^2(x)$.
With this choice, the tree-level matrix element is unity,
 $\langle 0|\cO^b_{\phi^2}(-p_1-p_2)|p_1,p_2\rangle_\text{tree} = 1$\,. The counterterm $Z_{\phi^2}$ cancels the IR divergences introduced by setting the momenta to zero in the matrix element.

 The momentum-space diagrams follow from the position-space ones of \cref{ref-012} by cutting the propagators that end on the spectator operator, which become the amputated external spectator fields:
 \begin{align}\label{ref-040}
    \OPEposgraph{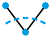} &\;\to\; \OPEgraph{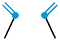} \ , &
    \OPEposgraph{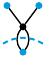} &\;\to\; \OPEgraph{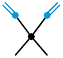}\,,
    \nn\\[2mm]
    \OPEposgraph{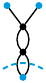} &\;\to\; \OPEgraph{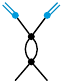}\,, &
    \OPEposgraph{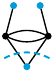} &\;\to\; \OPEgraph{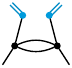}\,.
\end{align}
We emphasize that this cut does not put the propagators on shell, but the spectator momenta $p_i$ remain generic.
The double blue lines denote the momenta $q$ and $-q-p_1-p_2$ flowing into the operator insertions.

\paragraph{Leading order.}

At leading order, $\lambda^0$, there is one diagram (with two equivalent permutations),
\begin{align}\label{ref-041}
	\OPEgraph{graph-1} \ + (p_1\leftrightarrow p_2) =
	\int_q e^{iqx} \left( \delta(q+p_1) + \delta(q+p_2) \right)
	= 2 + O(xp_i)\,.
\end{align}
At leading order in the momenta, the permutations of the external legs are trivial and will be left implicit below. Due to the $\delta$-function, the Fourier transform only receives contributions from soft values of $q$. Such disconnected diagrams are therefore not relevant to a hard-momentum expansion, but they are crucial to obtain the correct OPE in position space,
\begin{equation}\label{ref-042}
    \tilde \cOPE_{\phi\phi}{}^{\phi^2}(x)\big|_\text{LO}=2
\end{equation}
(cf.\ \eqref{ref-020}).
We denote this matching diagrammatically as
\begin{align}
	\OPEgraph{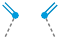} \  =  \ \EFTgraph{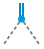}
	\ ,
\end{align}
to be used in subdiagrams at higher orders.

\paragraph{Next-to-leading order.}
At order $\lambda^1$, there is one diagram in the UV,
\begin{align}\label{ref-043}
	\OPEgraph{graph-2} \ = -(4\pi)^2\lambda\, \mu_{\rm MS}^{\eps} \int_q \frac{e^{iqx}}{q^2(q+p_1+p_2)^2}\,.
\end{align}
As in position space, the soft region of $q$ gives the leading-order coefficient times the one-loop correction to the matrix element with a $\phi^2$ insertion,
\begin{align}\label{ref-044}
	\OPEgraph{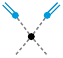} = -(4\pi)^2\lambda\, \mu_{\rm MS}^{\eps} \int_q \frac{
		1}{q^2(q+p_1+p_2)^2}+O(qx)
	\, = \left.\tilde \cOPE_{\phi\phi}{}^{\phi^2}(x)\right|_\text{LO}
	\EFTgraph{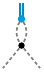} \, +O(qx)\,,
\end{align}
where we expanded the exponential in the Fourier transform, and we note that the factor 2 from the leading-order OPE coefficient and the symmetry factor $1/2$ of the loop diagram in the IR cancel.
As in position space, the soft regions match up consistently between both sides of the matching equation \eqref{ref-037}, thus not resulting in new information on the OPE coefficients.

The hard region is
\begin{align}
	\OPEgraph{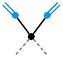} \ = \
	-(4\pi)^2\lambda\, \mu_{\rm MS}^{\eps} \int_q \frac{e^{iqx}}{q^4}
	&= \lambda \left[ \frac{2}{\varepsilon} + \log(\mu^2 x^2) + O(\varepsilon) \right].
	\label{ref-045}
\end{align}
The full integral~\cref{ref-043} is both UV and IR finite, but the method of regions separates this into two divergent integrals: the soft region~\eqref{ref-044} has a UV divergence, while the hard region~\eqref{ref-045} has an IR divergence.
Since their sum is finite, we identify the pole term in~\eqref{ref-045}
as the leading-order OPE coefficient times the one-loop term in the counterterm to $\mathcal{O}_{\phi^2}$. Remarkably, the momentum-space diagram needed to compute this one-loop counterterm is at tree level, while the Fourier transform provides the $1/\eps$ poles.
The remaining finite part of Eq.~\eqref{ref-045} determines the OPE coefficient at next-to-leading order, as in \cref{ref-026}.

\paragraph{Next-to-next-to-leading order.}

The last two diagrams in Eq.~\eqref{ref-040} contribute at order $\lambda^2$. As in position space, every region with at least one soft loop momentum matches exactly onto a loop correction to the right-hand side in \cref{ref-037} multiplied by a lower-order OPE coefficient. These regions therefore cancel in the matching, and the OPE coefficient can be obtained from propagator-type integrals in the all-hard region in the full theory matched onto the tree-level term in the EFT:
\begin{align}
	\OPEgraph{graph-1-region}
	+ \OPEgraph{graph-2-region-2} + &
	\OPEgraph{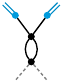}+
	2\OPEgraph{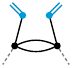}+
	\OPEgraph{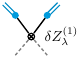}
		= \tilde \cOPE_{\phi\phi}{}^{\phi^2}(x) \, Z_{\phi^2}
		 \, \EFTgraph{vertex-1-ope}
		\,.
\end{align}
One diagram in the soft region worth highlighting is
\begin{align}\label{ref-046}
	\OPEgraph{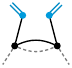} \ \, \propto \EFTgraph{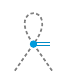} = 0\,,
\end{align}
which vanishes because it is a scaleless diagram after contracting the hard region to a vertex.
We note that Eq.~\eqref{ref-046} involves the order $\lambda^2$ matching onto a $\phi^4$ operator. Although this term is scaleless at the current order, such contributions do exist in partially soft regions at higher orders.

\paragraph{General procedure in momentum space.}
These features generalize to other operators and to all orders. The diagrams on the left-hand side of \cref{ref-037} take the form
\begin{align}
\langle 0|\cO_i^\R(q)\,\cO_j^\R(-q-\sum_{i=1}^np_i)|p_1,\ldots,p_n \rangle =
    \sum_\Gamma \vcenter{\hbox{\includegraphics[height=2cm]{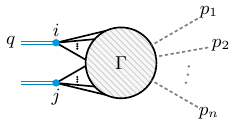}}}\,.
\end{align}
Using the method of regions, the momentum integrals from loops are separated into hard and soft contributions. The subgraph containing all hard loop momenta and the flow of $q$ is called $\gamma$. All external momenta to $\gamma$
except $q$
are soft, and all propagators in $\gamma$ are Taylor expanded in these variables.

As a result of the Taylor expansion prescribed by the method of regions, the integral for $\gamma$ has only one external scale $q$,
and it has polynomial dependence on its external momenta.
Diagrammatically, this asymptotic expansion takes the form
\begin{align}
\label{ref-047}
\mathcal{T}_\gamma\,\vcenter{\hbox{\includegraphics{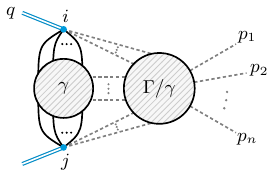}}}
&=\sum \left[\vcenter{\hbox{\includegraphics{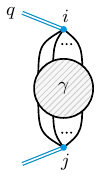}}}
	\circ
    \vcenter{\hbox{\includegraphics[height=2cm]{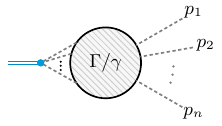}}}
    \right]
\end{align}
where $\mathcal{T}_\gamma$ implements the Taylor expansion in the soft external scales of $\gamma$, such that it becomes polynomial in these variables and the only integrals in $\gamma$ are propagator-type, while the complement diagram $\Gamma/\gamma$ only contains soft scales.
For individual diagrams, $\mathcal{T}_\gamma(\gamma)$, defined as the result of hard-region integration, is a local (i.e.~polynomial) function of the kinematics, and can thus be seen as a vertex insertion, indicated by the blue vertex in the contracted graph.
In this way, each term in the sum in Eq.~\eqref{ref-047} factorizes into a hard-region integral with external scale $q$ and a contribution to the soft-region matrix element with external scales $p_i$.
Upon summing over all diagrams and permutations,\footnote{In more detail,
the contributing hard subgraphs are all asymptotically irreducible diagrams; see Ref.~\cite{Smirnov:2002pj} for a systematic treatment in terms of the expansion by subgraphs.
 }
these contributions combine into the OPE coefficients multiplied by the Feynman rules of local operators and their correlation functions are reproduced by the soft contributions from the original integrals.

In the sum over regions,
the region in which all loop momenta are hard allows for a simple extraction of the OPE coefficients by matching to tree-level diagrams,
\begin{align}
	&\left.\langle 0|\,\cO^R_i(q)\,\cO^R_j(-q-\textstyle\sum
	p_i)\,|p_1,\ldots,p_n \rangle\right|_{\text{hard loops}}
	= \sum_{k} \tilde C_{ij}{}^k(q) \, \langle0|\cO_k^R(-
	{\textstyle\sum
		p_i})|p_1,\ldots,p_n \rangle_\text{tree}
	\nn\\&\hspace{3cm}
	\displaybreak[0]=
	\sum_{k} \tilde C_{ij}{}^k(q)
		\left(
	\vcenter{\hbox{\includegraphics[height=1.5cm]{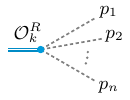}}}
	+
	\vcenter{\hbox{\includegraphics[height=1.5cm]{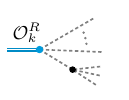}}}
	\hspace{-2mm}+ \, \ldots \,
	\right),
	\label{ref-048}
\end{align}
where the ellipsis denotes other tree-level diagrams with $n$ external fields and an insertion of $\cO_k^R$. This is the momentum space counterpart to the ``hard-loop'' prescription in \cref{ref-035}. Note that $\cO_k^R$ may contribute to multiple diagrams if the counterterm matrix mixes operators with different numbers of fields, since $\cO_k^R = Z_{kl}\,\cO_l^b$.
By mapping these operators with $n$ fields onto a basis, we can identify the individual OPE coefficients.
This basis projection can be simplified by convenient choices of the kinematics.
For example, momentum conservation ($\sum_i p_i=0$) sets total derivative operators to zero on the right-hand side.

With generic off-shell external kinematics, $p_i^2\neq 0$, it is possible to simplify the extraction further by restricting the left-hand side correlation function to \emph{one-soft-particle-irreducible} (1SPI) diagrams, which are diagrams without propagators that depend only on the soft momenta $p_i$. In this case, only the contact term diagram appears on the right-hand side.
However, working with off-shell kinematics requires the inclusion of EOM-proportional operators in the basis.
Alternatively, it is possible to use on-shell kinematics, $p_i^2=0$ (viewed as a formal projection in Euclidean spacetime), such that equation-of-motion operators have vanishing contributions. As in EFT matching, this requires including one-soft-particle-reducible (1SPR) diagrams and matching onto the full tree-level amplitude in the IR.
We discuss this in more detail in Sec.~\ref{ref-076}.

\paragraph{Matching between UV and IR divergences.}
	 The operators $\cO_i^\R$, $\cO_j^\R$ and $\cO_k^\R$ are all renormalized such that both sides of \eqref{ref-013} and \eqref{ref-037} are finite at separated points.
	Importantly,
    the hard-region expansion introduces spurious infrared divergences, which are $1/\varepsilon$ poles that agree exactly with the UV counterterm in
	${\cO^R_k = Z_{kl}\,\cO^b_l}$\,.
    This constitutes an efficient way to compute the counterterms to composite operators, or it provides a strong cross-check on the OPE calculation.
	An OPE-based renormalization approach was recently used to compute anomalous dimensions in scalar theories~\cite{Huang:2024hsn}, and has been extended to scalar QED~\cite{Huang:2026jnx} and to operator mixing~\cite{Zhang:2026bex}.
Since we
formulate the OPE in position space, the additional poles in the Fourier transform allow us to extract $L$-loop counterterms from computing only $(L-1)$-loop massless propagator-type integrals.
We use this efficient approach to compute new five-loop anomalous dimensions of operators with an arbitrary number of derivatives in Sec.~\ref{ref-119}.

\paragraph{Conformal fixed point.}
So far, we have kept the $x$-dependence of $\tilde \cOPE_{ij}{}^{k}(x)$ absorbed into the definition of this coefficient. When the coupling is tuned to a conformal fixed point, such as the Wilson--Fisher fixed point to be reviewed in Sec.~\ref{ref-062}, the $x$-dependence is completely fixed by conformal symmetry.
For example, for three scalar operators,
\begin{align}
	\tilde \cOPE_{ij}{}^k(x) = \frac{\tilde \cOPE_{ij}{}^k}{x^{\Delta_i + \Delta_j - \Delta_k}}\,.
\end{align}
In particular, this means that the logarithms $\log (\mu^2x^2)$ at each order in CFT are determined by the scaling dimensions, while in more general QFTs there are also logarithms with coefficients proportional to the beta functions of the couplings.
In the example above, the logarithm at next-to-leading order in Eq.~\eqref{ref-026} follows from expanding $1/x^{2\Delta_\phi-\Delta_{\phi^2}}$, and therefore the constant $\tilde \cOPE_{\phi\phi}{}^{\phi^2}$ receives no correction at order $\lambda$.\footnote{ For completeness, we note that the \emph{normalized} OPE coefficient in CFT does receive an order $\eps^1$ correction from the normalization of the operators.}

To apply our OPE method in CFT, we need one more ingredient besides tuning the coupling to the fixed point: to identify the correct basis in the EFT that will reduce to the CFT basis of primary operators at the fixed point, with the appropriate operator normalizations. We review this in Sec.~\ref{ref-062}, after discussing an all-order formulation of the OPE, including the hard-loop prescription.

\section{All-order framework}\label{ref-049}

In this section, we will use the path integral to establish the statement from Sec.~\ref{ref-005} that the OPE coefficients are determined by the hard loops only, while the soft regions reproduce the matrix elements of the local operators in the OPE. Our all-order proof is very similar to the standard arguments in Ref.~\cite{Weinberg:1996kr} which apply to a generic quantum field theory. But as Ref.~\cite{Weinberg:1996kr} admits, the proof was not rigorous because of the explicit separation between the hard and soft regions and the boundary conditions of the field.
We will use dimensional regularization and justify the treatment by the method of regions, which has been proven to hold in Euclidean limits \cite{Jantzen:2011nz,Smirnov:2002pj} and we will take it as an input.
We will again consider a generic QFT below with the standard kinetic term, without restricting the discussion to CFTs.

Recall that when we evaluate the correlation functions in Eqs.~\eqref{ref-013} and \eqref{ref-037}, all the integrals will be split into the sum of hard and soft regions, defined by Eq.~\eqref{ref-008}. It is convenient to do this at the field level.
In the spirit of EFT matching, let us first decompose the field $\phi$ into a soft background $\phib$ and a hard-region field $\eta$
\begin{equation}\label{ref-050}
	\phi=\phib+\eta\,.
\end{equation}
Here $\phib$ is defined to have momentum in the soft region, while $\eta$ has momentum in the hard region,
\begin{align}
	\phib(x) =& \int_{\rm soft} \frac{\rd^dk}{(2\pi)^d}\, e^{-ikx} \,\phi(k)
    \,, &&
	\eta(x) = \int_{\rm hard} \frac{\rd^dk}{(2\pi)^d}\, e^{-ik x} \,\phi(k)
    \,.
\end{align}
The original field is then given by the sum of Fourier transforms in all regions, Eq.~\eqref{ref-050}.
In contrast to EFT matching, we emphasize that the distinction between hard and soft field modes is dictated by the kinematics of the correlation function under consideration, rather than by an intrinsic hierarchy of scales in the theory.
One should therefore view the decomposition~\eqref{ref-050} as a bookkeeping tool for the calculation of correlation functions, as opposed to a separation of degrees of freedom at the level of the theory.

Let us first consider the kinetic part of the action, which is split into
\begin{align}\label{ref-051}
	\Skin[\phi] =
	\int \rd^d y\, \frac{1}{2} (\partial \phi)^2
	=\Skin[\phib] + \Skin[\eta]\,.
\end{align}
There is no cross term between $\phib$ and $\eta$
since the kinetic term is diagonal in momentum space.
The free propagator of $\eta$ in position space is
\begin{equation}
\label{ref-052}
	\vev{\eta(y_1) \,\eta(y_2)}_0
	= \int_{\rm hard}\; \frac{\rd^dp}{(2\pi)^d}\; \frac{e^{ip(y_1-y_2)}}{p^2}
   =\begin{cases}
		G(y_1-y_2)\,, & y_1 \textrm{ and } y_2 \in \textrm{hard} \\[5pt]
        0\,, & y_1 \textrm{ or } y_2 \in \textrm{soft}
	\end{cases}\ .
\end{equation}
It has support only when $y_{1}$ and $y_2$ are both in the hard region.
If either $y_{1}$ or $y_2$ is in the soft region, the integral vanishes by the random phase approximation. Therefore,
the field $\eta$ is hard in momentum space and has support only in the hard position region,
$y_i \sim x$. This observation will be crucial for the factorization.
On the other hand, the propagator of $\phib$ vanishes when $y_1$ and $y_2$ are \emph{both} in the hard region,
\begin{align}
\label{ref-053}
	\vev{\phib(y_1) \,\phib(y_2)}_0
	= \int_{\rm soft}\; \frac{\rd^dp}{(2\pi)^d}\; \frac{e^{ip(y_1-y_2)}}{p^2}
    =\begin{cases}
		0\,, & y_1 \textrm{ and } y_2 \in \textrm{hard} \\[5pt]
        G(y_1-y_2)\,, & \quad y_1 \textrm{ or } y_2 \in \textrm{soft}.
	\end{cases}\ .
\end{align}
If both $y_{1}$ and $y_2$ are hard, we can expand the phase as a polynomial $e^{ip(y_1-y_2)} = 1+{ip(y_1-y_2)}+\ldots$, and the integral of $p$ becomes scaleless. But the propagator of $\phib$ is non-vanishing when either $y_{1}$ or $y_2$ is in the soft region. We thus conclude that $\phib$ has non-zero contributions in both hard and soft regions in position space, in contrast to $\eta$, which is restricted to the hard region only. But there is no dynamics of $\phib$ within the hard position region since its propagator vanishes: $\phib$ behaves as a background field in the hard region.

For the local operators inserted in the correlation function, we can represent $\cO_i(x)$ and $\cO_j(0)$ in the path integral by the  fields and their derivatives
\begin{align}
	\phi(0)&=\phib(0)+\eta(0)\,, \\
	\phi(x)&=\phib(x)+\eta(x)
	=\sum_{n=0}^{\infty}\frac{1}{n!}\,x^{\mu_1}\!\cdots x^{\mu_n}\,
	\partial_{\mu_1}\!\cdots\partial_{\mu_n}\phib(y)\Big|_{y=0}
	+\eta(x) \nn \\
	&\equiv\cT \phib(x)+\eta(x)\,. \label{ref-054}
\end{align}
where we introduce the Taylor expansion operator $\cT$.
Both hard and soft fields are present at the origin and position $x$, but we can perform the Taylor expansion in the $x$ dependence of $\phib$, since $x\cdot \partial \phib \sim x\cdot k \phib \ll \phib$\,. In contrast, we cannot perform the Taylor expansion on $\eta$ since $x\cdot k \sim 1$ when $k$ is in the hard region.
For the operator $\cO_m(z)$, we can ignore the contribution from $\eta(z)$ since its propagator vanishes as per Eq.~\eqref{ref-052}. We are left with only the $\phib$ contribution,
\begin{align}
	\cO_m( \phi(z)) = \cO_m( \phib(z))\,.
	\label{ref-055}
\end{align}
Similarly, we can also split the interacting part of the action as
\begin{align}
	\Sint&=\int\!\rd^dy\;\cL_{\rm int}(\phi) \nn \\
	&=
	\int_{\rm hard}\!\!\; \rd^dy\;
	\cL_{\rm int}(\phib+\eta)
	+\int_{\rm soft}\!\!\; \rd^dy\;
	\cL_{\rm int}(\phib) \nn \\[2pt]
	&\equiv\Sh[\phib+\eta]+\Ss[\phib] \,, \label{ref-056}
\end{align}
where $\Sh$ is the hard-region interaction that depends on both $\phib$ and $\eta$, and $\Ss$ the soft-region interaction that depends on only $\phib$ for the same reason as in Eq.~\eqref{ref-055}.

We apply this setup to the three-point correlation function,
\begin{equation}
	\vev{\cO^R_i(x)\,\cO^R_j(0)\,\cO^R_m(z)}
	=\frac{\displaystyle\int\!\cD\phi\;\cO^R_i(x)\,\cO^R_j(0)\,\cO^R_m(z)\;e^{-S[\phi]}}
	{\displaystyle\int\!\cD\phi\;e^{-S[\phi]}} \,.
\end{equation}
The derivation below also applies to the momentum-space calculation in Eq.~\eqref{ref-037}. We split the path integral measure as $\cD\phi = \cD\phib \cD\eta$.
Inserting \eqref{ref-051}, \eqref{ref-055} and \eqref{ref-056} leads to
\begin{equation}\label{ref-057}
	\vev{\cO^R_i(x)\,\cO^R_j(0)\,\cO^R_m(z)}
	=\frac{\displaystyle\int\!\cD\phib\;A_{ij}[\phib;x]\;
		\cO^R_m(\phib(z))\;e^{-\Ss[\phib]-\Skin[\phib]}}
	{\displaystyle\int\!\cD\phib\;B[\phib]\;
		e^{-\Ss[\phib]-\Skin[\phib]}} \,,
\end{equation}
where the two hard functionals are defined by
\begin{align}
	A_{ij}[\phib;x]&=\int\!\cD\eta\;\cO^R_i(\phi(x))\,\cO^R_j(\phi(0))\;
	e^{-\Sh-\Skin[\eta]}\,,\nn\\
	B[\phib]&=\int\!\cD\eta\;e^{-\Sh-\Skin[\eta]} \,.
\end{align}
When we evaluate the hard functional $A_{ij}[\phib;x]$ in terms of diagrams, it also contains disconnected subdiagrams that are not attached to $\cO_i(x)$ or $\cO_j(0)$. Such components are precisely the diagrams of $B[\phib]$, which exponentiate and factor out:
\begin{equation}
	\label{ref-058}
	A_{ij}[\phib;x]=F_{ij}[\phib;x]\;B[\phib]\,,
\end{equation}
where $F_{ij}$ is the sum of diagrams in which every connected
component is attached to $\cO_i(x)$ or $\cO_j(0)$, or both.\footnote{The diagrams that are not connected to both $\cO_i(x)$ and $\cO_j(0)$ are scaleless, as in the example in Eq.~\eqref{ref-031}, but we keep them for now.}
For the hard functional $B[\phib]$, the background dependence only enters through the interaction $\Sh$.
However, by definition of $B[\phib]$, the hard propagator of $\eta$ cannot attach to the hard external positions $x$ and $0$. In addition, the background $\phib$ can be written as the Taylor expansion in this region as shown in Eq.~\eqref{ref-054}. Therefore, the integrals for $\phib$-dependent diagrams in $B[\phib]$ have no external scales and vanish. We find
\begin{align}\label{ref-059}
	B[\phib] = B[0]\,,
\end{align}
which thus cancels between the numerator and denominator in Eq.~\eqref{ref-057}.

Applying Eqs.~\eqref{ref-058} and \eqref{ref-059} to Eq.~\eqref{ref-057}, the three-point function reduces to
\begin{align}
	\vev{\cO^R_i(x)\,\cO^R_j(0)\,\cO^R_m(z)}
	&=\frac{\displaystyle\int\!\cD\phib\;F_{ij}[\phib;x]\;
		\cO^R_m(\phib(z))\;e^{-\Ss[\phib]-\Skin[\phib]}}
	{\displaystyle\int\!\cD\phib\;
		e^{-\Ss[\phib]-\Skin[\phib]}} \nn \\
	&= \langle F_{ij}[\phib;x]\, \cO^R_m(\phib(z)) \rangle\,.
	\label{ref-060}
\end{align}
Since the hard field $\eta$ has been fully integrated out, we identify the result as the two-point correlation function $\langle F_{ij}[\phib;x]\, \cO^R_m(\phib(z)) \rangle$ in the last equality. In the functional $F_{ij}[\phib;x]$, we use the Taylor expansion~\eqref{ref-054} to write the results as a local function of $\phib(0)$ and its derivatives with $x$-dependent prefactors.
This yields the definition of the OPE:
\begin{equation}
		F_{ij}[\phib;x]   =\frac{\displaystyle\int\!\cD\eta\;\cO^R_i(\phi(x))\,\cO^R_j(\phi(0))\;
			e^{-\Sh-\Skin[\eta]}}
		{\displaystyle\int\!\cD\eta\;e^{-\Sh-\Skin[\eta]}}
		\; \equiv \;
        \sum_{k}\tilde C_{ij}{}^{k}(x)\;\cO^R_k(\phib(0))\,,
        \label{ref-061}
\end{equation}
where the functions of $\phib(0)$ and its derivatives are identified as local operators $\cO_k^\R$.
This shows that the OPE is given by integrating out the hard-region field $\eta$. The integrals in $F_{ij}$ only depend on the hard scale $x$ and are therefore propagator-type integrals.

As we saw in the example in Sec.~\ref{ref-005}, the hard region by itself has IR divergences even after we include the renormalization factors in $\cO^R_i(\phi(x))$ and $\cO^R_j(\phi(0))$.
This divergence generates the renormalization factor of $\cO^R_k(\phib)(0)$ in Eq.~\eqref{ref-061}.
This is the procedure we used in Sec.~\ref{ref-005}, e.g., see Eq.~\eqref{ref-025}.
The OPE coefficient $\tilde C_{ij}{}^{k}(x)$ is then finite.

Let us now relate the all-order framework to the hard-loop prescription discussed at the end of Sec.~\ref{ref-012}. Since the OPE in Eq.~\eqref{ref-061} does not depend on the soft interaction $\Ss[\phib]$, we can set the couplings in $\Ss[\phib]$ to other values for our convenience. One convenient choice is to set $\Ss[\phib]=0$, i.e., we evaluate the correlation function $\langle F_{ij}[\phib;x]\, \cO^R_m(\phib(z)) \rangle$ in Eq.~\eqref{ref-060} in the free theory. This is the choice we made in the $\phi\times \phi \rightarrow \phi^2$ example in Sec.~\ref{ref-005}. The problem with this choice is that we cannot project out the EOM-proportional operators of the \emph{interacting} theory in Eq.~\eqref{ref-061}, since we evaluate the correlation function in the free-theory limit.
A simple solution to this problem is to consider the classical limit of the path integral of $\phib$ in Eq.~\eqref{ref-060}, i.e., including  only loops in the hard region. The hard-loop prescription is sufficient to project out the EOM-proportional operators while still keeping the soft-region calculation simple.
In this prescription, we should keep the classes of diagrams in Eqs.~\eqref{ref-035} and \eqref{ref-048} in the soft region.

The path-integral approach is an all-order proof of the OPE coefficients and the hard-region integration. It applies to very general interactions not limited to conformal fixed points.
While there is no explicit reference to a perturbative expansion, our derivation relies on a standard quadratic kinetic term and the corresponding Wick contractions with free-theory propagators.
We leave the full nonperturbative generalization to future work.

\section{Wilson--Fisher CFT setup}
\label{ref-062}
In this section, we review the basic concepts underlying perturbative calculations in CFT.
We focus on the Wilson--Fisher fixed point of the Ising CFT for simplicity, but this review also applies to other fixed points. For a comprehensive review of the $\eps$-expansion in perturbative CFTs, see for example \cite{Henriksson:2022rnm,Sannino:2026ena} and references therein.

\subsection{The Wilson--Fisher fixed point}
The simplest example, and the one we will mostly focus on, is the Ising CFT in $d=4-\eps$ dimensions, which is the weakly coupled fixed point of the single-scalar Lagrangian~\eqref{ref-010}. In three dimensions, it describes critical phenomena in systems such as uniaxial magnets and fluids.
Scalar theories with more general global symmetries can be obtained by taking $n$ scalars $\phi^a$ with flavor indices $a=1,\ldots,n$ interacting through an arbitrary tensor coupling, $\lambda^{abcd}\phi^a\phi^b\phi^c\phi^d$. The case $n=1$ is the Ising CFT.

In the
${\rm MS}$ scheme and in the modified ${\rm MS}$ scheme we use, defined at the end of the introduction,
the $\beta$-function of the single-scalar theory~\eqref{ref-010} is
\begin{align}
    \beta(\lambda) = -\varepsilon\,\lambda + 3\lambda^2 -
    \frac{17}{3}\lambda^3 + \left(12\zeta_3 +\frac{145}{8}\right)\lambda^4 +\ldots+O(\lambda^9)\,,
\end{align}
which is known up to seven loops~\cite{Schnetz:2016fhy,Schnetz:2022nsc}.
We employ the notation $+\ldots+O(\lambda^n)$ to indicate that results up to order $\lambda^{n-1}$ are known, but omitted for brevity.
In $d=4$ (i.e.\ $\varepsilon=0$) the coupling is classically marginal and becomes marginally irrelevant under quantum effects, meaning the theory flows to the free theory in the IR. For $\eps>0$, the $\beta$-function acquires a non-trivial IR fixed point known as the Wilson--Fisher fixed point, where the $\beta$-function vanishes, $\beta(\lambda_*) = 0$. For the single-scalar theory, the Wilson--Fisher fixed-point coupling is
\begin{align}
    \lambda_* = \frac{\varepsilon}{3} + \frac{17\,\varepsilon^2}{81} + \left(\frac{709}{17496} - \frac{4}{27}\zeta_3\right)\eps^3 + \ldots + O(\varepsilon^8)\,,
  \label{ref-063}
\end{align}
which can be obtained from the known seven-loop $\beta$-function.
Analogous expressions exist for the $O(n)$ model (see~\eqref{ref-137}) and for more general symmetry groups.

  Throughout this paper, we evaluate correlation functions in
  $d=4-\varepsilon$ dimensions
  as power series in the renormalized coupling $\lambda$, retaining also higher positive powers of $\eps$ in the results.
  We substitute $\lambda = \lambda_*$ at the end of the calculation, resulting in a power series in $\eps$ which is known as the $\eps$-expansion. This has a practical motivation: it allows us to identify $1/\eps$ poles and the counterterms order by order in $\lambda$, which would otherwise be obscured if we worked at the fixed point from the beginning, therefore allowing for consistent renormalization of the theory.

\subsection{CFT data}
The spectrum of local operators in a CFT can be organized into multiplets which are irreducible representations of the conformal algebra. Each conformal multiplet is labeled by the scaling dimension $\Delta_i$ and spin $\ell$ of the lowest-weight operator $\cO_i(x)$, called the primary operator, defined such that
\begin{align}
\label{ref-064}
    [K_\mu, \cO_i(0)] = 0\,,
\end{align}
where $K_\mu$ is the generator of special conformal transformations. The remaining operators in the multiplet are called the descendants, obtained by acting with derivatives on the primary,
$\{\partial_{\mu_1}\cO_i,\cdots,\,\partial_{\mu_1}\!\ldots\partial_{\mu_k}\cO_i,\,\cdots\}$, with scaling dimensions shifted by an integer $\Delta_i+k$. Similarly, correlation functions involving descendants do not encode independent physical information, but can be obtained from those of the associated primary by differentiation. It is therefore sufficient to specify the CFT data---the spectrum and the OPE coefficients---for the primary operators only.

Scaling dimensions are the eigenvalues of operators under dilatations $x\to\rho x$,
\begin{align}
\label{ref-065}
    \mathcal{O}_i(\rho x) = \rho^{-\Delta_i}\mathcal{O}_i(x) \,,
\end{align}
which in perturbative CFT we split into a free-theory part and an anomalous dimension,
\begin{align}
    \Delta_i = \Delta^{(0)}_i + \gamma_i(\eps) \,,
\end{align}
where $\Delta_{\cO_{\phi^k\partial^n}}^{(0)} = k(1-\tfrac{\varepsilon}{2})+n$ for an operator with $k$ fields and $n$ derivatives in the free theory.

Conformal symmetry constrains the two-point function of primary operators to be diagonal. For scalar primary operators the two-point function has the form
\begin{equation}
\label{ref-066}
    \langle \tilde\cO_i(x) \,
    \tilde\cO_j(0)\rangle = \frac{N_i^2 \,\delta_{ij}}{x^{2\Delta_i}}\,,
\end{equation}
where $N_i$ is a constant which can be normalized to unity.
For operators in non-trivial Lorentz representations, there is an additional scale-independent tensor structure.
In the CFT literature, it is customary to fix the remaining freedom by working with unit-normalized operators ${\cO}_i(x) = \tilde\cO_i(x)/N_i$, such that
\begin{equation}
\label{ref-067}
    \langle \cO_i(x)\,
    \cO_j(0)\rangle = \frac{\,\delta_{ij}}{x^{2\Delta_i}}\,,
\end{equation}
where we distinguish primary operators with generic normalizations from those with unit-normalized two-point functions by including tildes on the former.
Since OPE coefficients depend on the normalization of operators,
our final results will unambiguously be presented for normalized operators.
Starting from a generic basis, this requires computing the constants $N_i$ as an expansion in powers of $\eps$.

Similarly, conformal symmetry implies that the three-point function of scalar primaries is fixed up to a constant,
\begin{equation}
\label{ref-068}
    \langle  \cO_i(x_1)
    \,\cO_j(x_2)
    \,\cO_k(x_3)\rangle
    =\frac{\cOPE_{ijk}}{x_{12}^{\Delta_i+\Delta_j-\Delta_k}x_{23}^{\Delta_j + \Delta_k - \Delta_i}x_{13}^{\Delta_i +\Delta_k-\Delta_j}}\,,
\end{equation}
with $x_{ij}=|x_i-x_j|$, and similarly for other Lorentz representations; see e.g.~\cite{Costa:2011mg,Costa:2014rya}.
This defines the OPE coefficient $C_{ijk}$, which is fully symmetric in its indices and renormalization scheme independent. By applying the OPE repeatedly, higher-point correlation functions of primaries can be reduced to two- and three-point functions, which are entirely determined by the scaling dimensions, spins and OPE coefficients.

\subsection[Primary operators in the \texorpdfstring{$\eps$}{eps}-expansion]
{Primary operators in the \texorpdfstring{\boldmath$\eps$}{eps}-expansion}
\label{ref-069}
For future convenience we define the bare composite operators of the form $\phi^k$ with the following overall factors:
\begin{align}
\label{ref-070}
    \cO^b_{\phi^k}=\frac{(4\pi)^{k-2}}{k!}\phi^k,
\end{align}
where $\phi$ is the canonically normalized bare field in \cref{ref-010}, with $\cO^R_{\phi^k}$ denoting the renormalized operators.
As we will review shortly, diagonalizing the mixing matrix yields the mixing coefficients $\alpha_{ij}(\lambda)$, such that the operator
\begin{align}\label{ref-071}
    \tilde\cO_i=\cO^\R_i+
    \alpha_{ij}(\lambda)\,\cO^\R_j,
\end{align}
at the fixed point is an eigenstate of the dilatation operator in the interacting theory.
Here the operator on the left-hand side is a renormalized primary operator, which we denote without superscript ${}^\R$.
Generally, the sum over $j$ includes all operators with the same dimension as $\cO_i^\R$ in the $\eps\to0$ limit.
However, the diagonalization of the dilatation operator is simplified due to off-diagonal zeros in the counterterm matrix related to total derivatives and EOM-proportional operators.

We will consider the case of Eq.~\eqref{ref-071} which reduces to $\cO_{\phi^k}^\R$ in the free-theory limit, with normalization as in \eqref{ref-070}.
Its two-point function at the fixed point takes the form
\begin{align}
    \langle \tilde\cO_{\phi^k}(x) \, \tilde\cO_{\phi^k}(0)\rangle=&\vcenter{\hbox{\includegraphics[scale=1.15]{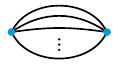}}}+\vcenter{\hbox{\includegraphics[scale=1.15]{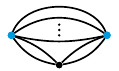}}}
    +\,\ldots
    \,=\frac{N_k^2(\eps,\mu)}{x^{2\Delta_k}}\,,
    \label{ref-072}
\end{align}
where $N_k(\eps,\mu)$ is a scheme-dependent constant. Working with unit-normalized operators $\cO_i$ absorbs this scheme-dependence into the normalization factor and allows us to extract the scheme-independent CFT data. For convenience we factor out the free theory normalization
\begin{equation}
        N_k^2(\eps,\mu)=\frac{(4\pi)^{2(k-2)}}{k!\,[(d-2)S_d]^k}\,\frac{\mathcal{N}_k^2(\eps)}{\mu^{2\gamma_k}}\,,
    \qquad
    \gamma_k=\Delta_k-\frac{k}{2}(d-2)\,,
    \label{ref-073}
\end{equation}
where $S_d$ is the area of the unit sphere in $d$ dimensions. This defines $\mathcal{N}_k$ that encodes the perturbative corrections. We emphasize that the calculation of $N_k$ through Eq.~\eqref{ref-072} requires knowing the mixing coefficient $\alpha(\lambda)$ in \eqref{ref-071}.

\paragraph{\boldmath Example: the primary operator $\mathcal{O}_{\phi^4}$ in the interacting theory.}

Let us illustrate the determination of this mixing coefficient
at mass dimension four.
In the free single-scalar theory in $d=4-\varepsilon$ dimensions, and dropping EOM-proportional operators, there are two operators with dimension $4+O(\eps)$, which we take to be
\begin{align}
    \mathcal{O}_1^b = \mu^{\eps}\cO^b_{\phi^4}\,,
    &&
    \cO_{2}^b = -\partial^2(\cO^b_{\phi^2})\,,
\end{align}
where the bare operator $\cO^b_1$ is a primary operator in the free theory, while $\cO_2^b$ is a descendant of $\phi^2$.
The set $\{\cO_1^b,\cO_2^b\}$ also forms a basis of operators in the interacting theory. However, the renormalized operator $\cO^R_1$ is not a scaling operator of the interacting theory; the renormalization group mixes these operators as
\begin{align}
    \frac{d\,{\cO}_i^R}{d\log\mu} =
        -\tilde\gamma_{ij}\,\cO_j^R\,,
    &&
    \tilde\gamma = \begin{pmatrix}
        \tilde\gamma_{11}&\tilde\gamma_{12}\\0&\tilde\gamma_{22}
    \end{pmatrix}.
\end{align}
These counterterms have been previously determined up to four loops in Ref.~\cite[App.\,B]{Henriksson:2025vyi}. The renormalized operator $\cO_2^\R=Z_{22}\cO_2^b$ does not contain $\cO_1^b$ (i.e.\ $Z_{21}=0$).
The triangular form of $Z$ and $\tilde{\gamma}$ arises since total derivatives form a closed subspace under renormalization. Computationally, $\cO_2^b$ vanishes at zero insertion momentum, while ${\cO}_1^b$ does not, so UV divergences from insertions of $\cO_2^b$ cannot be renormalized by ${\cO}_1^b$.

As a result of the triangular form of $\tilde{\gamma}$, the scaling dimensions are simply
$\Delta_1 = d+\tilde{\gamma}_{11}$
and
$\Delta_2 = d+\tilde{\gamma}_{22}$, where
$\Delta_1=\Delta_{\phi^4}$ is the scaling dimension of the primary operator in the interacting theory, while $\Delta_2 = 2+\Delta_{\phi^2}$ is the dimension of the descendant of $\phi^2$.
The dimension $\Delta_1$ can be obtained from $\tilde{\gamma}_{11}$ only,
without knowledge of the mixing coefficient $\alpha(\lambda)$ (defined below),
through a calculation in which the insertion momentum is set to zero.
The eigenvectors corresponding to these eigenvalues are the scaling operators of the interacting theory, which take the form
\begin{align}
\label{ref-074}
    \tilde\cO_{\phi^4} = \cO^R_1
    + \alpha(\lambda)\,\cO_2^R\,,
    &&
    \tilde\cO_{\partial^2\phi^2} = \cO_2^\R\,,
\end{align}
with
\begin{align}\label{ref-075}
    \alpha(\lambda) = \frac{\lambda}{12}-\frac{25\,\lambda^2}{144}-\frac{97+48\zeta_3}{32}\lambda^3+O(\lambda^4)\,,
\end{align}
which is chosen to diagonalize the mixing matrix at the fixed point. In the basis  $\{\tilde\cO_{\phi^4},\tilde\cO_{\partial^2\phi^2}\}$, the mixing matrix becomes
\begin{align}
    \frac{d\,\tilde \cO_i}{d\log\mu}
    &= -\gamma_{ij}\tilde \cO_j\,,
    \nn\\
    \gamma
    &= \begin{pmatrix}
        \tilde\gamma_{11}\quad & \tilde\gamma_{12} + \alpha
        \,
        (\tilde \gamma_{22}-\tilde \gamma_{11})-\tfrac{d\alpha}{d\log\mu}\\
        0\quad&\tilde\gamma_{22}
    \end{pmatrix}=\begin{pmatrix}
        \tilde\gamma_{11}\quad & -\frac{\beta(\lambda)}{6}\left(1+\cdots\right)\\
        0\quad&\tilde\gamma_{22}
    \end{pmatrix},
\end{align}
which is diagonal at the fixed point where $\beta(\lambda_*) = 0$\,.
This means that $\tilde\cO_{\phi^4}$ is the primary operator of the interacting theory (given that $\cO_2^R$ is a total derivative).

With the coefficient $\alpha(\lambda)$ as in Eq.~\eqref{ref-075}, we find
\begin{align}
    \langle \tilde\cO_{\phi^4}(x) \, \tilde\cO_{\partial^2 \phi^2}(0)\rangle
    \propto \beta(\lambda)\,.
\end{align}
In fact, imposing that the two-point function between $\tilde\cO_{\phi^4}$ and $\tilde\cO_{\partial^2 \phi^2}$ vanishes at the fixed point (and at any renormalization scale $\mu$) provides an alternative way to derive the coefficient $\alpha(\lambda)$. Importantly, $\alpha(\lambda)$ is required to be $x$- and $\mu$-independent at the fixed point, such that imposing the vanishing of
$\langle \tilde\cO_{\phi^4}(x) \, \tilde\cO_{\partial^2 \phi^2}(0)\rangle$ requires diagonalizing the mixing matrix.

Besides the mixing coefficient, we must determine the normalization factor $N_{\phi^4}$ in $\cO_{\phi^4} = \tilde{\cO}_{\phi^4}/N_{\phi^4}$.
Through a direct calculation of the two-point function, we determined $N_{\phi^4}$ up to order $\lambda^2$, while we provide this factor up to order $\eps^3$ in Eq.~\eqref{ref-082}, determined through consistency relations between the unnormalized OPEs computed in different channels.

\section{Methods and implementation}

\label{ref-076}

In Sec.~\ref{ref-005}, we
described the extraction of OPE coefficients through two different approaches, in position space and in momentum space.
Most of the results presented in the following sections were computed in momentum space
by
matching matrix elements in the all-hard region, as prescribed by Eq.~\eqref{ref-048}.
We illustrated this method with the calculation of the
$\phi\times \phi\to \phi^2$ OPE coefficient
up to order $\lambda^2$ as a simple example in Sec.~\ref{ref-036}.
In this section, we discuss additional technical aspects relevant to more complicated cases, and we describe our implementation.

\subsection{Methods}

We first give a brief overview of our method to compute OPE coefficients in Wilson--Fisher theories,
before discussing specific aspects in more detail.
The normalized OPE coefficient
$C_{ijk}$
can be computed through different \emph{channels},
i.e.~
\begin{align}\label{ref-077}
    \cO_i\times \cO_j \to \cO_k\,, \qquad
\cO_i \times \cO_k \to \cO_j\,, \qquad \text{or} \qquad
\cO_j \times \cO_k \to \cO_i\,,
\end{align}
each depending on the normalizations of the operators in different ways.
In any channel, we compute correlation functions with insertions of the first two operators in the hard region,
together with additional spectator fields carrying soft momenta,
and match them onto the tree-level correlation function of the third operator.
Besides the channel, we need to fix the number of spectator fields in the matching equation
and Taylor expand up to the required order in the soft momenta $p_i$,
to isolate operators of interest from the full OPE.
After Taylor expanding in the soft momenta, we need to evaluate only massless propagator-type integrals with a single scale $q$, multiplied by a polynomial in the external momenta $p_i$, which we compute in momentum space and then Fourier transform to position space.
The spurious IR poles from the hard region expansion
reproduce the counterterms of the local operators in the OPE.
Setting the coupling to its fixed-point value and including the normalization of the operators then gives the OPE coefficient. Since the coupling is set to the fixed-point value at the end, the lower-loop contributions must be expanded to sufficiently high orders in $\eps$, such that all terms are to the desired order in the combined power counting $\lambda\sim \eps$.

\paragraph{Choice of OPE channel.}
Since the normalized OPE coefficient $C_{ijk}$ is symmetric in its indices, it can be computed through any of the three channels in Eq.~\eqref{ref-077}.
However, the operators on the two sides of the matching equation \eqref{ref-037} are treated differently, and the choice of channel may affect both the necessary integrals and the computational complexity.

Taking the channel $\cO_i \times \cO_j \to \cO_k$ for concreteness, the inserted operators $\cO_i$ and $\cO_j$ must be the full primary operators of the interacting theory constructed in Sec.~\ref{ref-069}.
In particular,
contributions from total-derivative terms are proportional to the large momentum $q$, and thus non-zero.
In contrast, the total-derivative terms in operator $\cO_k$ can consistently be neglected by employing the convenient choice of kinematics of the spectator fields with $\sum_{i=1}^n p_i=0$, which sets them to zero.
For example, the mixing of $\phi^4$ with $\partial^2 (\phi^2)$ in the primary operator
$\cO_{\phi^4}$ (see~\eqref{ref-074}) is not needed in the channel $\phi\times \phi \to \phi^4$, thereby simplifying this calculation.

In practice, we compute all channels to the highest loop order possible in our framework and use their consistency as an important check on the results, or to deduce the normalization of the operators, as described below.

\paragraph{Choice of kinematics and operator basis.}
As we discussed below Eq.~\eqref{ref-048}, the region in which all loop momenta are hard leads to the simple matching equation,
\begin{align}\label{ref-078}
	\left.\langle 0|\,\tilde \cO_i(q)\,\tilde \cO_j(-q-\textstyle\sum
    p_i)\,|p_1,\ldots,p_n \rangle\right|_{\substack{\text{hard loops}\\[0.3mm] \text{1SPI}}}
	=
	\sum_k \tilde C_{ij}{}^k(q) \,
\vcenter{\hbox{\includegraphics[height=1.5cm]{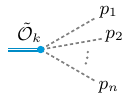}}} \ ,
\end{align}
when restricting the correlation function to 1SPI diagrams on the left-hand side. The right-hand side then only contains the contact term, such that only operators with $n$ fields contribute to the sum. Operators in the OPE with a different field content do contribute to partially soft regions, but they
have vanishing contributions in the all-hard region due to scaleless integrals, or they require 1SPR diagrams.
In particular, for $n=0$, which simply gives the two-point function of $\cO_i$ and $\cO_j$, the only non-zero contribution is due to the identity operator in the OPE.

When restricting to 1SPI diagrams, it is
important that the soft momenta $p_i$ are off-shell to allow for matching onto operators proportional to the EOM.
For instance, to determine the OPE coefficient $\tilde C_{\phi\phi}{}^{\phi^4}$, we consider Eq.~\eqref{ref-078} with $n=4$.
At this order, the right-hand side receives two contributions, one from the $\phi^4$-type primary operator, and one from the EOM-proportional operator of the form $\cO_\text{EOM}=\phi(\partial^2\phi - \frac{16\pi^2}{3!}\lambda \,\mu_{\rm MS}^{\eps}\phi^3)$. To disentangle these contributions, it is necessary to separately match onto the $\phi\partial^2\phi$-type operator using Eq.~\eqref{ref-078} with $n=2$ and off-shell kinematics.

As an alternative to Eq.~\eqref{ref-078},
one can include all 1SPR diagrams by performing the matching using the full tree-level amplitude as in Eq.~\eqref{ref-048}.
In this case, the soft momenta $p_i$ can be taken on-shell, such that EOM-proportional operators have vanishing contributions, and thus need not be included in the operator basis on the right-hand side.
The on-shell and off-shell approaches are equivalent and we employed both at low orders to test their consistency, while resorting to off-shell matching at high loop orders.
We give more details on the on-shell approach in App.~\ref{ref-155}.

\paragraph{Fourier transform and disconnected diagrams.}
The all-hard prescription of \eqref{ref-078}
selects the region in which all loop momenta are hard. The regions that contribute to the Fourier integral over $q$ require a separate argument related to disconnected diagrams,
as became apparent from the example in Sec.~\ref{ref-036}, which we will now discuss in more detail.

Similar to loop momenta, the Fourier-transform momentum $q$ is taken to be hard in connected diagrams.
Indeed, in the soft-$q$ region, the expansion of the phase
\begin{align}
    e^{iq\cdot x} = 1+ i\,q\cdot x- \tfrac12\,(q\cdot x)^2 + \ldots\,,
\end{align}
effectively identifies the two vertices of the inserted operators. In connected diagrams, the $q$ integral then becomes a loop integration which reproduces loop corrections to the matrix element of the local operator in the OPE, and therefore does not contribute to the OPE coefficients; see \eqref{ref-044} for an example.

In contrast, when the two insertions lie in different connected components,
the momentum $q$
is localized to the soft region due to momentum-conserving delta functions, $\delta^{(d)}(q-P)$, with $P$ the sum of a subset of external momenta $p_i$.
In this case,
the delta function contributes $e^{iPx}$ to the Fourier transform, whose constant term survives at non-zero separation and would be missed by a large-$q$ expansion.
Nevertheless, loop corrections to disconnected diagrams are scaleless and vanish in the all-hard region, such that only the leading-order disconnected diagrams give relevant soft contributions.

Conversely, the large-momentum expansion may result in polynomial $q$-dependence, generating terms with $\delta^{(d)}(x)$ or its derivatives. We will drop these so-called contact terms, keeping the separation $|x|$ small but non-zero.

\paragraph{Normalization of operators.}

As discussed in Sec.~\ref{ref-062}, we normalize the local primary operators $\cO_i(x) = \tilde \cO_i(x)/N_i$ such that their two-point functions have the unit normalization in \cref{ref-067}. The factor $N_i$ can therefore be computed from two-point functions of the unnormalized local operators $\tilde{\cO}_i$.
The normalized OPE coefficient is then given by
\begin{equation}
   \cOPE_{ijk} = \frac{N_k}{N_i N_j} \tilde \cOPE_{ij}{}^k\,,
    \label{ref-079}
\end{equation}
without summing over repeated indices.
Different OPE channels therefore generally give different unnormalized coefficients, but after including the normalization they must reproduce the same $\cOPE_{ijk}$.

This also provides another way to compute operator normalization factors. For example, combining the channels $\cO_i \times \cO_j \to \cO_k$ and $\cO_i \times \cO_k \to \cO_j$
gives
\begin{equation}
   \cOPE_{ijk}^2 = \left( \frac{N_k}{N_i N_j} \tilde \cOPE_{ij}{}^k\right)\left( \frac{N_j}{N_i N_k} \tilde \cOPE_{ik}{}^j\right),
\end{equation}
which is independent of $N_j$ and $N_k$.
We can thus determine $C_{ijk}$ from only the two unnormalized coefficients and $N_i$.
If $N_j$ is also known, we can subsequently use \eqref{ref-079} to determine $N_k$ (and vice versa).
These consistency conditions are useful as a check on the direct two-point function computation, or can be leveraged when the two-point function of $\tilde\cO_k$ requires a computation at a higher loop order than accessible.

\paragraph{Consistency checks.}

Our computational framework allows for several internal consistency checks, which we used throughout. First, after renormalization of the UV divergences of the full theory correlation function, the remaining $1/\eps$ poles of the hard region are IR divergences, which must reproduce the counterterms of the $\cO_k$ operator in the OPE, as explained in Sec.~\ref{ref-005}. This cancellation of poles provides an important check on every calculation, or alternatively an efficient way to compute these counterterms. Second, at the fixed point the logarithms $\log(\mu^2 x^2)$ must combine into a power law in $x$ determined by the scaling dimensions of the operators. Third, in cases where the normalizations are known independently, the agreement between different OPE channels discussed above is a non-trivial check, while in other cases we can instead use it to determine the normalizations. Finally, at low orders we compared the matrix element approach in momentum space with the direct calculation of three-point functions in position space, and all our results reproduce the previously known orders in the $\eps$-expansion; see \cite{Henriksson:2022rnm} for a comprehensive review and collection of known data. Further checks specific to individual results are discussed when we present them.

\subsection{Implementation}
All two-point functions, which are necessary to compute the normalization factors of primary operators, and correlation functions in the hard region can be computed from massless propagator-type integrals.
We used the diagram generator of Refs.~\cite{Kaneko:1994fd,Kaneko:2017wzd} implemented in \texttt{Form\,5}~\cite{Vermaseren:2000nd,Ruijl:2017dtg,Davies:2026cci}, and we included the \texttt{Form} programs \texttt{Opiter}~\cite{Goode:2024cfy} and
\texttt{Forcer}~\cite{Baikov:2010hf,Lee:2011jt,Ruijl:2017cxj} in our pipeline, for the tensor reduction to scalar integrals and their IBP reduction and evaluation, respectively.\footnote{For the calculation of two-point functions, a similar approach to ours was recently employed in Ref.~\cite{Prakash:2026rry}.}
We further benefited from the \texttt{Series} package for Laurent expanding our expressions in \texttt{Form}~\cite{MaierSeries}.

\begin{table}[t]
    \centering
    \caption{Number of diagram topologies for the
    $\phi^2\times\phi^2\to\phi^2$ OPE calculation. The first row includes all topologies that are not scaleless before applying the hard-region expansion, while the second row only includes those topologies that remain non-scaleless in the all-hard region.}
    \label{ref-080}
    \vspace{0.5em}
    \begin{tabular}{@{}lccccccc@{}}
  \toprule
  Loop order      & 0 & 1 & 2 & 3  & 4   & 5   & 6    \\
  \midrule
  Total           & 1 & 2 & 9 & 32 & 152 & 746 & 4273 \\
  Hard region     & 1 & 2 & 7 & 25 & 118 & 595 & 3517 \\
  \bottomrule
\end{tabular}
  \end{table}

Our implementation is efficient and versatile; it can evaluate the necessary Feynman integrals with arbitrary numerators up to four loops in momentum space.
For specific calculations involving only the operators $\phi$ and $\phi^2$, we additionally computed the relevant integrals at five and six loops using the \texttt{Maple}~\cite{maple} package \texttt{HyperlogProcedures}~\cite{Schnetz:HyperlogProcedures,Schnetz:2016fhy}.
In this case, the integral evaluation was implemented with the help of OpenAI Codex, following our \texttt{Forcer}-based approach for the hard-region expansion.
We validated the calculation with the following checks. Up to four loops, the \texttt{HyperlogProcedures} calculation agrees exactly with our \texttt{Forcer} calculation. Moreover, the IR poles in the all-hard region cancel consistently using the known counterterms through six loops. The OPE coefficient $C_{\phi\phi\phi^2}$ was computed in both channels, $\phi \times \phi \to \phi^2$ and $\phi\times \phi^2 \to \phi$, which involve the normalizations $N_\phi$ and $N_{\phi^2}$. These normalizations were computed from the two-point functions independently, so the agreement of the two channels up to six loops is a consistency check of the two channels and the two-point functions. Finally, the results are consistent with the transcendental structure discussed in Sec.~\ref{ref-081} below. The code, intermediate results and documentation for reproducing the computed OPE coefficients are provided in a supplementary archive.

All calculations were performed on standard laptop and desktop computers, using up to 24 cores. To give an idea of the size of the calculations, Table~\ref{ref-080} lists the number of diagram topologies contributing to the $\phi^2 \times \phi^2 \to \phi^2$ OPE calculation up to six loops, before and after restricting to the all-hard region.

Among the most computationally demanding calculations were the three- and four-loop OPE coefficients at high spins, considered in Sec.~\ref{ref-109}.
For example, the three-loop calculations for the OPE coefficient $\cOPE_{\phi^2\phi^2\cJ_\ell}$ at spins $\ell=\{32,\,34,\,36\}$ took roughly
$\{10,\,20,\,40\}$ hours, respectively. The four-loop calculation of $\cOPE_{\phi\phi \cJ_{14}}$ and $\cOPE_{\phi^2\phi^2\cJ_{14}}$
required approximately 11 and 21.5 hours of computation time, respectively.
Increasing the spin to $\ell=16$ raised these runtimes to approximately 88 and 142 hours.
Part of this increase reflects the growing cost of sorting large intermediate expressions and reading and writing temporary files, stages for which parallelization provides limited benefit.

\section{Results for scalar operators in the Ising model}\label{ref-081}
In this section, we present the results involving the scalar primary operators $\{\phi, \phi^2, \cO_{\phi^4}\}$ in the Ising CFT in $d=4-\eps$ dimensions. $\cO_{\phi^4}$ is the primary described in Sec.~\ref{ref-069} that approaches $\phi^4$ in the free theory limit (up to normalization).
The relevant single-scalar $\phi^4$ Lagrangian is given in Eq.~\eqref{ref-010}.

Throughout this results section, we will give the squared, normalized OPE coefficient evaluated at the fixed point.
All our results are also collected in the ancillary file, and an overview of the orders of previously known results and our new calculations is given in Table~\ref{ref-004}.

\paragraph{Normalizations.}
We give the normalizations $\mathcal{N}_k$ as defined in \eqref{ref-073}. The normalized OPE coefficients in \eqref{ref-079} involve the full $N_k$ including the free-theory factor.

From the self-energy of the field $\phi$ (i.e.~the one-particle-irreducible two-point function including finite terms) at seven loops~\cite{Schnetz:2022nsc}, we can extract its two-point function and thus the corresponding normalization factor $\mathcal{N}_\phi$ up to order $\eps^7$,
\begin{align}
    \mathcal{N}_\phi^2=1-\frac{13\,\eps^2}{432}-\frac{\eps^3}{46656}\left(1867+18\pi^2\right)+\ldots+O(\eps^8)\,.
\end{align}
Moreover, we computed the two-point function of $\phi^2$ using \texttt{HyperlogProcedures}~\cite{Schnetz:2016fhy,Schnetz:HyperlogProcedures} up to seven loops to extract $\mathcal{N}_{\phi^2}$,
\begin{align}
    \mathcal{N}^2_{\phi^2}=1-\frac{\eps}{3}-\frac{\eps^2}{648}\left(67+9\pi^2\right)-\frac{\eps^3}{69984}\left(8743+18\pi^2-10368\zeta_3\right)+\ldots+O(\eps^7)\,.
\end{align}

The computation of the normalization factor $N_{\phi^4}$ is more involved.
Instead of a direct calculation, we first computed the normalized OPE coefficient
$\cOPE_{\phi \phi \phi^4}^2$ from the product of the OPE coefficients in different channels,
\begin{equation}
\cOPE_{\phi\phi\phi^4}^2 =
\cOPE_{\phi\phi\phi^4} \cOPE_{\phi\phi^4\phi}
= \bigg( \frac{N_{\phi^4}}{ N^2_{\phi}}\tilde \cOPE_{\phi\phi}{}
^{\phi^4}\bigg) \bigg(
\frac{1}{N_{\phi^4}} \tilde \cOPE_{\phi\phi^4}{}^{\phi} \bigg)\,,
\end{equation}
such that the dependence on $N_{\phi^4}$ drops out. This normalization factor can in turn be extracted from either channel, e.g.\
\begin{equation}
\cOPE_{\phi\phi\phi^4}^2 = \bigg(
\frac{1}{N_{\phi^4}} \tilde \cOPE_{\phi\phi^4}{}^{\phi} \bigg)^2\,.
\end{equation}
We find
\begin{align}
    \mathcal{N}_{\phi^4}^2=1-2\eps+\frac{\eps^2}{36}\left(113-3\pi^2\right)-\frac{\eps^3}{19440}\left(93005-3750\pi^2+192\pi^4+8640\zeta_3\right)+O(\eps^4)\,.
    \label{ref-082}
\end{align}
The agreement between the different channels of the $\cOPE_{\phi^2\phi^2\phi^4}$ OPE and $N_{\phi^4}$ was then used as a consistency check.

\paragraph{OPE coefficients.}
We computed the OPE coefficient $\cOPE^2_{\phi\phi\phi^2}$ to order $\eps^6$,
\begin{align}
\cOPE_{\phi\phi\phi^2}^2
={}&
2-\frac{2}{3}\eps-\frac{34}{81}\eps^2
+\frac{\eps^3}{4374}\bigl(-611+1863\zeta_3\bigr)
\nonumber\\[1mm]
&+\frac{\eps^4}{4723920}\bigl(72350+780840\zeta_3+16767\pi^4-5540400\zeta_5\bigr)
\nonumber\\[1mm]
&+\frac{\eps^5}{1785641760}\Bigl(
79023875+59943240\zeta_3+2459646\pi^4-956200140\zeta_5
\nonumber\\
&\hspace{1.8cm}
-451921680\zeta_3^2-2770200\pi^6+7509983040\zeta_7\Bigr)
\nonumber\\[1mm]
&+\frac{\eps^6}{321415516800}\Bigl(
7171424225-6521936400\zeta_3+89914860\pi^4+14495922000\zeta_5
\nonumber\\
&\hspace{1.8cm}
-244665376200\zeta_3^2-272937600\pi^6+608070418200\zeta_7
\nonumber\\
&\hspace{1.8cm}
-1355765040\pi^4\zeta_3-514088467200\zeta_3\zeta_5+415401696\pi^8
\nonumber\\
&\hspace{1.8cm}
-645476428800\zeta_{5,3}-5192518867200\zeta_9-225740390400\zeta_3^3\Bigr)+O(\eps^7)\,,
\label{ref-083}
\end{align}
where $\zeta_{5,3}$ is a multiple zeta value (MZV), with MZVs defined as
\begin{equation}\label{ref-084}
    \zeta_{s_1,\ldots, s_k} = \sum_{n_1>\cdots > n_k \geq 1}\frac{1}{n_1^{s_1}\cdots n_k^{s_k}}, \qquad s_1\geq2,\quad s_i\in \mathbb{Z}_{>0}\,,
\end{equation}
with depth $k$ and weight $s_1+\cdots+s_k$. This OPE coefficient was previously known analytically up to $\eps^3$~\cite{Gopakumar:2016wkt,Gopakumar:2016cpb}.
At order $\eps^4$, a numerical expression was obtained in Ref.~\cite{Carmi:2020ekr}, expressed in terms of a constant called $c_4(\phi^2)=-15.830116$. We find
\begin{equation}
   c_4(\phi^2) =  \frac{29}{24}-\frac{45}{4}\zeta_3
    +\frac{7}{160}\pi^4
    -\frac{15}{2}\zeta_5\,,
\end{equation}
in perfect agreement, while the $\eps^5$ and $\eps^6$ terms are entirely new.

We extend the OPE coefficient $\cOPE^2_{\phi^2\phi^2\phi^2}$ from order $\varepsilon^1$ to order $\varepsilon^6$,
\begin{align}
   \cOPE_{\phi^2\phi^2\phi^2}^2
    ={}&
   8-8\eps+\frac{16}{27}\bigl(-4+9\zeta_3\bigr)\eps^2
+\frac{2\,\eps^3}{3645}\bigl(2525+3465\zeta_3+81\pi^4-21600\zeta_5\bigr)
\nonumber\\
&+\frac{\eps^4}{2755620}\Bigl(
  4956770-8631000\zeta_3+43659\pi^4-15558480\zeta_5
\nonumber\\
&\hspace{2.2cm}
  -7348320\zeta_3^2-43200\pi^6+90016920\zeta_7
\Bigr)
+\continuedots{ref-163}
+O(\eps^7)\,.
    \label{ref-085}
\end{align}
The corresponding unnormalized OPE was previously computed to order $\lambda^2$ away from the fixed point in \cite{Gorishnii:1983su}, but to our knowledge no $\eps^2$ result was previously known at the fixed point.
Our calculations of $\cOPE_{\phi\phi\phi^2}^2$ and $\cOPE_{\phi^2\phi^2\phi^2}^2$ at order $\eps^5$ and $\eps^6$ relied on the \texttt{HyperlogProcedures} package~\cite{Schnetz:2016fhy,Schnetz:HyperlogProcedures}.\footnote{A four-loop calculation in momentum space using \texttt{Forcer}~\cite{Ruijl:2017cxj} can
    determine the unnormalized OPE coefficient $\tilde\cOPE_{\phi\phi}{}^{\phi^2}$ at order $\lambda^5$, which we used as a cross-check on the calculation with
    \texttt{HyperlogProcedures}. However,
    at this order, \texttt{Forcer} can compute
    neither the normalization of the $\phi^2$ operator nor the OPE in the other channel, $\tilde\cOPE_{\phi\phi^2}{}^{\phi}$.
    }

\begin{figure}[p]
    \vbox to \textheight{\centering
      \includegraphics[trim=0 5bp 0 2bp,clip,width=0.84\linewidth]{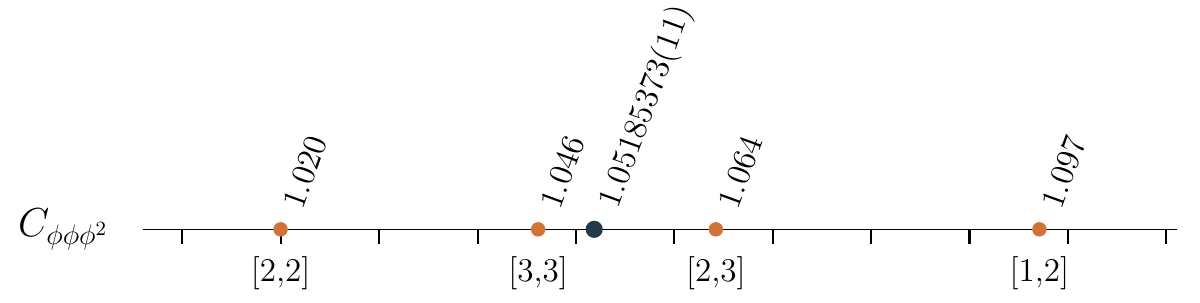}\par\vskip 5pt
      \includegraphics[trim=0 5bp 0 2bp,clip,width=0.84\linewidth]{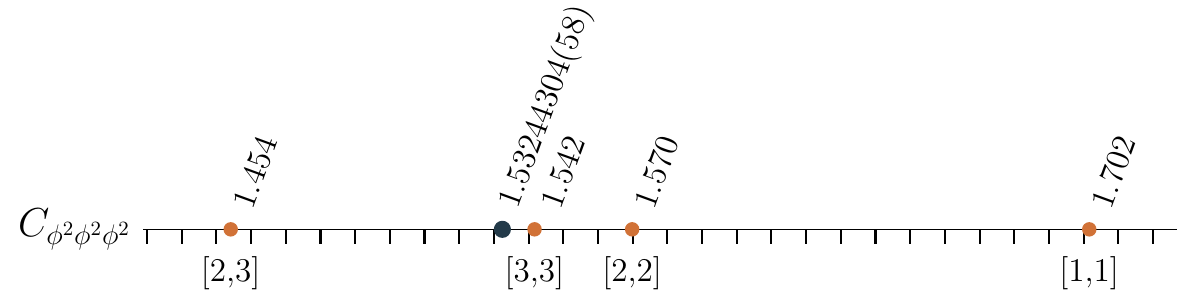}\par
      \caption{
      Numerical results for the (non-squared) OPE coefficients $\cOPE_{\phi\phi\phi^2}$ and $\cOPE_{\phi^2\phi^2\phi^2}$
      in the three-dimensional Ising model
      from Pad\'e$_{n,m}$ approximants at $L=n+m$ loop order (orange dots).
      As the loop order increases, a converging behavior can be observed around the numerical bootstrap value~\cite{Kos:2016ysd,Simmons-Duffin:2016wlq,Chang:2024whx} (gray dots). We exclude Padé approximants with a pole in the range $0\leq \eps \leq 2$, which removes
      Pad\'e$_{1,1}$ for $\cOPE_{\phi\phi\phi^2}$ (pole at $\varepsilon\approx 1.4$) and Padé$_{1,2}$ for $\cOPE_{\phi^2\phi^2\phi^2}$ (pole at
      $\varepsilon\approx 0.6$).
      The number of digits in the Pad\'e approximations does not reflect any error bar. The distance between ticks is $0.01$ on both lines.
      }
      \label{ref-087}
      \par\vskip 16pt plus 1fil
      \nextfloat
      \newsavebox{\OPEcaptionbox}
      \setbox\OPEcaptionbox=\vbox{\caption{The OPE coefficients $C_{\phi\phi\phi^2}$ and $C_{\phi^2\phi^2\phi^2}$ as a function of the spacetime dimension $d$. Our Pad\'e$_{3,3}$ results are compared with the numerical bootstrap results across various values of $d$~\cite{Henriksson:2022gpa}, and show significant improvement over the previous state-of-the-art results in the $\varepsilon$-expansion.
		These plots are adapted from \cite[Figs.\,18 and 19]{Henriksson:2022gpa}, with the dashed orange lines representing the previous perturbative results and the solid blue lines incorporating our new data.
        }
        \label{ref-088}}
      \begingroup
\definecolor{trajcol}{RGB}{31,78,121}
\definecolor{eps4col}{RGB}{214,120,40}
\def\OPEpanelheight{0.30\linewidth}
\ifdim\dimexpr\ht\OPEcaptionbox+\dp\OPEcaptionbox\relax>2\baselineskip
  \edef\OPEpanelheight{\the\dimexpr 0.30\linewidth
    -(\ht\OPEcaptionbox+\dp\OPEcaptionbox-2\baselineskip)/2\relax}
\fi
\newcommand{\OPEdimensionpanel}[4]{\begin{tikzpicture}[trim axis left,trim axis right]
    \begin{axis}[
      compat=1.18, scale only axis, width=0.81\linewidth, height=\OPEpanelheight,
      xmin=2.55, xmax=4.01, xtick={2.6,2.8,...,4.0},
      xticklabel style={/pgf/number format/fixed,/pgf/number format/fixed zerofill,
                        /pgf/number format/precision=1},
      xlabel={Spacetime dimension $d$}, ylabel={#2}, #4,
      tick label style={font=\small}, tick style={black!70}, axis line style={black!70},
      minor tick num=1, grid=both, major grid style={black!10}, minor grid style={black!5},
      legend style={at={(0.985,0.02)},anchor=south east,draw=none,fill=none,
                    font=\footnotesize,row sep=-1pt,cells={anchor=west}},
      legend cell align=left,
    ]
      \addplot[eps4col,very thick,dash pattern=on 5pt off 3pt,no marks,forget plot]
        table[x=d,y=published_#1] {figures/ope_curves.dat};
      \addlegendimage{only marks,mark=*,mark size=2pt,black}
      \addlegendentry{Numerical bootstrap}
      \addplot[trajcol,very thick,no marks] table[x=d,y=pade33_#1] {figures/ope_curves.dat};
      \addlegendentry{Pad\'e$_{3,3}$}
      \addlegendimage{eps4col,very thick,dash pattern=on 5pt off 3pt,no marks}
      \addlegendentry{#3}
      \addplot[only marks,mark=*,mark size=2pt,black,forget plot]
        table[x=d,y=#1] {figures/ope_bootstrap.dat};
    \end{axis}
  \end{tikzpicture}}
\OPEdimensionpanel{ffs}{$C_{\phi\phi\phi^2}$}{Pad\'e$_{2,2}$}{ymin=0.67,ymax=1.435,ytick={0.8,1.0,...,1.4},xlabel={}}\par\vskip 10pt plus 0.5fil
\OPEdimensionpanel{sss}{$C_{\phi^2\phi^2\phi^2}$}{Linear $\varepsilon$ expansion}{ymin=0.5,ymax=2.87,ytick={0.5,1,...,2.5}}\par
\endgroup

      \nointerlineskip\box\OPEcaptionbox
      \par\vfil
    }\end{figure}

To study the convergence of our multiloop results for predictions in three dimensions (i.e.~$\eps=1$), we used Pad\'e$_{n,m}$ approximants that reproduce the perturbative series up to order
$\varepsilon^{n+m}$, with
\begin{equation}\label{ref-086}
    \text{Pad\'e}_{n,m} = \frac{a_0+a_1\,\eps + \ldots + a_n\,\eps^n}{1+b_1\,\eps + \ldots + b_m\,\eps^m}\,,
\end{equation}
which we evaluate at $\eps=1$.
At $L=n+m$ loops, there is a freedom in choosing $n$ and $m$, which we fix by requiring $m=n$ or $m=n+1$. The results at various loop orders are displayed in Fig.~\ref{ref-087} and compared to data from the numerical bootstrap in three dimensions~\cite{Kos:2016ysd,Simmons-Duffin:2016wlq,Chang:2024whx}. The higher-loop results clearly converge toward the non-perturbative value.
Moreover, Fig.~\ref{ref-088} demonstrates this agreement over a range of values for the spacetime dimension up to $d=2.6$, by comparison to the bootstrap results of Ref.~\cite{Henriksson:2022gpa}.
This provides evidence that our multiloop results, or those that can efficiently be obtained with our method, can be used for accurate predictions in three-dimensional CFTs.
This is especially valuable for theories with more complicated global symmetries, where accurate numerical results are not yet available, and for which our results in the general flavor theory computed in Sec.~\ref{ref-127} will prove useful.
We leave a more detailed investigation of the resummation of our $\eps$-expanded results and the generation of data in 3d to future work.

For the OPE coefficients with $\cO_{\phi^4}$, we find
{\allowdisplaybreaks
\begin{align}
       \cOPE_{\phi\phi\phi^4}^2
    ={}&
    \frac{\eps^2}{54}
-\frac{47\,\eps^3}{1458}
+\frac{\eps^4}{157464}
\bigl(
  9047-2592\zeta_3
\bigr)
\nonumber\\*
&-
\frac{\eps^5}{42515280}
\bigl(
  4578545+296460\zeta_3+5832\pi^4-2332800\zeta_5
\bigr)
+O(\eps^6)\,,
    \label{ref-089}
 \\[3mm]
   \cOPE_{\phi^2\phi^2\phi^4}^2
    ={}&
   6
-\frac{20\,\eps}{3}
+\frac{575\,\eps^2}{81}
-\frac{\eps^3}{4374}
\bigl(
  50081+1620\zeta_3
\bigr)
+O(\eps^4)\,,
    \label{ref-090}
\\[3mm]
   \cOPE_{\phi^2\phi^4\phi^4}^2
    ={}&
    32
-\frac{224\,\eps}{3}
+\frac{16\,\eps^2}{81}
\bigl(
  533+324\zeta_3
\bigr)
\nonumber\\* &
+\frac{8\,\eps^3}{10935}
\bigl(
  -227560-220725\zeta_3+729\pi^4-388800\zeta_5
\bigr)
\nonumber\\*
&+
\frac{\eps^4}{826686}
\Bigl(
  242312147+271579392\zeta_3-1112454\pi^4+659225952\zeta_5
\nonumber\\*
&\hspace{2.0cm}
  +14696640\zeta_3^2-311040\pi^6+1109351376\zeta_7
\Bigr)
+O(\eps^5)\,,
    \label{ref-091}
    \\[3mm]
   \cOPE_{\phi^4\phi^4\phi^4}^2
    ={}&
   216
-816\,\eps
+\frac{4\,\eps^2}{9}
\bigl(
  4493+2592\zeta_3
\bigr)
\nonumber\\*
&+
\frac{2\,\eps^3}{1215}
\bigl(
  -2558875-2674620\zeta_3+5832\pi^4-3888000\zeta_5
\bigr)
+O(\eps^4)\,,
    \label{ref-092}
\end{align}}which require the normalization of $\cO_{\phi^4}$ at order $\eps^3$. The normalized OPE
coefficient $\cOPE_{\phi^2\phi^4\phi^4}$ can be determined without needing the
normalization factor $N_{\phi^4}$, by computing the channel
$\tilde\cOPE_{\phi^2\phi^4}{}^{\phi^4}$; hence we obtained this to order $\eps^4$ with a four-loop calculation.

Moreover, a four-loop momentum-space calculation
determines the unnormalized OPE coefficients $\tilde\cOPE_{\phi\phi}{}^{\phi^4}$ to order $\eps^6$ and
$\tilde\cOPE_{\phi^2\phi^2}{}^{\phi^4}$ to order $\eps^5$. However, we cannot obtain the normalized OPE coefficients at this order, since we do not have the normalization of $\mathcal{O}_{\phi^4}$ to the corresponding order. Nevertheless, their ratio is independent of the normalization, and can thus be determined to be
\begin{align}
\frac{\cOPE_{\phi\phi\phi^4}^2}
     {\cOPE_{\phi^2\phi^2\phi^4}^2}
={}&
\frac{\eps^2}{324}
-\frac{17\,\eps^3}{8748}
+\frac{\eps^4}{944784}
\bigl(3557-2592\zeta_3\bigr)
\nonumber\\
&-
\frac{\eps^5}{255091680}
\bigl(1422515+1025460\zeta_3+5832\pi^4-2332800\zeta_5\bigr)
\nonumber\\[1mm]
&+
\frac{\eps^6}{64283103360}
\Bigl(
  580185655+246062880\zeta_3-2153466\pi^4+1192332960\zeta_5
\nonumber\\[1mm]
&\hspace{1.8cm}
  +333123840\zeta_3^2+777600\pi^6-2160406080\zeta_7
\Bigr)
\nonumber\\[1mm]
&+
\frac{\eps^7}{34712875814400}
\Bigl(
  -489737607625-436846510800\zeta_3+1107282960\pi^4
\nonumber\\[1mm]
&\hspace{1.8cm}
  -1120869867600\zeta_5+649811937600\zeta_3^2+883159200\pi^6
\nonumber\\[1mm]
&\hspace{1.8cm}
  -3410906436000\zeta_7+2998114560\pi^4\zeta_3-269830310400\zeta_3\zeta_5
\nonumber\\[1mm]
&\hspace{1.8cm}
   -381109536\pi^8+645476428800\zeta_{5,3}+4517943091200\zeta_9
\nonumber\\[1mm]
&\hspace{1.8cm}
  +225740390400\zeta_3^3
\Bigr)
+O(\eps^8)\,.\label{ref-093}
\end{align}
It will be worthwhile to attempt to apply the \texttt{HyperlogProcedures}~\cite{Schnetz:2016fhy,Schnetz:HyperlogProcedures} package to derive higher-order results for OPE coefficients that involve $\cO_{\phi^4}$.

\paragraph{Transcendental structure.} We make some interesting observations about the transcendental numbers appearing in the OPE coefficients.  While intermediate quantities, such as the unnormalized OPE coefficients and the normalization factors $N_i$, depend on $\zeta_2 = \tfrac{\pi^2}{6}$, we observe that this constant cancels in all normalized OPE coefficients (and scaling dimensions). The only apparent exception is a term proportional to $\zeta_2 \zeta_9$ in $\cOPE^2_{\phi^2\phi^2\phi^2}$ at $\eps^6$ in Eq.~\eqref{ref-163}.
This remaining term is related to the choice of basis for the MZVs at weight eleven and depth three, as we explain in App.~\ref{ref-162};
it drops out in other bases.

The higher even zeta values do not cancel in the same way, but they only appear in specific combinations with odd zeta values. In the study of massless propagator-type integrals, Refs.~\cite{Broadhurst:1999xk,Baikov:2010hf,Baikov:2018wgs, Baikov:2019zmy} introduced an $\eps$-dependent ``hatted'' representation of MZVs in which even zeta values are absorbed into odd ones. In $d=4-\eps$, the first few read
\begin{equation}
\begin{aligned}
    \hat\zeta_3 &= \zeta_3 + \frac34\,\eps\,\zeta_4 - \frac{5}{16}\,\eps^3\zeta_6 + O(\eps^5)\,, &
    \hat\zeta_5 &= \zeta_5 + \frac54\,\eps\,\zeta_6 + O(\eps^3)\,,\\
    \hat\zeta_7 &= \zeta_7 + \frac74\,\eps\,\zeta_8 + O(\eps^3)\,, &
    \hat\zeta_{5,3} &= \zeta_{5,3} - \frac{29}{12}\,\zeta_8 + O(\eps)\,.
\end{aligned}
    \label{ref-094}
\end{equation}
Higher orders in $\eps$ as well as further hatted MZVs are given in \cite{Baikov:2019zmy}, while an all-order relation between hatted and ordinary single zeta values was derived in~\cite{Kotikov:2019bqo}.

When written in terms of hatted MZVs, our OPE coefficients contain no even zeta values: these are entirely absorbed into hatted odd zeta values and MZVs. For example, this leads to a compact expression for $\cOPE^2_{\phi\phi\phi^2}$ (cf.~\eqref{ref-083}),
\begin{align}
    \cOPE^2_{\phi\phi\phi^2} ={}& 2-\frac{2\,\eps}{3}-\frac{34\,\eps^2}{81}
    +\frac{\eps^3}{4374}\bigl(-611+1863\,\hat\zeta_3\bigr)
    +\frac{\eps^4}{472392}\bigl(7235+78084\,\hat\zeta_3-554040\,\hat\zeta_5\bigr)
    \nn\\[1mm]
    &+\frac{\eps^5}{51018336}\Bigl(2257825+1712664\,\hat\zeta_3-27320004\,\hat\zeta_5-12912048\,\hat\zeta_3^2+214570944\,\hat\zeta_7\Bigr)
    \nn\\[1mm]
    &+\frac{\eps^6}{1836660096}\Bigl(40979567-37268208\,\hat\zeta_3+82833840\,\hat\zeta_5-1398087864\,\hat\zeta_3^2
    \nn\\[1mm]
    &\qquad+3474688104\,\hat\zeta_7-2937648384\,\hat\zeta_3\hat\zeta_5-3688436736\,\hat\zeta_{5,3}-29671536384\,\hat\zeta_9
    \nn\\[1mm]
    &\qquad-1289945088\,\hat\zeta_3^3\Bigr)+O(\eps^7)\,.
    \label{ref-095}
\end{align}
Here, the term proportional to $\zeta_4$ at order $\eps^4$ in \eqref{ref-083} is entirely accounted for by $\hat{\zeta}_3$ at order $\eps^3$, and the same is true for all other even zeta values. Said otherwise, we find that all terms proportional to even zeta values in the OPE coefficients are not independent but fixed by the coefficients of odd zeta values and MZVs. The same structure holds for all the OPE coefficients and scaling dimensions presented in this work, including the ratio~\eqref{ref-093}.

This structure follows from the fact that the OPE coefficients are entirely determined by propagator-type integrals, for which this hatted MZV basis was introduced. We have verified that the individual four-loop master integrals in \texttt{Forcer} are free of even zeta values when written in terms of hatted MZVs up to transcendental weight eleven, in agreement with~\cite{Baikov:2019zmy}.\footnote{Starting at weight twelve, this is no longer true for all master integrals: terms proportional to $\zeta_{12}$ can no longer be absorbed into hatted MZVs~\cite{Baikov:2019zmy}. Ref.~\cite{Volchanskiy:2026kep} recently extended the analysis to weight sixteen and found that only $\zeta_{12}$, $\zeta_3\zeta_{12}$ and $\zeta_{14}$ are not absorbed.} The same holds for the five-loop master integrals up to transcendental weight nine~\cite{Georgoudis:2018olj,Georgoudis:2021onj}. While this structure is known for anomalous dimensions, to our knowledge it has not been noticed for OPE coefficients before. Moreover, this has predictive power since $\zeta_4$ is fixed by $\zeta_3$ at one order lower in $\eps$, and similarly $\zeta_6$ is fixed by $\zeta_5$ and $\zeta_3$ according to \eqref{ref-094}. For example, using this structure together with 't~Hooft consistency conditions~\cite{tHooft:1973mfk}, the $\pi$-dependent terms of the renormalization-group functions in the $O(n)$ model were recently predicted at eight and nine loops~\cite{Volchanskiy:2026kep}.

Another interesting observation at order $\eps^6$ in $\cOPE^2_{\phi^2\phi^2\phi^2}$ is that the constant $P_{7,11}$ appears; see \cref{ref-163}.
It is a seven-loop $\phi^4$ period of transcendental weight 11, which is conjectured not to be an MZV, but it can instead be expressed through multiple polylogarithms evaluated at sixth roots of unity~\cite{Schnetz:2008mp,Panzer:2015ida,Panzer:2016snt}. This constant also appears in the scaling dimension $\Delta_\phi$ at eight loops and in $\Delta_{\phi^2}$ and $\Delta_{\phi^4}$ at seven loops~\cite{Schnetz:2016fhy, Schnetz:2022nsc}. It enters $C_{\phi^2\phi^2\phi^2}$ at order $\eps^6$ from a six-loop diagram that becomes a seven-loop period after graph completion; see Fig.~\ref{ref-166} in App.~\ref{ref-162}, where we also give more details.

\section{\boldmath
Results for towers of operators in the Ising model:
\texorpdfstring{$\phi^{i} \phi^{j}\phi^{k}$}{phi\textasciicircum{}i phi\textasciicircum{}j phi\textasciicircum{}k}}
\label{ref-096}

Using the efficient computational methods discussed in Secs.~\ref{ref-005} and~\ref{ref-076}, we explore a class of perturbative CFT data at arbitrary multiplicity, namely the OPE coefficients between scalar operators with an arbitrary number of fields $\phi^i$, $\phi^j$ and $\phi^k$. In this section we will present a closed formula for the OPE coefficient $\cOPE_{\phi^i\phi^j\phi^k}$ up to order $O(\eps^2)$ as a function of $\{i,j,k\}$.

First, in \cref{ref-097}, we will construct the basis of operators that correspond to primary operators $\cO_{\phi^k}$ at the fixed point, following the procedure outlined in \cref{ref-069}.
Once the primary operators are known, we can turn our attention to the computation of their OPE coefficients, following either the three-point function approach as in \cref{ref-012}, or using the matrix elements in momentum space as in \cref{ref-036}. In our computational setup we find it most convenient to work with matrix elements, but we will refer to three-point diagrams which make the relation between different OPE channels manifest.

Concretely, we compute the normalized OPE coefficients through different channels independently and verify that they are equal. We present the $O(\eps^2)$ result in \cref{ref-101}, whereas the outline of the computation can be found in App.~\ref{ref-155}. In particular, we provide more technical details on working with matrix elements of primary operators with dimension eight or higher, since at those dimensions there is more than one scalar primary operator.

\subsection{Primary operators \texorpdfstring{$\cO_{\phi^k}$}{O\_phi{\textasciicircum}k}}
\label{ref-097}
Including the $\lambda\phi^4$ interaction will in general induce mixing between operators with equal scaling dimensions in four dimensions.
We will construct the interacting basis of primary operators for Wilson--Fisher theory perturbatively in $\lambda$, which in the limit $\lambda\to0$ reduces to the free-theory primary operator basis. In this section we only focus on the operators of the form $\phi^k$ and work to order $\lambda^2$ (i.e.~next-to-next-to-leading order).

Using the bare operators defined in \cref{ref-070}, to order $\lambda^2$ the renormalized operators are linear combinations of $\phi^k$ and $\partial^2( \phi^{k-2})$, so that
\begin{align}
    {\cO}_{\phi^k}^R = Z_{k}{\cO}^b_{\phi^k}+\mu^{-\eps}Z_{(k,k-2)}\partial^2 \cO^b_{\phi^{k-2}}+O(\lambda^3)\,,
\end{align}
where $Z_{(k,k-2)}$ denotes the off-diagonal term in the counterterm matrix, and we neglect operators proportional to the full equations of motion.
The anomalous dimensions for this class of operators were first computed at two loops in \cite{Derkachov:1997gc} and recently determined to five
loops~\cite{Antipin:2025nlq,Henriksson:2025vyi}.

As we discussed in \cref{ref-069}, diagonalizing the renormalization-group mixing matrix allows us to find the mixing coefficients for the primary operators. Equivalently, one could find the mixing coefficients by imposing the orthogonality condition \cref{ref-066} on the two-point functions to the given perturbative order. We find that the primary operators $\phi^k$ in the interacting theory have the following form
\begin{align}
\label{ref-098}
    \tilde \cO_{\phi^k}= \cO_{\phi^k}^{R}-\mu^{-\eps}\alpha^{(2)}_k (\lambda_*)\partial^2 \cO_{\phi^{k-2}}^{R}+\mu^{-2\eps}\alpha^{(4)}_k (\lambda_*)\partial^2\partial^2 \cO_{\phi^{k-4}}^{R}+O(\lambda^3)\,,\quad \text{and}\quad k\neq3\,,
\end{align}
where $\alpha^{(i)}_k$ denotes the mixing coefficient of the operator with the schematic form $\partial^i(\phi^{k-i})$. We exclude $k=3$ as $\phi^3$ is
a redundant operator~\cite{Brezin:1974zr,Rychkov:2015naa}.
Note that in general there could be mixing with other operators of the schematic form $\phi^{k-4}\partial^4$ (linear combinations of operators with four derivatives; see e.g.\ Ref.~\cite[App. C]{Cao:2021cdt} for the definition), so it is a non-trivial result that at order $\lambda^2$ the interacting primary has the form given by \cref{ref-098}.

Starting with a single interaction insertion, we can have mixing between $\phi^k$ and $\partial^2(\phi^{k-2})$, which we will refer to as \textit{level-one} mixing. We obtain
\begin{align}
\label{ref-099}
\alpha^{(2)}_k(\lambda_*)=\frac{\lambda_*}{12(k-3)}+\frac{\lambda^2_*}{48(k-3)}-\frac{7\lambda^2_*}{36}+O(\lambda_*^3)\,,\quad k\geq4\,,
\end{align}
capturing the tower of mixing coefficients beginning with
the mixing between $\phi^4$ and
$\partial^2\phi^{2}$.

Meanwhile, at order $\lambda^2$ there is an additional contribution from \emph{level-two} mixing between $\phi^k$ and $\partial^4(\phi^{k-4})$, given by
\begin{align}
\label{ref-100}
   \alpha^{(4)}_k(\lambda_*)=\frac{\lambda_*^2}{288(k-3)(k-4)}+O(\lambda_*^3)\,,\quad k\geq6\,,
\end{align}
such that the first non-trivial contribution appears between $\phi^6$ and
$\partial^4(\phi^{2})$.

Besides the mixing coefficients, to obtain CFT data we need to work with properly normalized operators that lead to unit-normalized two-point functions, i.e.~\cref{ref-067}, so that the scheme-dependence of the OPE is absorbed by the normalization factor.
From computing the two-point functions of $\tilde \cO_{\phi^k}$, we determine the normalization factor $N_k$  given by \cref{ref-073}, where
\begin{align}
    \mathcal N^2_k(\eps)=1&-\frac{\eps}{6}\left(1+\frac{\pi^2}{24}\eps\right)k(k-1)+\frac{\eps^2}{36^2}k(19k^3+63k^2-350k+229)\nn\\
    &-\frac{\eps^2}{36^2(k-3)}k(k-1)^2(k-2)^2 +O(\eps^3)\,.
\end{align}
Having found the normalized interacting primary operators $\cO_{\phi^k}=\tilde \cO_{\phi^k}/N_k$, we are ready to proceed and compute their OPE coefficients applying the methods of
Secs.~\ref{ref-005} and~\ref{ref-076}.
The next section presents the results, whereas our computational setup is discussed in more detail in Appendix~\ref{ref-155}.

\subsection{OPE coefficients \texorpdfstring{$C_{\phi^i\phi^j\phi^k}$}{C[phi\textasciicircum i phi\textasciicircum j phi\textasciicircum k]}}

\label{ref-101}
The OPE coefficient $\cOPE_{\phi^i\phi^j\phi^k}$ at the Wilson--Fisher fixed point is fully symmetric in the integers $\{i,j,k\}$.
Moreover, the $\mathbb{Z}_2$ symmetry of the $\phi^4$ interaction mandates that $\cOPE_{\phi^i\phi^j\phi^k}$ vanishes if ${i+j+k}$ is odd. In the $\eps$-expansion, we compute the perturbative corrections to the free-theory OPE coefficient, which we organize as
\begin{align}
   \cOPE_{\phi^i\phi^j\phi^k}= \sqrt{i!j!k!}
   \,\Big( \cOPE^{(0)}_{\phi^i\phi^j\phi^k}+\eps \,\cOPE^{(1)}_{\phi^i\phi^j\phi^k}+\eps^2 \,\cOPE^{(2)}_{\phi^i\phi^j\phi^k}+O(\eps^3)\Big)\,,
   \quad i,j,k\neq3\,,
\end{align}
where the overall factor follows from the choice of
normalization of the operators.

The free-theory OPE coefficient is a combinatorial factor following from Wick contractions,
\begin{equation}\label{ref-102}
    \raisebox{-17.25mm}{\includegraphics[scale=1.2]{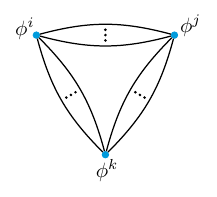}}\to\quad\cOPE^{(0)}_{\phi^i\phi^j\phi^k} = \frac{1}{\Gamma(r_{ij}+1)\Gamma(r_{jk}+1)\Gamma(r_{ik}+1)}\,,
\end{equation}
where we introduced dual variables $r_{ij}$, which in free theory correspond to the number of propagators between the insertions of operators $\phi^i$ and $\phi^j$,
\begin{align}
    r_{ij}&=\frac{1}{2}(i+j-k)\,, &r_{jk}&=\frac{1}{2}(j+k-i)\,,&r_{ik}&=\frac{1}{2}(i+k-j)\,.
\end{align}
Note that the $r_{ij}$ variables are integers for the OPE coefficients allowed by the $\mathbb{Z}_2$ symmetry (i.e.\ if $i+j+k$ is even). The free-theory OPE coefficient \eqref{ref-102} is non-vanishing only if all of $r_{ij}\geq0$. We will refer to a triplet of operators satisfying this condition as lying within the free-theory triangle; adding interactions will not only induce perturbative corrections to these $O(1)$ free-theory OPE coefficients, but also extend the region of $\{i,j,k\}$ space with non-vanishing $\cOPE_{\phi^i\phi^j\phi^k}$.

\begin{figure}[h!]
\centering
    \begin{subfigure}[t] {0.29\textwidth}
    \centering
    \includegraphics[width=0.75\linewidth]{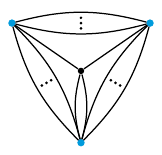}
    \caption{}
    \end{subfigure}~
    \begin{subfigure}[t]{0.29\textwidth}
        \centering
        \includegraphics[width=0.75\linewidth]{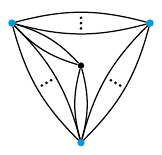}
    \caption{}
        \end{subfigure}
    ~
    \begin{subfigure}[t]{0.29\textwidth}
        \centering
        \includegraphics[width=0.75\linewidth]{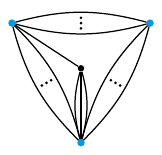}
    \caption{}\label{ref-103}
        \end{subfigure}
    \caption{Different classes of three-point function diagrams with a single interaction insertion.}\label{ref-104}
\end{figure}

At next-to-leading order,
we need to consider interaction insertions in the three-point function diagrams, depicted in \cref{ref-104}, as well as contributions from the level-one mixing in \cref{ref-098}. Putting everything together, the order $\eps^1$ result takes a simple form,
\begin{align}
\label{ref-105}
   \eps\,\cOPE^{(1)}_{\phi^i\phi^j\phi^k}=&\,-\frac{\eps}{6}\frac{r_{ij}r_{ik}+r_{ij}r_{jk}+r_{ik}r_{jk}}{\Gamma(r_{ij}+1)\Gamma(r_{jk}+1)\Gamma(r_{ik}+1)}\nn\\
    &+\eps\,\Bigg(\frac{1}{36(k-3)}\frac{1}{\Gamma(r_{ij}+2)\Gamma(r_{jk}-1)\Gamma(r_{ik}-1)}+\text{cyclic}(ijk)\Bigg).
\end{align}
The first line in \cref{ref-105} gives non-trivial contributions only for those $\{i,j,k\}$ lying in the free-theory triangle region $r_{ij}\geq0$, whereas the second line can be non-zero when one of $r_{ij}\geq-1$.\footnote{We note that in the free-theory triangle region $r_{ij}\geq0$ the subleading $\eps$ correction can have either sign, with positive corrections close to the boundary region with one of $r_{ij}=0$ (corresponding to $\phi^i\phi^j\phi^{i+j}$), and negative corrections in the interior. The exact cancellation between two competing terms in $\eps\,\cOPE^{(1)}_{\phi^i\phi^j\phi^k}$ occurs for the following $\{i,j,k\}$ triplets: $\{8,37,45\}$, $\{9,22,31\}$, $\{10,17,27\}$ and $\{12,13,25\}$.} For example, this gives rise to $O(\eps)$ OPE coefficients for the operators $\phi^i\phi^j\phi^{i+j+2}$, starting with $\phi\phi\phi^4$.
At the level of diagrams, we can associate such contributions with the class of diagrams depicted in \cref{ref-103}. We will refer to the contributions in the $r_{ij}\geq-1$ region as the $V_{\smin 1}$ sector.

This pattern extends to higher orders: at $\eps^n$, we can classify the perturbative corrections to the OPE coefficients as $\eps^n$ corrections to the free-theory triangle (or $V_{0}$ to unify the notation), $\eps^{n-1}$ corrections to $\eps \, V_{\smin 1}$,
$\eps^{n-2}$ corrections to $\eps^2\,V_{\smin 2}$, and so on, until opening a new sector
$\eps^{n}\,V_{\smin n}$ of OPE coefficients for $r_{ij}\geq-n$.

It is therefore more convenient to organize the perturbative corrections to the OPE by different sectors,
\begin{align}
\label{ref-106}
   \cOPE_{\phi^i\phi^j\phi^k}= \sqrt{i!j!k!}
   \,\Big( V_{0}(\eps)+\eps \, V_{\smin1}(\eps)
   +\eps^2 \,V_{\smin2}(\eps)+\cdots\Big)\,, \qquad i,j,k\neq3\,.
\end{align}
Before stating our NNLO results, for readability we introduce a compact notation for the reciprocal gamma functions with shifted arguments,
\begin{align}\label{ref-107}
    R(a_1,a_2,a_3)=\frac{1}{\Gamma(r_{ij}-a_1+1)\Gamma(r_{jk}-a_2+1)\Gamma(r_{ik}-a_3+1)}\,,
\end{align}
which encode the non-zero contributions in the region $r_{ij}\geq a_1\,,\,r_{jk}\geq a_2\,,\,r_{ik}\geq a_3$. Next, we will also need the following symmetric polynomials
\begin{align}
s_1&=r_{ij}+r_{jk}+r_{ik}=\tfrac12 (i+j+k)\,,\nn\\
    s_2&=r_{ij}r_{ik}+r_{ij}r_{jk}+r_{ik}r_{jk}\,,\nn\\
    s_3&=r_{ij}r_{jk}r_{ik}\,.
\end{align}
Then the contributions to the OPE coefficients $\cOPE_{\phi^i\phi^j\phi^k}$ in \cref{ref-106} up to order $\eps^2$ can be written as
\begin{align}
\label{ref-108}
    V_{0}(\eps)=&\,R(0,0,0)\left[1-\frac{\eps}{6}s_2+\eps^2\left(f(s_1,s_2,s_3)+\frac{\zeta_3}{3}s_3\right)\right]\nn\\
    &+\frac{\eps^2}{12}\Bigg[\frac{1}{k-3}\left(-\frac{1}{18}R(0,0,0)+\frac{1}{4}R(0,2,2)-\frac{1}{9}R(1,2,2)\right)\nn\\
   & \qquad\quad+\frac{1}{18}\frac{1}{i-3}\frac{1}{j-3}\left(R(2,2,2)-R(4,1,1)+\frac{1}{6}R(6,0,0)\right)+\text{cyclic}(ijk)\Bigg]\,,\nn\\
   \eps V_{\smin 1}(\eps)=&\,\frac{\eps}{36}\frac{1}{(k-3)}R(\smin1,2,2)\left[1+\eps \left(\frac{151}{54}-\frac{3}{4}(r_{jk}+r_{ik})-\frac{1}{6}r_{jk}r_{ik}\right)\right]+\text{cyclic}(ijk)\,,\nn\\
   \eps^2 V_{\smin 2}(\eps)=&\,\frac{\eps^2}{36^2}\left(\frac{1}{(k-3)}R(\smin2,3,3)+\frac{1}{2}\frac{1}{(k-3)(k-4)}R(\smin2,4,4)\right)+\text{cyclic}(ijk)\,,
\end{align}
where the function $f(s_1,s_2,s_3)$ is given by
\begin{align}
    f(s_1,s_2,s_3)=\frac{1}{216}\Bigg(&\frac{1}{4}s_3(10s_1-261)+\frac{7}{6}s_2(s_2-56)+\frac{1}{12}s_1s_2(10s_1+213)\nn\\
    &-\frac{1}{6}s_1(s_1-3)(s_1^2-6s_1+4)-1\Bigg)\,.
\end{align}
The formula gives the OPE coefficient for positive integers $\{i,j,k\}\neq3$, such that $i+j+k$ is even.\footnote{Evaluating \cref{ref-108} for $(i,j,k=0)$ yields $\delta_{ij}$, the constant in the normalized two-point function \cref{ref-067}.}
In the $V_{\smin 2}(\eps)$ expression, note that the $R(\smin2,4,4)$ factor is non-zero only for $k\geq8$.
\paragraph{Comparison with literature.} Apart from the OPE coefficients discussed already in \cref{ref-081}, we have checked the formula \cref{ref-108} against available perturbative CFT results. In particular, Refs.~\cite{Gliozzi:2017hni,Codello:2017qek,Codello:2017hhh} provide the order $\eps$ OPE coefficients for the family of operators $\phi\phi^k\phi^{k+3}$. We find agreement with their results and extend them to the next order. In addition, \cite{Codello:2017qek} derived the OPE coefficient $C_{\phi\phi\phi^6}$ at order $\eps^2$, which we reproduce with our methods. Furthermore, it would be interesting to explore the interplay between the structure of this OPE formula and the Mellin space bootstrap approach \cite{Carmi:2020ekr,Gopakumar:2016cpb,Gopakumar:2016wkt}.

We also comment that Ref.~\cite{Padayasi:2021sik} proposed a conjecture for the leading $\eps^m$ contribution for the family of OPE coefficients $C_{\phi\phi\phi^{2m+2}}$, for $m\geq1$ (here we apply it for the
$n=1$ single-scalar case; note that $m=0$ corresponds to free theory).
This proposal agrees with our results for $m=1,2$, which were known in the literature before, while their formula is beyond the scope of our results for $m\geq 3$. However if such conjectural formula holds, we expect that it would control the leading coefficient of
$R(-m,m+1,m+1)$ terms appearing in the general $\{i,j,k\}$ formula for $m\geq1$, where $R(a_1,a_2,a_3)$ is defined in \eqref{ref-107}.

\paragraph{Transcendental structure.} Observe that the coefficient of the $\zeta_3$ term appearing at order $\eps^2$ is non-vanishing only in the region where all $r_{ij}>0$. Moreover,  we can predict the coefficient of the $\zeta_4$ term at order $\eps^3$ in $\cOPE_{\phi^i\phi^j\phi^k}$  using the observation that the coefficient of $\zeta_4$ is not independent, but enters alongside $\zeta_3$ in the hatted basis, defined in \cref{ref-094}.

\section{Results for spinning operators in the Ising model}
\label{ref-109}

In this section, we continue with the Ising CFT and consider the twist-two spin-$\ell$ operators in fully traceless-symmetric Lorentz (i.e.\ $SO(d)$) representations. These operators take the schematic form
\begin{equation}
    \cJ_{\mu_1 \ldots \mu_\ell}(x) = \phi(x) \partial_{\mu_1}\!\cdots \partial_{\mu_\ell}\phi(x) - {\rm traces}+\ldots,
    \label{ref-110}
\end{equation}
with $\ell \in 2\mathbb{Z}_+$, and the ellipsis denotes total derivative terms required to make the operator a primary.
For notational simplicity, we denote these operators as $\cJ_\ell\equiv \cJ_{\mu_1\ldots \mu_\ell}$.
Their twist, $\tau_\ell = \Delta_{\cJ_\ell}-\ell$, equals 2 in four dimensions. In the Ising CFT, they are the direct analog of the twist-two operators that appear in deep-inelastic scattering in QCD.

The lowest spin, $\ell=2$, corresponds to the stress tensor $T_{\mu\nu}$, and the $\ell=4$ operator is sometimes denoted $C_{\mu\nu\rho\sigma}$.
Since the perturbative results discussed below are singular as $\ell\to0$, we do not consider the spin-zero operator (which would naively be $\phi^2$) as part of the same family.\footnote{Indeed, the light transform of $\phi^2$ lies on a different branch of the leading Regge trajectory than the higher-spin operators; see \cite[Fig.\,8]{Caron-Huot:2022eqs}. We use this in Sec.~\ref{ref-122} to determine the Regge intercept at order~$\eps^5$.
}

We obtain three new results for this family of operators. First, we determine a new three-loop formula, valid for arbitrary spin $\ell$, for their OPE coefficients in the $\phi^2\times\phi^2$ OPE, by extrapolation from explicit results up to spin $\ell = 34$, using $\ell=36$ as a consistency check. Second, we also compute this OPE coefficient at four loops up to $\ell=16$.
Finally, we infer their five-loop anomalous dimension for arbitrary spin also by extrapolation from explicit results up to spin $\ell=14$, which we confirm against $\ell=16$ results.
All results in this section are computed using our $\texttt{Forcer}$-based framework described in Sec.~\ref{ref-076}.

The operators $\cJ_\ell$ form a simple class of spinning operators, because they do not mix with other primary operators.
Moreover, considering the OPE in the channel
\begin{equation}
    \cO_i(x) \cO_i(0) = \frac{\tilde \cOPE_{ii}{}^{\cJ_\ell}}{x^{2\Delta_i-\Delta_{\cJ_\ell}+\ell}}\,
    x^{\mu_1}\!\cdots x^{\mu_\ell}\cJ_{\mu_1\ldots \mu_\ell}(0)
    +\ldots
    \,,
\end{equation}
for $\cO_i\in\{\phi,\phi^2\}$,
we will be able to set up the calculation without need for the trace and total-derivative terms that were left implicit in Eq.~\eqref{ref-110}.
In more detail, the hard-region expansion takes the form
\begin{equation}
\label{ref-111}
   \big\langle 0|\cO^\R_i(x)
   \cO_i^\R(0)\,|
   p_1,p_2\big\rangle\Big|_{\substack{\text{hard loops}}}
   =
   \frac{\tilde \cOPE_{ii}{}^{\cJ_\ell}}{x^{2\Delta_i
   -\Delta_{\cJ_\ell}+\ell}}
   \,x^{\mu_1}\!\cdots x^{\mu_\ell}
   \,\big\langle 0|
   \cJ^\R_{\ell}(0) \,
  |p_1,p_2\big\rangle\Big|_{\substack{\text{tree}}}+\ldots\,,
\end{equation}
where $\cJ^\R_\ell = Z_{\cJ_\ell}\cJ_\ell^b$, and the counterterms are known up to four loops for any $\ell$~\cite{Derkachov:1997pf} (and extended to five loops below). We obtain the spin-$\ell$ contribution by Taylor expanding in the soft momenta up to order $p_i^\ell$ and projecting to the traceless symmetric part.

For this purpose, we remove the trace terms by (formally) imposing the on-shell condition $p_1^2=p_2^2=0$ (understood as algebraic conditions on the Euclidean momenta), and we choose kinematics $p_1=-p_2=p$ to set the total derivatives that appear in the definition of $\cJ_\ell$ in Eq.~\eqref{ref-110} to zero.
The latter also ensures that the expression is automatically symmetric in the Lorentz indices.

Importantly,
we would need to include the trace and total-derivative terms if we computed the OPE in another channel, or calculated the normalization of $\mathcal{J}_\ell$.
We instead extract the normalization factor $N_{\cJ_\ell}$ by taking the normalized OPE coefficient $ C_{\phi\phi\cJ_\ell}$ as input, which is known to order $\eps^4$~\cite{Alday:2017zzv}. Specifically, we compute the unnormalized OPE coefficients $\tilde C_{\phi\phi}{}^{\cJ_\ell}$ to order $\eps^4$ and use the normalization $N_\phi$ to extract
\begin{equation}
    N_{\cJ_\ell} = N_\phi^2 \, \frac{\cOPE_{\phi\phi\cJ_\ell}}{\tilde \cOPE_{\phi\phi}{}^{\cJ_\ell}}\,.
\end{equation}
This bypasses the computation of the two-point function of $\cJ_\ell$ and therefore the need for the precise form of the primary operator in the interacting theory.\footnote{Using our \texttt{Forcer}-based framework, we could in principle compute $N_{\cJ_\ell}$ from the two-point function to order $\eps^3$, given that we also account for the mixing with total derivatives. Taking $C_{\phi\phi\cJ_\ell}$ as input instead gives the normalization to order $\eps^4$, without needing to construct the full form of the primary.}

\subsection[\texorpdfstring{OPE coefficients $\cOPE_{\phi^2\phi^2\cJ_\ell}$ at arbitrary spin}{OPE coefficients phi2 phi2 J at arbitrary spin}]{\texorpdfstring{\boldmath OPE coefficients $\cOPE_{\phi^2\phi^2\cJ_\ell}$ at arbitrary spin}{OPE coefficients phi2 phi2 J at arbitrary spin}}

We extend the normalized OPE coefficient $\cOPE_{\phi^2\phi^2 \cJ_\ell}$ from the previously known $\eps^2$-result~\cite{Henriksson:2020jwk} to order $\eps^3$ for any spin and to $\eps^4$ for
$\ell=4,\ldots,16$ (even spins only).

To determine the OPE coefficient as an analytic function of $\ell$ from a finite number of data points, we will constrain an Ansatz using our explicit results for all even spins up to $\ell=34$.
Harmonic sums are the natural functions for general-spin formulas involving leading-twist operators~\cite{Vermaseren:1998uu,Blumlein:1998if}.
Indeed, the previously known results involving these twist-two operators, such as the scaling dimension \cite{Derkachov:1997pf} and the OPE coefficients $\cOPE_{\phi\phi\cJ_\ell}$~\cite{Alday:2017zzv} and $\cOPE_{\phi^2\phi^2\cJ_\ell}$~\cite{Henriksson:2020jwk} at four, four and two loops, respectively, can be expressed in terms of nested harmonic sums,
multiplied by rational functions of $\ell$ whose denominators are powers of $\ell$ and $(\ell+1)$.

We denote nested harmonic sums of weight $|a_1|+\ldots + |a_k|$ by $S_{a_1,\ldots, a_k} = S_{a_1,\ldots, a_k}(\ell)$, which are defined recursively by
\begin{equation}
    S_{a}(\ell) = \sum_{n=1}^\ell \frac{({\rm sign}\, a)^n}{n^{|a|}}\,,
    \qquad S_{a_1,a_2,\ldots}(\ell) = \sum_{n=1}^\ell \frac{({\rm sign}\, a_1)^n}{n^{|a_1|}} S_{a_2,\ldots}(n)\,.
\end{equation}
In this notation, the generalized harmonic numbers are $H_\ell^{(a)} = S_a(\ell)$ for $a>0$. Moreover, the sums with $a=-2,-3$ that appear below can be written explicitly as~\cite{Blumlein:1998if}
\begin{align}
    S_{-2}(\ell) &= \frac{(-1)^{\ell+1}}{4}
    \Big[\psi_1\!\left(\tfrac{\ell+2}{2}\right)
    -\psi_1\!\left(\tfrac{\ell+1}{2}\right)\Big]-\frac12\zeta_2\,,
    \\
    S_{-3}(\ell) &= \frac{(-1)^{\ell}}{16}
    \Big[\psi_2\!\left(\tfrac{\ell+2}{2}\right)
    -\psi_2\!\left(\tfrac{\ell+1}{2}\right)\Big]-\frac34 \zeta_3\,,
\end{align}
where $\psi_n$ are polygamma functions. The appearance of $\zeta_2$ in $S_{-2}(\ell)$ is only apparent: for positive integers $\ell$ it cancels against the polygamma functions, leaving a $\zeta_2$-free expression.

A compact way to write the result for $\cOPE_{\phi^2\phi^2\cJ_\ell}^2$ is in terms of the ratio to the OPE coefficient $\cOPE_{\phi\phi\cJ_\ell}^2$. The latter can be written in exponentiated form\footnote{The existence of an exponentiated form follows from the fact that the $\eps$-series starts at one (after the prefactor is taken out), so its logarithm exists order by order in $\eps$.}
\begin{equation}
   \cOPE_{\phi\phi\cJ_\ell}^2 = \frac{2\Gamma(\ell+1)^2}{\Gamma(2\ell+1)}
   \,\exp\!\Big(\eps M_1 + \eps^2 M_2 + \eps^3 M_3+ \eps^4 M_4 +O(\eps^5)\Big),
    \label{ref-112}
\end{equation}
where the prefactor is the free theory result. The coefficients $M_i,\, i=1,\ldots,4$ were obtained with analytic bootstrap methods, namely the Mellin-space bootstrap~\cite{Gopakumar:2016wkt,Gopakumar:2016cpb} and large-spin perturbation theory \cite{Alday:2016njk,Alday:2017zzv}. They are given by nested harmonic sums of argument $\ell$ and $2\ell$ multiplied by rational functions of $\ell$.

The OPE coefficient of interest can then be written as
\begin{equation}
   \cOPE_{\phi^2 \phi^2 \cJ_\ell}^2 = 4\,\cOPE_{\phi\phi\cJ_\ell}^2 \exp \Big(\eps L_1 + \eps^2 L_2 + \eps^3 L_3+ \eps^4L_4+O(\eps^5)\Big)\,,
    \label{ref-113}
\end{equation}
where the factor $4$ is the ratio of the two free theory results. We use this form because the coefficients $L_1$ and $L_2$, which can be obtained from the known results at order $\eps^2$ \cite{Henriksson:2020jwk,Bertucci:2022ptt},
\begin{align}
    &L_1 = -\frac23 + \frac23 S_1\,,
    &&
    L_2 = -\frac{43}{81}+\frac{16}{81}S_1 + \frac13 S_2- \frac{4}{9\ell(\ell+1)}S_{-2}\,,
\end{align}
are much simpler than $\cOPE^2_{\phi^2\phi^2\cJ_\ell}$ itself. In particular, the coefficients $L_i$ only contain harmonic sums of argument $\ell$, whereas $\cOPE^2_{\phi^2\phi^2\cJ_\ell}$ also contains harmonic sums of argument $2\ell$.

Using this exponentiated form and the nested harmonic sums, we compose an Ansatz for the three-loop coefficient $L_3$ in $\cOPE^2_{\phi^2\phi^2\cJ_\ell}$
with unknown rational coefficients. As a starting point, we take the same class of functions as in $L_2$ but extended to weight three. The Ansatz then consists of products of harmonic sums $S_{a}$ with $a\in\{1, \pm 2,\pm 3\}$ and argument $\ell$, multiplied by rational functions of $\ell$ with denominators given by powers of $\ell$ and $(\ell+1)$. Determining these coefficients amounts to solving a set of Diophantine equations. Although the Ansatz has more unknowns than there are equations, the Lenstra–Lenstra–Lov\'asz (LLL) algorithm \cite{LenstraLenstraLovasz1982}, implemented in the \texttt{Mathematica} function \texttt{LatticeReduce}, can still find a solution, assuming that the coefficients are rational numbers with relatively small numerators and denominators.

However, this starting Ansatz turns out to be insufficient. Analyzing the prime factorization of our explicit results at the highest spins, $\ell=32$ and $\ell=34$, showed that we also need nested harmonic sums of weight four. After we extended the Ansatz accordingly, the LLL algorithm gave a solution with small coefficients.\footnote{We carried out this reconstruction with the assistance of Claude Code, which helped with the number-theoretic analysis of the explicit results and the application of the LLL algorithm.}

This approach has previously been used to determine the anomalous dimensions of leading-twist operators for general spin from results at fixed spin in QCD~\cite{Velizhanin:2012nm}, in $\mathcal{N}=4$ super Yang--Mills~\cite{Velizhanin:2013vla,Marboe:2014sya,Marboe:2016igj} and in the Gross--Neveu--Yukawa model~\cite{Chakraborty:2026efj}.

\paragraph{Three loops at arbitrary spin.}
We determine the new $\eps^3$ coefficient to be
\begin{align}
    L_3 ={}& - \frac{1331}{4374} + \frac{305}{4374}\,S_1 + \frac{5}{54}\,S_2 + \frac{11}{81}\,S_3 \nn \\[1mm]
    &+ \frac{1}{\ell(\ell+1)}\left[\frac{1}{27}\,S_2 + \frac{80}{243}\,S_{-2} - \frac29\, S_3 - \frac49\, S_{-3} - \frac{4}{27}\,S_1 S_{-2} + \frac{8}{27}\big(S_{1,3}- S_{3,1}\big)\right] \nn \\[1mm]
    &- \frac49\,\frac{S_{-2}}{\ell(\ell+1)^2} + \zeta_3 \left[\frac49 - \frac{8}{27}\left(1+\frac{2}{\ell(\ell+1)}\right)S_1\right].
    \label{ref-114}
\end{align}
As an independent check, we computed $\ell=36$ explicitly after the general formula had been determined and found exact agreement. Together with \eqref{ref-112} and \eqref{ref-113}, this determines $\cOPE^2_{\phi^2 \phi^2 \cJ_\ell}$ to order $\eps^3$ for any even spin $\ell\geq 2$.
The full $\eps$-expanded version of
$\cOPE_{\phi^2\phi^2\cJ_\ell}$ (unsquared),
written in terms of \texttt{HarmonicNumber} and \texttt{PolyGamma} functions, is given in the ancillary file.

It would be interesting to derive the result~\eqref{ref-114} using the Lorentzian inversion formula~\cite{Caron-Huot:2017vep}, for instance to gain insight into the appearance of the specific combination of weight-four harmonic sums $S_{1,3}-S_{3,1}$, which is absent in $\cOPE^2_{\phi\phi\cJ_\ell}$ at order $\eps^3$.

\paragraph{Four loops up to spin 16.} For even spins $\ell=4,\ldots, 16$ we have also computed $\cOPE^2_{\phi^2 \phi^2 \cJ_\ell}$ to $\eps^4$. In the exponentiated form \eqref{ref-113}, part of the $\eps^4$ term can again be determined for general $\ell$ from extrapolation. We find
\begin{align}
    L_4 ={}& r_\ell
    + \zeta_3\bigg[\frac{445}{1458}-\frac{95}{729}\,S_1-\frac{4}{27}\,S_2
    -\frac{2}{27\,\ell^2(\ell+1)^2}
    -\frac{16\,S_1}{27\,\ell(\ell+1)^2}
    \nn\\
    &\hspace{12.8mm}
    +\frac{1}{\ell(\ell+1)}\left(
    -\frac{2}{81}+\frac{106}{243}\,S_1-\frac{8}{27}\,S_1^2
    -\frac{8}{27}\,S_2+\frac{20}{81}\,S_{-2}+\frac{16}{27}\,S_3
    \right)\bigg]
    \nn\\
    &+ \frac{3\zeta_4}{4}\left[\frac49 - \frac{8}{27}
    \left(1+\frac{2}{\ell(\ell+1)}\right)S_1\right]
    + \zeta_5 \left[-\frac{95}{81}+ \frac{80}{81}\left(
    1+\frac{3}{4\,\ell(\ell+1)}\right)S_1\right].
    \label{ref-115}
\end{align}
We did not infer a closed form for the spin-dependent rational coefficient $r_\ell$, but its values up to $\ell=16$ are given in Table~\ref{ref-117}.

Note that the coefficient of $\zeta_4$ at this order follows from the coefficient of $\zeta_3$ in \eqref{ref-114}, as predicted by Eq.~\eqref{ref-094}. The same mechanism predicts the $\zeta_4$ term of $L_5$ from the $\zeta_3$ term of $L_4$, and the $\zeta_6$ term of $L_5$ from the $\zeta_5$ term of $L_4$,\footnote{In principle, $\zeta_6$ at $\eps^5$ could also receive a contribution from a $\zeta_3$ at $\eps^2$; see Eq.~\eqref{ref-094}. However, this is not the case here since $L_2$ contains no $\zeta_3$.}
\begin{align}
    &L_5\big|_{\zeta_4} = \frac34\, L_4\big|_{\zeta_3}\,, &&
    L_5\big|_{\zeta_6} = \frac{5}{4}\left[-\frac{95}{81}+ \frac{80}{81}\left(
    1+\frac{3}{4\,\ell(\ell+1)}\right)S_1\right],
    \label{ref-116}
\end{align}
where $L_4\big|_{\zeta_3}$ denotes the coefficient of $\zeta_3$ in \eqref{ref-115}.
\begin{table}[t]
  \centering\small
  \caption{Spin-dependent coefficients of the order $\eps^4$ term $L_4$ in \eqref{ref-115}.}
  \label{ref-117}
  \vspace{0.5em}
  \begin{tabular}{@{}cl@{}}
    \toprule
    $\ell$ & $r_\ell$ \\
    \midrule
    4  & $82328323/2267481600$ \\
    6  & $6393343097/185177664000$ \\
    8  & $116525044899859/3484302925824000$ \\
    10 & $2429423102579529071/74109489965280000000$ \\
    12 & $44163377358250609645261/1363918464270009648000000$ \\
    14 & $7819220542409065073064882991/243268497287198920817280000000$ \\
    16 & $4755531587753733743058854375717/148554726693872777429011660800000$ \\
    \bottomrule
\end{tabular}
\end{table}

\paragraph{Large-spin limit.}
With the general spin-$\ell$ formula \eqref{ref-114}, we can consider the large-spin limit $\ell \to \infty$. The constraints discussed below were not imposed on the Ansatz, so they provide independent checks of our result. The OPE coefficients $C_{\phi\phi\cJ_\ell}$ and $C_{\phi^2\phi^2\cJ_\ell}$ are part of the conformal block expansion of four-point functions of $\phi$ and $\phi^2$. By crossing symmetry, their large-spin asymptotics are fixed by the singularities of these four-point functions in the crossed-channel light-cone limit~\cite{Fitzpatrick:2012yx,Komargodski:2012ek}. For $C_{\phi\phi\cJ_\ell}$ it follows from $\langle \phi\phi\phi\phi\rangle$, and for $C_{\phi^2\phi^2\cJ_\ell}$ from the mixed correlation function $\langle \phi\phi\phi^2\phi^2\rangle$~\cite{Simmons-Duffin:2016wlq,Bertucci:2022ptt}.  Both OPE coefficients contain the same spin-dependent factor, which cancels in the ratio, and we obtain
\begin{equation}
    \log \frac{\cOPE_{\phi^2\phi^2\cJ_\ell}^2}{4\cOPE_{\phi\phi\cJ_\ell}^2} = 2(\Delta_{\phi^2}-2\Delta_\phi)\log \ell + \text{const}+ O(1/\ell)\,.
    \label{ref-118}
\end{equation}
Since $S_1(\ell) = \log \ell + \gamma_E + O(1/\ell)$ while $S_k(\ell) = \zeta_k + O(1/\ell)$ for $k\geq 2$, the coefficient of $S_1(\ell)$ in $L_n$ at leading order in $1/\ell$ must equal the $\eps^n$ coefficient of $ 2(\Delta_{\phi^2}-2\Delta_\phi)$. This is indeed what we find for $L_3$, as well as for the coefficients of $\zeta_3$, $\zeta_4$ and $\zeta_5$ in $L_4$ in \eqref{ref-115} and for the predicted coefficients of $\zeta_4$ and $\zeta_6$ in $L_5$ in \eqref{ref-116}.

As a further check, the large-spin expansion of \eqref{ref-118} contains only even powers of the conformal spin $1/J$ with $J^2 = \left(\tfrac{\tau_\ell}{2}+\ell\right) \left(\tfrac{\tau_\ell}{2}+\ell -1\right)$, which is the expected property of reciprocity~\cite{Dokshitzer:2005bf,Basso:2006nk,Alday:2015eya}.

\subsection{Five-loop anomalous dimensions at arbitrary spin}\label{ref-119}

As discussed in Sec.~\ref{ref-005}, the all-hard region contains IR divergences generated by the method of regions. These divergences must reproduce the counterterm of $\cJ_\ell$, which provides an efficient approach to compute it, assuming we correctly renormalized the UV divergences.
Up to order $\lambda^4$, we compare the computed $Z_{\cJ_\ell}$ with the known anomalous dimensions~\cite{Derkachov:1997pf} as a strong cross-check on the OPE calculation. This check can be performed before including any normalization factors.

At order $\lambda^5$, which corresponds to a four-loop computation in momentum space, we evaluated the hard-region correlation function for the $\phi \times \phi$ OPE for spins $\ell=4,\ldots,16$. This determines the five-loop counterterms, for which
we verified that the higher poles
are fixed by poles at lower loop orders, as required by the 't Hooft consistency conditions~\cite{tHooft:1973mfk}.
We emphasize that our approach allows us to derive five-loop scaling dimensions through four-loop calculations.
This reduction in loop order is similar to what can be achieved using the R$^*$ operation for renormalization~\cite{Chetyrkin:1982nn,Chetyrkin:1984xa}, which through infrared rearrangement~\cite{Vladimirov:1979zm} enables the extraction of UV counterterms at $L$ loops from at most $(L-1)$-loop massless propagator-type integrals~\cite{Smirnov:1985yck}.
Here we did not resort to infrared rearrangement, but instead leveraged the properties of the method of regions.

Similarly to $L_3$ in the OPE coefficient \eqref{ref-114}, we extrapolated a general-spin formula for the five-loop anomalous dimension from the explicit results at even spins $\ell=4,\ldots, 14$. These results alone are not sufficient to determine a general formula (for $L_3$ we needed results up to $\ell=34$). We therefore additionally imposed known constraints on the asymptotic behavior at small and large spin and further organized the Ansatz such that it satisfies the expected reciprocity principle~\cite{Dokshitzer:2005bf,Basso:2006nk,Alday:2015eya}. At small spin, we required that the singular terms of the analytically continued anomalous dimension as $\ell \to 0$ agree with those in~\cite{Caron-Huot:2022eqs} (see also \cite{Manashov:2025kgf}). At large spin, we required that $\Delta_{\cJ_\ell}^{(5)} \to 2\Delta_\phi^{(5)}$ for $\ell \to \infty$, as expected from~\cite{Fitzpatrick:2012yx,Komargodski:2012ek,Alday:2015ota}, and that it agrees with the large-spin expansion to order $O(\eps^5/\ell^3)$ determined in~\cite{Dey:2017oim}.\footnote{In doing so, we found that the constant $\zeta_3$ term at $O(\eps^5/\ell^3)$ in~\cite[Eq. (2.28)]{Dey:2017oim} should be  $161\zeta_3/972$ instead of $211\zeta_3/1296$. We thank the authors of~\cite{Dey:2017oim} for correspondence and for confirming this typo.} At $\ell=2$, we also required that the anomalous dimension vanish, since $\cJ_2\sim T_{\mu\nu}$ has a protected scaling dimension.

We write
\begin{equation}
    \Delta_{\cJ_\ell} = \ldots + \Delta_{\cJ_\ell}^{(5)}\eps^5 + O(\eps^6)\,,
    \label{ref-120}
\end{equation}
where the ellipsis denotes the known terms through $\eps^4$~\cite{Derkachov:1997pf}.  With our explicit results and these constraints we find the five-loop $\eps^5$ term for arbitrary spin $\ell$,
\begin{align}
\Delta_{\cJ_\ell}^{(5)} ={}& \frac{321511}{68024448}
+ \frac{1}{\ell(\ell+1)}\bigg[\frac{3377}{708588}+\frac{31}{52488}S_1+\frac{41}{2187}S_1^2-\frac{4}{729}S_1^3
+\Big(\frac{65}{2916}-\frac{2}{81}S_1\Big)S_2 \nn\\
&-\frac{37}{1458}S_3+\Big(\frac{22}{2187}-\frac{1}{81}S_1\Big)S_{-2}-\frac{5}{486}S_{-3}-\frac{1}{243}S_{-2,1}\bigg] \nn\\
&+ \frac{1}{\ell^2(\ell+1)^2}\bigg[\frac{5(77\ell+381)}{52488}+\frac{130\ell-71}{2916}S_1-\frac{2\ell+1}{81}S_1^2-\frac{18\ell+11}{486}S_2+\frac{2}{81}S_3 \nn\\
&+\frac{144S_1-54\ell-275}{4374}S_{-2}+\frac{4}{81}S_{-3}
-\frac{16}{243}\Big(S_{1,3}-S_{3,1}+S_{1,-2,1}-\frac{S_{1,-3}+S_{-3,1}}{2}\Big)\bigg] \nn\\
&- \frac{1}{\ell^3(\ell+1)^3}\bigg[\frac{136\ell+149}{4374}+\frac{8\ell+13}{486}S_1-\frac{2(4\ell+1)}{81}S_{-2}\bigg]
- \frac{6\ell+5}{216\,\ell^4(\ell+1)^4} \nn\\
&+ \zeta_3\bigg[-\frac{329}{17496} - \frac{79}{2916\,\ell(\ell+1)} + \frac{4(2\ell+1)}{81\,\ell^2(\ell+1)^2}
+ \frac{4}{81\,\ell(\ell+1)}\Big(1+\frac{2}{\ell(\ell+1)}\Big)S_1\bigg] \nn\\
&+ \Big(1- \frac{6}{\ell(\ell+1)}\Big) \Big( - \frac{1}{81}\,\zeta_4+\frac{40}{729}\,\zeta_5\Big)\,.
\label{ref-121}
\end{align}
After this formula was obtained, we computed $\ell=16$ explicitly and found exact agreement, which provides a strong independent check.
It would be interesting to derive \eqref{ref-121} directly for all spins, instead of extrapolating from a finite number of low-spin results.

Again we find that the $\zeta_4$ term at five loops is not independent but related to the $\zeta_3$ term at $\eps^4$, as predicted by Eq.~\eqref{ref-094}. Similarly, the $\zeta_3$ and $\zeta_5$ terms in \eqref{ref-121} then predict the $\zeta_4$ and $\zeta_6$ terms of the scaling dimension at six loops.

\subsection{Regge intercept}
\label{ref-122}
\begin{figure}
    \centering
    \includegraphics[width=0.9\textwidth]{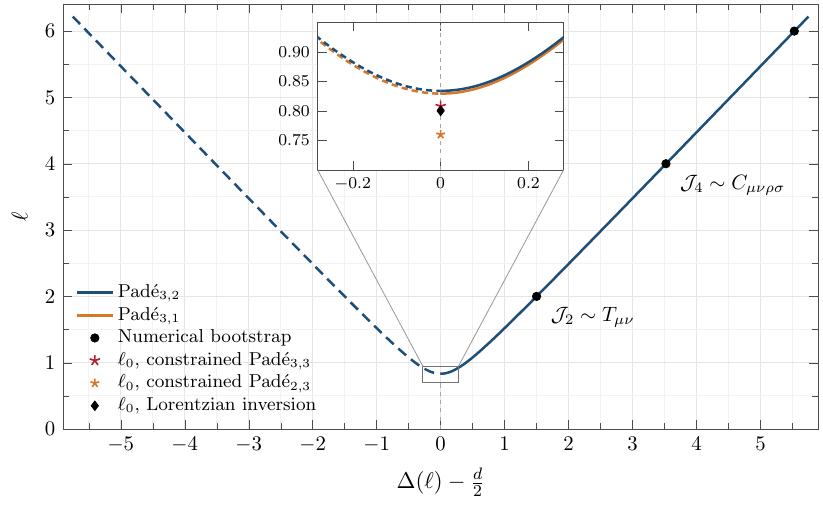}
    \caption{Chew--Frautschi plot of the leading Regge trajectory in the 3d Ising CFT. The solid curve shows $\Delta(\ell)-\tfrac d2=\sqrt{\nu^2(\ell)}$ and the dashed curve is its shadow trajectory $\Delta(\ell)-\tfrac d2=-\sqrt{\nu^2(\ell)}$\,. The two trajectories meet at the Regge intercept $\ell_0$ where $\nu^2(\ell_0)=0$. Here $\nu^2(\ell)$ is analytically continued in $\ell$ and evaluated at $\eps=1$ using the Padé$_{3,2}$ approximation (defined in \eqref{ref-086}) of our five-loop result. The orange curve shows the corresponding Padé$_{3,1}$ at four loops. We exclude the other near-diagonal choices, Padé$_{2,3}$ at five loops and Padé$_{2,2}$ at four loops, since they have poles in $0\leq\eps\leq2$ for some range of $\ell$. The black dots are values for physical operators at even spin from the numerical bootstrap~\cite{Simmons-Duffin:2016wlq}. The stars show two estimates of the 3d intercept, obtained by resumming the series $\ell_0(\eps)$ in \eqref{ref-126} directly at orders $\eps^5$ and $\eps^4$, with the additional condition $\ell_0(\eps=2)=1$. Since this condition is only imposed on the intercept, the value does not need to lie on the trajectory. The diamond gives the numerical value $\ell_0\approx 0.8$, obtained using the Lorentzian inversion formula~\cite{Caron-Huot:2020ouj}.}
    \label{ref-124}
\end{figure}

Our five-loop result~\eqref{ref-121} is an analytic function of the spin, which raises the question of what happens away from even $\ell$. While the physical twist-two operators are only defined for even integers $\ell\geq 2$, the Lorentzian inversion formula~\cite{Caron-Huot:2017vep} gives a canonical way to analytically continue to $\ell\in \mathbb{C}$. The resulting curve, $\Delta(\ell)$ with $\Delta(\ell) = \Delta_{\cJ_\ell} $ at even integer $\ell$, is called a Regge trajectory,\footnote{More precisely, it is the leading Regge trajectory, since the $\cJ_\ell$ operators have the lowest twist at each spin. Higher twist operators lie on subleading trajectories.} and it gives the scaling dimension of a continuous family of light-ray operators defined for complex $\ell$~\cite{Kravchuk:2018htv}. We show this trajectory on a Chew--Frautschi plot, with the spin $\ell$ on one axis and $\Delta(\ell)-\tfrac d 2$ on the other in Fig.~\ref{ref-124}.

A quantity of interest is the Regge intercept $\ell_0$ of the Ising CFT, which is the largest value of $\ell$ for which $\nu(\ell) = \Delta(\ell) -\tfrac d2 =0$. In principle, $\Delta(\ell)$ can be the Regge trajectory of any family of operators in the theory, but in this case the intercept is determined by the curve through the scaling dimensions of the leading-twist operators $\cJ_\ell$.
The Regge intercept controls the behavior of four-point functions of pairwise identical operators in the Regge limit~\cite{Costa:2012cb}. It was computed to order $\eps^4$ in~\cite{Caron-Huot:2022eqs}, and here we extend it to order $\eps^5$.

The intercept is determined by the behavior near $\ell=0$ of $\gamma(\ell)$, which is defined by~\cite{Caron-Huot:2022eqs}
\begin{equation}
    \gamma(\ell) = \Delta(\ell) - 2\Delta_\phi - \ell\,.
\end{equation}
At order $\eps^5$, the singular terms of $\gamma(\ell)$ as $\ell\to 0$ were determined in~\cite{Caron-Huot:2022eqs}. To expand our general formula~\eqref{ref-121} at small $\ell$, we analytically continue the nested harmonic sums from even $\ell$ using the \texttt{HarmonicSums} package~\cite{Ablinger:2014rba}. Besides the singular terms, our five-loop result then also determines the finite term $O(\eps^5 \ell^0)$,
\begin{align}
\label{ref-123}
    \gamma(\ell)\big|_{\eps^5} ={}& -\frac{5}{216}\frac{1}{\ell^4} + \frac{269}{8748}\frac{1}{\ell^3}
    - \Big(\frac{227}{17496}+\frac{13}{486}\zeta_2-\frac{1}{81}\zeta_3\Big)\frac{1}{\ell^2}\nn\\[2mm]
    &+ \Big(\frac{19255}{1417176}+\frac{115}{2916}\zeta_2+\frac{17}{1458}\zeta_3+\frac{1}{12}\zeta_4-\frac{20}{243}\zeta_5\Big)\frac{1}{\ell}\nn\\[2mm]
    &- \Big(\frac{7859}{708588}+\frac{905}{52488}\zeta_2-\frac{53}{1458}\zeta_3+\frac{1139}{11664}\zeta_4+\frac{31}{243}\zeta_5+\frac{4}{81}\zeta_3^2+\frac{157}{729}\zeta_6\Big)
    + O(\ell)\,.
\end{align}

The Regge intercept at order $\eps^5$ then follows from the finite term together with two additional properties of the trajectory near $\ell=0$~\cite{Caron-Huot:2022eqs}. First, the trajectory and its shadow form a single smooth curve (see Fig.~\ref{ref-124} for the upper branch), described by
\begin{equation}
    \nu^2(\ell) = \left( \Delta(\ell) -\frac d2\right)^2,
\end{equation}
which is free of poles at $\ell=0$ order by order in $\eps$. For this reason, the trajectories in \cref{ref-124} are obtained by resumming $\nu^2(\ell)$ rather than $\Delta(\ell)$, and then taking $\Delta(\ell)-\tfrac d2=\pm \sqrt{\nu^2(\ell)}$. Second, the light transform $\mathbf{L}[\phi^2]$ lies on this curve, but on a different branch (see \cite[Fig.~8]{Caron-Huot:2022eqs}), so that $\nu^2(0) = (\Delta_{\phi^2}-\tfrac d2)^2$. This branch lies below the smaller of the two zeros of $\nu^2(\ell)$, the larger one being the intercept. As explained in~\cite{Caron-Huot:2022eqs}, the new finite term in \eqref{ref-123} together with these two properties fixes all singular terms of $\gamma(\ell)$ at $O(\eps^6)$ and the Regge intercept at order $\eps^5$. For the singular terms of $\gamma(\ell)$ at $O(\eps^6)$, we find
\begin{align}
\label{ref-125}
    \gamma(\ell)\big|_{\eps^6} ={}& -\frac{197}{11664}\frac{1}{\ell^5} + \frac{77}{2916}\frac{1}{\ell^4}
    - \Big(\frac{3637}{236196}+\frac{7}{324}\zeta_2-\frac{13}{1458}\zeta_3\Big)\frac{1}{\ell^3}\nn\\[2mm]
    &+ \Big(\frac{72955}{5668704}+\frac{1931}{52488}\zeta_2+\frac{73}{8748}\zeta_3+\frac{109}{1944}\zeta_4-\frac{10}{243}\zeta_5\Big)\frac{1}{\ell^2}\nn\\[2mm]
   &- \Big(\frac{269731}{51018336}+\frac{7667}{314928}\zeta_2+\frac{8069}{472392}\zeta_3+\frac{907}{7776}\zeta_4+\frac{515}{13122}\zeta_5\nn\\[2mm]
    &\hspace{8mm}+\frac{22}{729}\zeta_3^2+\frac{307}{1458}\zeta_6-\frac{49}{162}\zeta_7\Big)\frac{1}{\ell}
    + O(\ell^0)\,.
\end{align}
These terms would provide a check on a full six-loop computation. Solving $\nu^2(\ell)=0$ order by order in $\eps$ and taking the larger solution, we find the Regge intercept
\begin{align}
    \ell_0(\eps) ={}& \cdots + \eps^5\bigg[\frac{1544921}{68024448}+\frac{3407}{52488}\zeta_2+\frac{1301}{17496}\zeta_3+\frac{403}{1458}\zeta_4+\frac{241}{1458}\zeta_5+\frac{4}{81}\zeta_3^2+\frac{157}{729}\zeta_6 \nn\\
    &+\sqrt2\,\bigg(\frac{2762425}{204073344}+\frac{3137}{69984}\zeta_2+\frac{5507}{104976}\zeta_3+\frac{3061}{15552}\zeta_4+\frac{335}{2916}\zeta_5+\frac{1}{162}\zeta_2\zeta_3 \nn\\
    &\hspace{1.4cm}+\frac{7}{162}\zeta_3^2+\frac{307}{972}\zeta_6-\frac{49}{108}\zeta_7\bigg)\bigg] + O(\eps^6)\,,
    \label{ref-126}
\end{align}
where the lower orders are given in~\cite{Caron-Huot:2022eqs}.

Unlike the scaling dimensions and OPE coefficients, which contain no $\zeta_2$, the expressions \eqref{ref-123}, \eqref{ref-125} and \eqref{ref-126} all contain $\zeta_2$. It arises from the analytic continuation of the harmonic sums to $\ell\to 0$, e.g. $S_1(\ell) = \zeta_2 \ell + O(\ell^2)$.

To obtain estimates in three dimensions, we follow the discussion in~\cite{Caron-Huot:2022eqs} and impose $\ell_0(2) = 1$ and consider a Padé approximant Pad\'e$_{3,3}$ using this condition and our $\eps^5$ result. This gives $\ell_0(1) \approx 0.808$, compared with $\ell_0(1) \approx 0.76$ at $O(\eps^4)$, which brings the estimate closer to the numerical result $\ell_0(1)\approx 0.8$
obtained using the Lorentzian inversion formula~\cite{Caron-Huot:2020ouj}; see Fig.~\ref{ref-124}.

\section{Results in the general flavor theory}
\label{ref-127}

The calculation in the single-scalar theory can straightforwardly be generalized to a theory with arbitrary flavor structure,
\begin{align}
    \mathcal{L} = \frac12 \partial_\mu\phi^a \partial^\mu \phi^a + \frac{16\pi^2}{4!}\lambda^{abcd}\,\mu_{\rm MS}^{\eps}\phi^a\phi^b\phi^c\phi^d\,,
\end{align}
by adapting the flavor factors in the Feynman rules, leaving the kinematics unchanged.
Composite operators can similarly be included with arbitrary flavor structure, such as $\kappa^a\phi^a$ and $\frac12\kappa^{ab}\phi^a\phi^b$. Correlation functions computed in this general flavor theory can subsequently be specialized to specific theories to extract CFT data for operators in any representation of the global symmetry.
To exemplify this extraction, we will derive general results in Secs.~\ref{ref-128} and~\ref{ref-131}, and map them to the critical $O(n)$ model in Sec.~\ref{ref-136}.
In the same way, any OPE coefficient involving $\phi$ and $\phi^2$ operators in any $\phi^4$ Wilson--Fisher CFT can be obtained from our results up to order $\eps^4$, which we leave to future work.

All results in this section are computed using our \texttt{Forcer}-based framework described in Sec.~\ref{ref-076}. It would be worthwhile to extend this to higher orders using \texttt{HyperlogProcedures}.

\subsection{Two-point functions}
\def\ccol{\textcolor{black}{\kappa}}
\label{ref-128}

In the following, we will use graphical notation to represent the tensor structures. These are the Feynman diagrams from which the expression originates, but where only the flavor dependence is kept. For example,
\begin{align}
    \tgraph{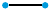} &= \ccol^a \ccol^a \,,
    & \tgraph{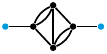} &= \ccol^a \lambda^{abcd}\lambda^{bcef}\lambda^{degh}\lambda^{fghi}\ccol^i\,,\nn\\[2mm]
    \dgraph{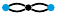} &= \ccol^{ab}\lambda^{abcd}\ccol^{cd}\,,
    &\dgraph{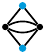} &= \ccol^{ab}\lambda^{acde}
    \lambda^{bcdf}\ccol^{ef}\,,
\end{align}
where black vertices correspond to the symmetric tensor $\lambda^{abcd}$, and the blue vertices indicate $\ccol^a$ or $\ccol^{ab}$, depending on their valency.
For brevity, we also set $L=\tfrac12\log(\mu^2 x^2) \to 0$, by the choice of renormalization scale $\mu^2 = 1/ x^2$, but we provide the full expressions in the ancillary file.

The two-point function of $\phi^a$ is
\begin{align}
&(d-2)S_d \, x^{d-2}\,\langle \ccol\cdot\phi(x) \, \ccol\cdot\phi(0)\rangle
=
\tgraph{0}
\nn\\[0.4em]
&\quad
+\left[
-\frac{13}{48}
+\frac{\eps}{576}\left(-345-2\pi^2\right)
+\frac{\eps^2}{2304}
\left(-2595-26\pi^2-16\zeta_3\right)
\right]
\tgraph{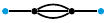}
\nn\\[0.4em]
&\quad
+\left[
\frac{167}{96}
+\frac{\eps}{384}
\left(2781+14\pi^2+96\zeta_3\right)
\right]
\tgraph{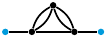}
+\frac{181}{512}\,
\tgraph{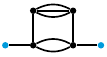}
\nn\\[0.4em]
&\quad+\frac{169}{2304}\,
\tgraph{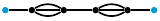}
+\frac{1}{256}\left(-1111-160\zeta_3\right)\,
\tgraph{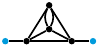}
+\frac{1}{512}\left(-1851-144\zeta_3\right)\,
\tgraph{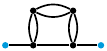}
\nn\\[0.4em]
&\quad
+\frac{1}{32}\left(-261+8\zeta_3\right)\,
\tgraph{4e} + O(\eps^5)\,,
\label{ref-129}
\end{align}
where the remainder $O(\eps^5)$ is understood in the combined power counting
$\lambda\sim\eps$.
In this section, all operator insertions include their UV counterterms, but we omit superscripts ${}^R$ to avoid cluttering of indices.
As in \cref{ref-073}, we divide the two-point functions by the free theory normalization.

Similarly, the two-point function of $\tfrac12 \phi^a\phi^b$ is
\begin{align}
&2[(d-2)S_d]^2x^{2(d-2)}\langle
  \ccol^{ab}\,\tfrac12\phi^a\phi^b(x)\,
  \ccol^{cd}\,\tfrac12\phi^c\phi^d(0)
  \rangle
  {}={}
\dgraph{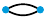}
\nn\\[2pt]
&\quad+
\left[
-1
-\frac{\eps\pi^2}{24}
+\frac{\eps^2}{48}
 \left(
 48-\pi^2-76\zeta_3
 \right)
\right]
\dgraph{1}
\nn\\[2pt]
&\quad+
\left[
-\frac{13}{24}
-\frac{\eps}{288}
 \left(
 345+2\pi^2
 \right)
\right]
\dgraph{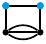}
+
\frac{\eps}{16}
\left(
-48+\pi^2+60\zeta_3
\right)
\dgraph{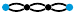}
\nn\\
&\quad+
\left[
\frac{3}{2}
+\frac{\eps}{12}
 \left(
 -39+\pi^2+72\zeta_3
 \right)
\right]
\dgraph{2c}
+
\frac{167}{48}\,
\dgraph{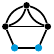}
+
\frac{187}{144}\,
\dgraph{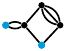}
+\frac{1}{6}\left(17-30\zeta_3\right)\,
\dgraph{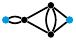}
\nn\\
&\quad
+
\frac{1}{6}\left(17-24\zeta_3\right)\,
\dgraph{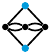}
-
\left(
5+4\zeta_3
\right)
\dgraph{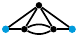}
+
\left(
2-2\zeta_3
\right)
\dgraph{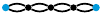}
+\ldots+O(\eps^5)\,,
\label{ref-130}
\end{align}
where we have imposed symmetry in exchanging the two $\ccol^{ab}$ vertices.
For two insertions with different tensors, $\kappa_1^{ab}$ and $\kappa_2^{cd}$, this should be understood as
\begin{align}
    \frac{187}{144}\,\dgraphcd{3b}
    = \frac{187}{288}\,\dgraphcd{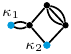} +
     \frac{187}{288}\,\dgraphcd{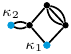} \ ,
\end{align}
and similarly for the only other tensor structure that is not symmetric by itself.

\subsection{Matrix elements}\label{ref-131}
We will compute the unnormalized OPE coefficients for $\phi\phi\to\phi^2$, $\phi\phi^2\to\phi$ and $\phi^2\phi^2\to\phi^2$ in the general flavor theory. Together with the two-point functions, these can be specified to a normalized OPE in theories with specific symmetry groups, which we will exemplify in the $O(n)$ model in the next subsection.

The unnormalized OPE in the matrix-element approach can be written as\begin{align}
    \langle
    \ccol {\,\cdot\,} \phi(x) \,
    \ccol {\,\cdot\,} \phi(0)
    \ \phi^{a}(p_1)
    \phi^{b}(p_2)\rangle
=
    \tilde\cOPE_{\phi\phi\to\phi^2}^{cd}(x)\,
    \langle
    \mathcal{O}^{cd}_{\phi^2}(0)
    \ \phi^{a}(p_1) \phi^{b}(p_2)\rangle
    +\ldots\,,
    \label{ref-132}
\end{align}
where we work at leading order in small $p_1$, $p_2$, and small $x$.
The counterterms of the $\phi^2$ operator are included as
\begin{align}
    \cO_{\phi^2}^{ab} = Z_{\phi^2}^{ab,cd} (\cO_{\phi^2}^{\text{bare}})^{cd}\,.
\end{align}
To avoid a clash between flavor indices and operator labels, we write $\tilde C_{ij\to k}$ in this section, as opposed to $\tilde C_{ij}{}^k$.

When the full correlation functions are considered, both sides of Eq.~\eqref{ref-132} are UV and IR finite. As described in Sec.~\ref{ref-005}, the extraction of the OPE coefficient is simplified by restricting to the fully hard region of the renormalized correlation function on the left-hand side.
This leaves just the tree-level contact term on the right-hand side, multiplied by $Z_{\phi^2}$, which results from the introduced IR divergences in the hard region.
This tensor is known to six loops in the general flavor theory~\cite{Bednyakov:2021ojn} and can be inverted perturbatively in powers of small $\lambda$.

Using that
\begin{equation}
    \tilde C^{cd}_{\phi\phi\to\phi^2}\,
    \langle
    \left.
    \mathcal{O}^{cd}_{\phi^2}(0)
    \ \phi^{a}(p_1)
    \phi^{b}(p_2)\rangle
    \right|_\text{tree}
    =
    Z_{\phi^2}^{cd,ab}
    \tilde C^{cd}_{\phi\phi\to\phi^2}
    \,,
\end{equation}
we extract the OPE coefficient from the matrix element as
\begin{align}
    &\tilde C^{ab}_{\phi\phi\to\phi^2}
    =
    (Z^{-1}_{\phi^2})^{cd,ab}
    \left.
    \langle
    \ccol {\,\cdot\,} \phi(x) \,
    \ccol {\,\cdot\,} \phi(0)
    \ \phi^{c}(p_1)
    \phi^{d}(p_2)\rangle
    \right|_\text{hard}
    \nn\\&\quad
    =
2\,\cdgraph{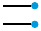}
+
\left(
\frac{\eps\pi^2}{24}
+\frac{\eps^2\zeta_3}{12}
+\frac{\eps^3\pi^4}{1280}
\right)
\cdgraph{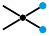}
\nn\\[2pt]&\qquad
+
\left[
-\frac{3}{2}
-\frac{\eps}{24}\left(30+\pi^2\right)
-\frac{\eps^2}{1152}
\left(
1584+72\pi^2+96\zeta_3+\pi^4
\right)
\right]
\cdgraph{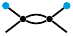}
\nn\\[2pt]
&\qquad+
\left[
8+\frac{\eps}{24}\left(400+7\pi^2\right)
\right]
\cdgraph{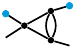}
+
\left[
\frac{1}{6}
-\frac{\eps}{96}\left(88+\pi^2\right)
\right]
\cdgraph{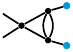}
\nn\\&\qquad
+
\left[
-\frac{79}{144}
-\frac{\eps}{64}\left(61+\pi^2\right)
\right]
\cdgraph{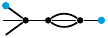}
\nn\\&\qquad
+
\left[
\frac{1}{6}\left(1+6\zeta_3\right)
+\frac{\eps}{120}
\left(
150+5\pi^2+120\zeta_3+\pi^4
\right)
\right]
\cdgraph{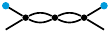}
+\ldots + O(\eps^5)\,,
\label{ref-133}
\end{align}
where each term in $\tilde C^{ab}_{\phi\phi\to\phi^2}$ is order $\kappa^2$ and  free of $1/\eps$ poles. As before, the dots indicate that we have computed this up to order $\eps^4$.
We have imposed symmetry in exchanging the two $\ccol$ tensors and in the $a$ and $b$ flavor indices.
The most general expressions with tensors $\kappa_1$ and $\kappa_2$ and indices $a$ and $b$ can be restored through
\begin{align}
    8\,\raisebox{0.65mm}{$\cdgraphPerms{3a}$} =
    2\,\raisebox{0.65mm}{$\cdgraphPerms{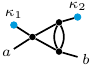}$}
    +2\,\raisebox{0.65mm}{$\cdgraphPerms{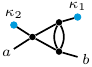}$}
    +2\,\raisebox{0.65mm}{$\cdgraphPerms{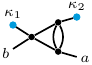}$}
    +2\,\raisebox{0.65mm}{$\cdgraphPerms{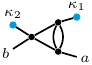}$}\,,
\end{align}
and similarly for other tensor structures.

Similarly, we have computed the matrix element for $\phi\phi^2\to\phi$,
\begin{align}
&(d-2)S_d\,x^{d-2}\,\tilde C^a_{\phi\phi^2\to\phi}
    =(d-2)S_d\,x^{d-2}
    (Z_\phi^{-1})^{ba}
    \left.
    \langle
    \ccol^{cd}\mathcal{O}_{\phi^2}^{cd}(x) \,
    \ccol {\,\cdot\,} \phi(0)
    \ \phi^b(p_1) \rangle
    \right|_\text{hard}
    \nn\\
&\quad=
\cdtwograph{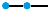}
-
\left[
1
+\frac{\eps}{48}\left(48+\pi^2\right)
+\frac{\eps^2}{48}\left(48+\pi^2+2\zeta_3\right)
\right]
\cdtwograph{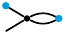}
\notag\\[2pt]
&\qquad-
\left[
\frac{13}{48}
+\frac{\eps}{576}\left(345+2\pi^2\right)
\right]
\cdtwograph{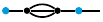}
+
\left[
\frac{11}{4}
+\frac{\eps}{16}\left(98+\pi^2\right)
\right]
\cdtwograph{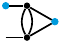}
\notag\\[2pt]
&\qquad+
\left[
1
+\frac{\eps}{24}\left(48+\pi^2+18\zeta_3\right)
\right]
\cdtwograph{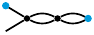}
-\frac{17}{2}\,\cdtwograph{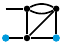}
+\frac{235}{288}\,\cdtwograph{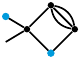}
\notag\\[2pt]
&\qquad-
\frac{1}{12}\left(19+18\zeta_3\right)\,\cdtwograph{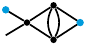}
-\frac{1}{12}\left(37+6\zeta_3\right)\,\cdtwograph{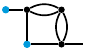}
-\frac{1}{4}\left(11+2\zeta_3\right)\,\cdtwograph{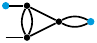}
\notag\\[2pt]
&\qquad-
\frac{1}{2}\left(2+\zeta_3\right)\,\cdtwograph{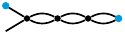}
+\frac{167}{96}\,\cdtwograph{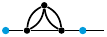}
+\frac{13}{48}\,\cdtwograph{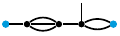}
+
\frac{1}{2}\left(-17+4\zeta_3\right)\,\cdtwograph{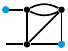}
\nn\\&\qquad+\ldots+ O\!\left(\eps^5\right),
\label{ref-134}
\end{align}
and we have computed the matrix element relevant for the OPE $\phi^2\phi^2\to\phi^2$ in the general flavor theory,
\begin{align}
&(d-2)S_d\,x^{d-2}\,
\tilde C^{ab}_{\phi^2\phi^2\to\phi^2}
    \nn\\&\quad=
    (d-2)S_d\,x^{d-2}\,(Z^{-1}_{\phi^2})^{gh,ab}\left.
    \langle
    \ccol^{cd} \mathcal{O}_{\phi^2}^{cd}(x) \,
    \ccol^{ef} \mathcal{O}_{\phi^2}^{ef}(0)
    \ \phi^g(p_1)
    \phi^h(p_2)
    \rangle
    \right|_\text{hard}
    \nn\\&\quad=
2\,\ddgraph{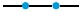}
+\frac{\varepsilon\pi^2}{24}\,\ddgraph{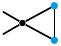}
-
\left[
4+\frac{\varepsilon}{12}\left(48+\pi^2\right)
\right]
\ddgraph{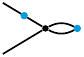}
-\frac{3}{2}\,\ddgraph{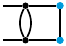}
\nn\\[2pt]&\qquad
-\frac{13}{24}\,\ddgraph{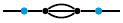}
+
11\,\ddgraph{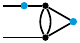}
+2\,\ddgraph{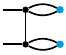}
+4\,\ddgraph{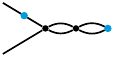}
+6\zeta_3\,\ddgraph{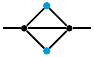}
+\ldots+O\!\left(\varepsilon^5\right).
\label{ref-135}
\end{align}

\subsection[Application to the \texorpdfstring{$O(n)$}{O(n)} model]{\boldmath Application to the $O(n)$ model}
\label{ref-136}

With the correlation functions in the general flavor theory at hand, specifying to a specific CFT is a matter of inserting the right tensor structures.
For the $O(n)$ model, we replace
\begin{align}
    \lambda^{abcd} = \frac{\lambda_*^{O(n)}}{3}
    \left(
    \delta^{ab}\delta^{cd} + \delta^{ac}\delta^{bd} +
    \delta^{ad}\delta^{bc}\right),
\end{align}
with fixed-point coupling
\begin{align}
    \lambda_*^{O(n)} &=
    \frac{3}{n+8}\eps
    + \frac{9(3n+14)}{(n+8)^3}\eps^2
    + \left(
        \frac{-99n^3+330n^2+5280n+13632}{8(n+8)^5}-\frac{36(5n+22)}{(n+8)^4}\zeta_3
    \right)\eps^3
    \nn\\&\qquad+\ldots+O(\eps^8)\,,
    \label{ref-137}
\end{align}
known up to seven loops~\cite{Kompaniets:2017yct,Schnetz:2016fhy,Schnetz:2022nsc}.
In this way, we obtain all OPE coefficients involving
the field $\phi$ in the fundamental representation,
the singlet operator $\phi^2_S$, and $\phi^2_T$ in the traceless symmetric representation, up to order $\eps^4$, as summarized in Table~\ref{ref-138}.

\begin{table}[t]
  \centering
   \caption{
      Perturbative results for squared, normalized OPE coefficients in the
      critical $O(n)$ model. $\phi$ is the first operator in the vector representation, while $\phi^2_S$ and $\phi^2_T$ refer to the first operators in the singlet and two-index traceless symmetric representations, respectively. The OPE coefficients involving operators at arbitrary multiplicity, $\phi^k_{T_k}$, are derived in Sec.~\ref{ref-140}.
    }
    \label{ref-138}
    \vspace{0.5em}
  \renewcommand{\arraystretch}{1.18}
  \setlength{\tabcolsep}{7pt}
  \begin{tabular}{@{}lccc@{}}
    \toprule
    OPE coefficient
      & LO
      & Previous results
      & This work \\
      \midrule
      \(\cOPE_{\phi\phi\phi^2_S}^2\)
    & $2/n$
  & $\eps^3$\,\cite{Dey:2016mcs} & $\eps^4$\\
  $\cOPE_{\phi\phi\phi^2_T}^2$
  & $2$
  & $\eps^3$\,\cite{Dey:2016mcs} & $\eps^4$\\
  $\cOPE_{\phi^2_S\phi^2_S\phi^2_S}^2$
  & $8/n$
  & $\eps^1$\,\cite{Henriksson:2020jwk} & $\eps^4$\\
  $\cOPE_{\phi^2_S\phi^2_T\phi^2_T}^2$
  & $8/n$
  & $\eps^1$\,\cite{Bertucci:2022ptt} & $\eps^4$\\
  $\cOPE_{\phi^2_T\phi^2_T\phi^2_T}^2$
  & 8
  & $\eps^1$\,\cite{Bertucci:2022ptt} & $\eps^4$\\[2mm]
   $\cOPE^2_{\phi^2_S \phi^k_{T_k} \phi^k_{T_k}}$ & $2k^2/n$ & $\eps^0$ & $\eps^4$\\[2.3mm]
      \bottomrule
    \end{tabular}
  \end{table}

With $O(n)$ flavor symmetry, the two-point function of $\phi^a$ in Eq.~\eqref{ref-129}
specializes to
\begin{align}
&
\mathcal{N}_\phi^2\,\delta^{ab}
=
(d-2)S_d x^{2\Delta_\phi}\mu^{2\gamma_\phi}
\langle \phi^a(x) \, \phi^b(0)\rangle \nn \\
&=
\delta^{ab}
\bigg[
1-\frac{13\,\eps^2(n+2)}{16(n+8)^2}
\nn\\&\quad
-\frac{\eps^3(n+2)}{192(n+8)^4}\left(
13808 + 2984 n + 11 n^2 + 2(n+8)^2 \pi^2
\right)
+\ldots+O(\eps^5)\bigg]\,.
\end{align}
Similarly, for the normalization of the $\phi^2$ operator in the singlet representation, we take $\kappa^{ab} = \delta^{ab}$ in \eqref{ref-130},
\begin{align}
     \mathcal{N}_{\phi^2_S}^2
    &=
    \frac{2}{n}\,[(d-2)S_d]^2\,x^{2\Delta_{\phi^2_S}}\mu^{2\gamma_{\phi^2_S}}
    \langle
  \tfrac12\phi^2(x)\,
  \tfrac12\phi^2(0)
  \rangle    \nn\\
    &=
    1 - \frac{\varepsilon(n+2)}{n+8}
    -\frac{\eps^2(n+2)}{24(n+8)^3}
    \left(3(152+49n)
    +(n+8)^2\pi^2\right)
    +\ldots+O(\eps^5)\,.
\end{align}
For the $\phi^2$ operator in the two-index traceless symmetric representation, we choose the tensor $\ccol^{ab}$ to be traceless-symmetric.
A convenient choice of traceless-symmetric matrix is $\ccol_i^{ab}=t_i^at_i^b$ (where $i$ labels the two $\ccol^{ab}$ matrices)\footnote{Since we have not distinguished the two $\kappa^{ab}$ matrices in \eqref{ref-130}, we replace them in a symmetric way:
    ${\kappa^{ab}\kappa^{cd}\to \tfrac12(
    t_1^at_1^b  \, t_2^c t_2^d
    + t_2^a t_2^b \, t_1^ct_1^d)}$.}
with $t_i^2=0$, leading to
\begin{align}
    \mathcal{N}^2_{\phi^2_T} &=
    \frac{2\,[(d-2)S_d]^2}{(t_1\cdot t_2)^2}\,x^{2\Delta_{\phi^2_T}}\mu^{2\gamma_{\phi^2_T}}
    \langle
  \tfrac12(t_1{\,\cdot\,}\phi)^2(x)\,
  \tfrac12(t_2{\,\cdot\,}\phi)^2(0)
  \rangle
  \nn\\&
    =  1 - \frac{2\varepsilon}{n+8}
    -\frac{\eps^2}{24(n+8)^3}
    \left(
        912+318n+3n^2+2(n+8)^2\pi^2
    \right)
    +\ldots+O(\eps^5)\,.
\end{align}
Here we note that the prefactor $(t_1\cdot t_2)^{-2}$ is conventional.
The full normalizations entering the OPE coefficients below are
\begin{align}
    N_\phi^2=\frac{\mathcal{N}_\phi^2}{(d-2)S_d\,\mu^{2\gamma_\phi}}\,,\qquad
    N^2_{\phi^2_S}=\frac{n\,\mathcal{N}^2_{\phi^2_S}}{2[(d-2)S_d]^2\mu^{2\gamma_{\phi^2_S}}}\,,\qquad
    N^2_{\phi^2_T}=\frac{\mathcal{N}^2_{\phi^2_T}}{2[(d-2)S_d]^2\mu^{2\gamma_{\phi^2_T}}}\,.
\end{align}

The extraction of the OPE coefficients proceeds in the same way. The OPE coefficients $\cOPE_{\phi\phi\phi^2_S}$ and
$\cOPE_{\phi\phi\phi^2_T}$
can be extracted from either one of the channels involving $\phi,\phi,\phi^2$; Eq.~\eqref{ref-133} specializes to
\begin{align}
    \frac{N_\phi^2}{N_{\phi^2_S}}
   \cOPE_{\phi\phi\phi^2_S}\,\ccol^2\,\delta^{ab}
    + \frac{N_\phi^2}{N_{\phi^2_T}}\cOPE_{\phi\phi\phi^2_T}\,\left(\ccol^a\ccol^b - \tfrac{\ccol^2}{n} \delta^{ab}\right)
    &=
    \tilde \cOPE_{\phi\phi\to\phi^2}^{ab}\,,
\end{align}
while \eqref{ref-134} specializes to
\begin{align}
    N_{\phi^2_S}\,
   \cOPE_{\phi\phi\phi^2_S}\,\ccol^a
    &=
    \left.
        \tilde\cOPE_{\phi\phi^2\to\phi}^{a}
    \right|_{\ccol^{ab}\to\delta^{ab}}\,,
    &&
    N_{\phi^2_T}\,
   \cOPE_{\phi\phi\phi^2_T}\,t^a (\ccol\cdot t)
    =
    \left.
        \tilde\cOPE_{\phi\phi^2\to\phi}^{a}
    \right|_{\ccol^{ab}\to t^at^b}\,.
\end{align}
We confirmed the consistency between these extractions up to order $\eps^3$, and used it to determine $N_{\phi^2_S}$ and $N_{\phi^2_T}$ at order $\eps^4$. The $\phi^2\phi^2\phi^2$ OPE coefficients can similarly be obtained from our results,
\begin{align}
& N_{\phi^2_S}\,\cOPE_{\phi^2_S\phi^2_S\phi^2_S}\,\delta^{ab} =
\left.
\tilde C^{ab}_{\phi^2\phi^2\to\phi^2}
\right|_{\ccol^{ab}\ccol^{cd}\to\delta^{ab}\delta^{cd}}
\nn\\
& N_{\phi^2_S}\,\cOPE_{\phi^2_S\phi^2_T\phi^2_T}\,t^at^b =
\left.
\tilde C^{ab}_{\phi^2\phi^2\to\phi^2}
\right|_{\ccol^{ab}\ccol^{cd}\to\tfrac12(\delta^{ab}t^c t^d + t^at^b\delta^{cd})}
\nn\\
& \frac{N^2_{\phi^2_T}}{N_{\phi^2_S}}\,\cOPE_{\phi^2_S\phi^2_T\phi^2_T}\,\delta^{ab}(t_1 \cdot t_2)^2
+
N_{\phi^2_T} \, \cOPE_{\phi^2_T\phi^2_T\phi^2_T}
\,(t_1\cdot t_2)
\left(\frac{t_1^a t_2^b + t_2^a t_1^b}{2} - \frac{(t_1\cdot t_2)}{n}\delta^{ab}\right)
\nn\\&\hspace{7cm}
=
\left.
\tilde C^{ab}_{\phi^2\phi^2\to\phi^2}
\right|_{\ccol^{ab}\ccol^{cd}\to\tfrac12(t_1^at_1^b t_2^ct_2^d
+ t_2^at_2^bt_1^c t_1^d)}\,,
\end{align}
where the explicit tensor structures define our overall normalizations.\footnote{For completeness, we note that our conventions of the tensor structures differ from those in the review~\cite{Henriksson:2022rnm}
by overall factors of
    $\frac{n\sqrt{2}}{\sqrt{(n-1)(n+2)}}$
and
    $\frac{2n \sqrt{2(n-1)(n+2)}}{(n-2)(n+4)}$
for
$C^2_{\phi\phi\phi_T^2}$ and $C^2_{\phi^2_T\phi^2_T\phi^2_T}$, respectively.
}
Our full results up to order $\eps^4$ are presented in Appendix~\ref{ref-162}. The leading-order terms are
{\allowdisplaybreaks
\begin{align}
    \cOPE^2_{\phi\phi\phi^2_S} &= \frac{2}{n}\left[1+(n+2)\left(
    -\frac{\eps}{n+8}+\ldots+O(\eps^5)
    \right)\right],
    \nn\\
    \cOPE^2_{\phi\phi\phi^2_T} &=
    2\left[ 1-\frac{2\,\eps}{n+8}+\ldots+O(\eps^5)\right],
    \nn\\
    \cOPE^2_{\phi^2_S\phi^2_S\phi^2_S} &=
    \frac{8}{n}\left[1+(n+2)\left(
    -\frac{3\,\eps}{n+8}+\ldots+O(\eps^5)
    \right)\right],
    \nn\\
    \cOPE^2_{\phi^2_S\phi^2_T\phi^2_T} &=
    \frac{8}{n}\left[1-\frac{n+6}{n+8}\eps + \ldots+ O(\eps^5)\right] ,
    \nn\\
    \cOPE^2_{\phi^2_T\phi^2_T\phi^2_T} &=
    8\left[1-\frac{6\,\eps}{n+8}+\ldots+O(\eps^5)\right].
    \label{ref-139}
\end{align}}We note that $C_{\phi^2_S\phi^2_T\phi^2_T}$ can be obtained in two different ways from $\tilde C_{\phi^2\phi^2\to\phi^2}^{ab}$ in the general theory, which we use as a consistency check.

\paragraph{\boldmath Cross-checks and constraints at $n=0$.}
Besides agreement with previous results in the $\varepsilon$-expansion, summarized in Table~\ref{ref-138},
we also agree with existing results in the large-$n$ expansion. The available results are
up to order $1/n^2$ for $\cOPE^2_{\phi\phi\phi^2_S}$~\cite{Lang:1993ct}
and $\cOPE^2_{\phi^2_S\phi^2_S\phi^2_S}$~\cite{Goykhman:2019kcj}; and up to order $1/n$ for
$\cOPE^2_{\phi\phi\phi^2_T}$~\cite{Dey:2016mcs,Lang:1991kp}, and
$\cOPE^2_{\phi^2_S\phi^2_T\phi^2_T}$,
$\cOPE^2_{\phi^2_T\phi^2_T\phi^2_T}$~\cite{Bertucci:2022ptt}.
Moreover, the OPE coefficients involving $\phi^a$ or $\phi^2_S$ (but not $\phi^2_T$) agree with our results in the Ising model for $n=1$.

In addition, we verified the following relations between the OPE coefficients that follow at all orders in $\eps$ from low-rank degeneracies in the representation theory of $O(n)$~\cite{Artico:2026mfc}:
\begin{align}
    \left.
    (n \,\cOPE_{\phi\phi\phi^2_S}^2 )
    \right|_{n=0}
    &=
    \left.
   \cOPE_{\phi\phi\phi^2_T}^2
    \right|_{n=0}\,,
    &&\left.
    (n \,\cOPE_{\phi^2_S\phi^2_S\phi^2_S}^2 )
    \right|_{n=0}
    =
    \left.
    (n \,\cOPE_{\phi^2_S\phi^2_T\phi^2_T}^2 )
    \right|_{n=0}
    =
    \left.
   \cOPE_{\phi^2_T\phi^2_T\phi^2_T}^2
    \right|_{n=0}\,.
\end{align}
Similarly, the corrections to the free-theory results of
$\cOPE_{\phi\phi\phi^2_S}^2$ and
$\cOPE_{\phi^2_S\phi^2_S\phi^2_S}^2$ vanish for $n=-2$, which follows from the fact that the $\phi^4$ interaction vanishes for $n=-2$, while the $\phi$ and $\phi^2_S$ operators exist~\cite{Artico:2026mfc}.
There are no similar constraints on OPE coefficients involving $\phi^2_T$, because this operator is itself evanescent at $n=-2$.

\section{Results for towers of operators in the
\texorpdfstring{\boldmath $O(n)$}{O(n)} model:
\texorpdfstring{$\phi^2_S\phi^k_{T_k} \phi^k_{T_k}$}{phi\textasciicircum{}2(S)
phi\textasciicircum{}k(Tk) phi\textasciicircum{}k(Tk)}
}
\label{ref-140}

A natural family of OPE coefficients to consider in the $O(n)$ model is
$C_{\phi^2_S \phi^k_{T_k}\phi^k_{T_k}}$ involving
the singlet operator ${\phi^2_S= \tfrac12 \phi\cdot\phi}$ and two insertions of the maximally traceless-symmetric operator $\phi^k_{T_k}$, for arbitrary $k$.
For convenience, the latter can be taken to be $\phi^k_{T_k}=\tfrac1{k!} (t\cdot\phi)^k$
with $t^2=0$.
Neither of these operators mixes with other operators, and the calculation of the normalized OPE coefficient is insensitive to the norm of $\phi^k_{T_k}$ when computed in the matrix-element method in the channel $\phi^2_S\times \phi^k_{T_k}\to\phi^k_{T_k}$.

\begin{table}[t]
  \centering
    \caption{
Diagrams for the matrix-element calculation of $\phi^2_S\times \phi^k_{T_k}\to\phi^k_{T_k}$ at leading and subleading order, and their evaluation in the hard region upon inserting the Feynman rules (up to an overall factor $16\pi^2/3$). The large off-shell momentum $q$ flows in and out of the blue vertices, while the momenta for all external lines are set to zero, making the calculation $k$-independent except for permutation factors. We simplified the expression in the evaluation column by setting $t\cdot t=0$ and taking the coefficient of $(t\cdot z)^k$.
  }
  \label{ref-141}
  \vspace{0.5em}
  \renewcommand{\arraystretch}{1.18}
  \setlength{\tabcolsep}{7pt}
  \begin{tabular}{lccc}
        \multicolumn{1}{c}{Diagram}
        & Symmetry factor & Permutation factor
        & Evaluation
        \\
        \toprule
$\Genkgraph{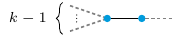}$
        & 1 & $k$
        & $1/q^2$
        \\[3mm]
$\Genkgraph{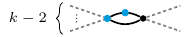}$
        & 1 & $\tfrac12 k (k-1)$
        & $-2\lambda\int_\ell \,\frac{1}{\ell^4 (q+\ell)^2}$
        \\[3mm]
$\Genkgraph{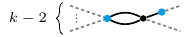}$
        & $\tfrac12$ & $k (k-1)$
        & $-\frac{2\lambda}{q^2}\int_\ell \,\frac{1}{\ell^2 (q+\ell)^2}$
        \\[2mm]
$\Genkgraph{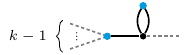}$
        & $\tfrac12$ & $k$
        & $-\frac{\lambda\,(n+2)}{q^2}\int_\ell\, \frac{1}{\ell^2 (q+\ell)^2}$
        \\
    \bottomrule
  \end{tabular}
\end{table}

Since the OPE of interest only contains operators without derivatives, we simply set all external momenta to zero in the hard-region expansion.
The matrix-element approach involves diagrams with $k$ external lines, but any permutation gives the same contribution, thus leading only to an overall $k$-dependent factor. This is illustrated in Table~\ref{ref-141} for the diagrams at leading and subleading order.

The normalized OPE coefficient can be extracted from the matrix element in the hard region as
\begin{align}
    \frac{
   \cOPE_{\phi^2_S \phi^k_{T_k} \phi^k_{T_k}}}{ x^{\Delta_{\phi^2_S}}}
    (t\cdot z)^k
    =
    \frac{1}{N_{\phi^2_S}}
    Z_{\phi^k_{T_k}}^{-1}\,
    \Big\langle
       \frac12 Z_{\phi_S^2}\phi^2(x) \,
        \frac1{k!}Z_{\phi_{T_k}^k}(t\cdot\phi(0))^k
        \,
        \prod_{i=1}^k
        z\cdot  \phi (p_i=0)
    \Big\rangle \,,
\end{align}
where the counterterm $Z_{\phi^k_{T_k}}$ cancels in the same way as the normalization factor $N_{\phi^k_{T_k}}$.
Here, the limit $p_i=0$ implements the leading order of the hard-region expansion.
We have computed this OPE coefficient up to order $\eps^4$ for arbitrary $k$ and $n$, given in the ancillary file, but we present the result for $n=2$ (the $k=1,2$ results for any $n$ are given in Appendix~\ref{ref-162}),
\begin{align}
    \frac1k\,\cOPE_{\phi^2_S \phi^k_{T_k} \phi^k_{T_k}} \stackrel{n=2}{=}{}&
    1-\frac{k}{5}\,\eps
    +\eps^2\bigg[\frac{k^2}{10}+\frac{k}{50}\big(-19+12\zeta_3\big)+\frac{1}{50}\big(7-12\zeta_3\big)\bigg]
\nn\\&\hspace{-10mm}
    +\eps^3\bigg[-\frac{8k^3}{125}+\frac{k^2}{125}\big(53-21\zeta_3-20\zeta_5\big)
    +\frac{k}{2500}\big(-2029+1512\zeta_3+450\zeta_4\big)
\nn\\&\hspace{-6mm}
    +\frac{1}{500}\big(195-162\zeta_3-90\zeta_4+80\zeta_5\big)\bigg]
\nn\\&\hspace{-10mm}
    +\eps^4\bigg[\frac{231k^4}{5000}+\frac{k^3}{5000}\big(-2193+652\zeta_3+680\zeta_5+560\zeta_7\big)
\nn\\&\hspace{-6mm}
    +\frac{k^2}{5000}\big(7262-4081\zeta_3-630\zeta_4-1860\zeta_5+344\zeta_3^2-1000\zeta_6+609\zeta_7\big)
\nn\\&\hspace{-6mm}
    +\frac{k}{50000}\big(-96933+75442\zeta_3+22680\zeta_4-1460\zeta_5-17856\zeta_3^2+4270\zeta_7\big)
\nn\\&\hspace{-6mm}
    +\frac{1}{25000}\big(21641-19244\zeta_3-6075\zeta_4-650\zeta_5+7208\zeta_3^2
    +5000\zeta_6-7980\zeta_7\big)\bigg]
\nn\\&\hspace{-10mm}
    +O(\eps^5)\,.
\end{align}
For $n=2$, this OPE coefficient can be compared with the semiclassical large-charge expansion of Ref.~\cite{Badel:2022fya}, which is organized in the double scaling limit $k\to\infty,\,\eps\to 0$ such that $\eps k$ is fixed.
In particular, Ref.~\cite{Badel:2022fya} determines the terms proportional to $k^m \eps^m$ and $k^{m-1}\eps^m$ to any order in $\eps$. We find agreement with these terms at all orders that we computed,\footnote{The $O(k\eps^2)$ term in \cite[Eq.\,5.19]{Badel:2022fya} depends on $\zeta_3^2$ while we believe this should be $\zeta_3$.} while our results also
provide lower powers of $k$ beyond the leading and first subleading terms captured by their semiclassical calculation.
The coefficients of these subleading powers of $k$
provide benchmarks for future calculations at higher orders in the large-charge expansion.

\section{Conclusions and outlook}\label{ref-142}

We have developed a systematic diagrammatic method to compute OPE coefficients in perturbative CFTs, which we applied to Wilson--Fisher fixed points in $d=4-\eps$ dimensions.
Our framework establishes that both types of CFT data---scaling dimensions and OPE coefficients---can efficiently be computed at multiloop order from single-scale (massless propagator-type) integrals using the method of regions.
Even for the Ising model, which is physically relevant in the description of various phase transitions~\cite{Pelissetto:2000ek}, and also widely used as a toy model for the development of new ideas and computational methods,
our results significantly advance the state of the art in the $\eps$-expansion (see Table~\ref{ref-004} for an overview), while our methods can be directly applied to more operators and other theories.

Our EFT matching-inspired approach in momentum space allows for various simplifying techniques.
For example, by appropriate choices of the kinematics,
we avoided computing the full definition of the
twist-two operators $\cJ_\ell$ that includes the Lorentz-trace subtraction and mixing with total derivatives.
We conveniently extracted the normalization of these operators by reproducing known results in the literature.
Similar simplifying kinematics were also employed to avoid contributions from
total derivatives in the primary operator $\cO_{\phi^4} \sim \phi^4 + \ldots$\,, in certain channels of the OPE.
Moreover, we used both off-shell and on-shell matching techniques to account for EOM operators.

Our framework enabled us to reach high loop orders: six loops for the OPE coefficients involving the operators $\phi$ and $\phi^2$.
The fact that both types of CFT data in the
$\eps$-expansion can be computed from propagator-type integrals implies relations between the coefficients of the even and odd zeta values at different loop orders~\cite{Baikov:2018wgs,Baikov:2019zmy}, which we confirm in all our scheme-independent results.
We emphasize that these relations provide additional insight into the transcendental structure of CFT data that is not readily apparent from other computational approaches, such as the analytic bootstrap.

Our perturbative approach also allows us to include operators with an arbitrary number of fields, $k$, obtaining closed-form OPE coefficients as a function of $k$.
For specific representations in the $O(n)$ model, the computed four-loop arbitrary-multiplicity OPE coefficients agree with available results computed with semiclassical methods~\cite{Badel:2022fya}, while no analogous results exist to compare with our computed $C_{\phi^i \phi^j \phi^k}$. It would be interesting to develop complementary methods to obtain these coefficients in the large-$\{i,j,k\}$ limit.

In addition, we performed calculations at a high number of spins:
up to spin 36 at three loops and spin 16 at four loops.
These high-spin data points allowed us to infer analytic expressions for the OPE coefficients involving twist-two operators, as well as their scaling dimensions, as a function of spin, where for the scaling dimensions we also used constraints at small and large spin. With this, we also determined the Regge intercept of the leading-twist trajectory to order $\eps^5$.
It would be useful to reproduce these general-spin results from a direct calculation~\cite{Derkachov:1997pf} or using the Lorentzian inversion formula~\cite{Caron-Huot:2017vep,Alday:2017zzv, Bertucci:2022ptt}.
This would help determine an analytic form for the rational terms at four loops, $r_\ell$ in Eq.~\eqref{ref-115}, and potentially lead to important lessons for the computation of analogous quantities involving twist-two operators in QCD.

Furthermore,
our Pad\'e-resummed results show good agreement with non-perturbative data for the three-dimensional Ising model
(cf.\ Fig.~\ref{ref-087} for OPE coefficients and Fig.~\ref{ref-124} for scaling dimensions),
and we established the framework for computing OPE coefficients in the general flavor theory
(cf.\ Sec.~\ref{ref-127}),
but we did not pursue this direction to the highest loop orders accessible with current tools.
In such theories, precision predictions from the $\eps$-expansion constitute important benchmarks or input for complementary methods, such as the numerical bootstrap, which we leave to future work.
We envision that this work and the ancillary record of our calculation using \texttt{HyperlogProcedures} will allow for a straightforward extraction of OPE coefficients in the $O(n)$ model and theories with more complicated global symmetries, enabling new predictions in three dimensions after resummation.

We hope that the theoretical data presented in this work, together with the systematic framework, will stimulate further progress across various areas of conformal field theory and beyond.

\section*{Acknowledgments}

We are grateful to Johan Henriksson and Stefanos Kousvos for encouragement, multiple discussions and comments on an early version. We also thank Franz Herzog, Erik Panzer, Oliver Schlotterer, Oliver Schnetz, and Philine van Vliet for helpful discussions.
We acknowledge the use of large language models: OpenAI's ChatGPT and Codex (up to GPT-6.2-Astra) and Anthropic's Claude Code (up to Opus 5.5)
for research tasks and improvement of the presentation of this manuscript.
JRN and CHS are supported by the Yushan Young Scholarship 112V1039 from the Ministry of Education (MOE) of Taiwan,  the National Science and Technology Council (NSTC) grants 113-2112-M-002-038-MY3 and 114-2923-M-002-011-MY5, and Grant 115L104044 (Max Planck–IAS–NTU Center) supported by National Taiwan University under the framework of the Higher Education SPROUT Project by the Ministry of
Education in Taiwan.
LC, MD and CHS are funded by the European Union under ERC Starting Grant AmpEFT 101165689. Views and opinions expressed are however those of the author(s) only and do not necessarily reflect those of the European Union or the European Research Council. Neither the European Union nor the granting authority can be held responsible for them.

\appendix

\section{Review: the method of regions and EFT matching}\label{ref-143}

In this appendix, we review the method of regions~\cite{Smirnov:1990rz,Beneke:1997zp,Smirnov:2002pj}, highlighting the introduction of spurious IR divergences and how they relate to the counterterms of the operators in the EFT expansion.
We will illustrate this method with a simple matching example (see also \cite{Manohar:2018aog} for a pedagogical introduction), which also serves to emphasize the almost one-to-one analogy with the calculation of OPE coefficients in Sec.~\ref{ref-036}.

\subsection{The method of regions for a single integral}\label{ref-144}

We illustrate the method of regions with a simple one-loop integral containing a heavy mass $M$ and a light mass $m$ (using the shorthand $\int_\ell = 16\pi^2\int \frac{\rd^d\ell}{(2\pi)^d}$),
\begin{equation}
    I =
    \mu_\text{MS}^{\eps} \int_\ell \frac{1}{(\ell^2+M^2)(\ell^2+m^2)^2}\,, \qquad m\ll M\,,
\end{equation}
which is both UV and IR finite in $d=4$ dimensions.
Nevertheless, we work in $d=4-\eps$ dimensions because the method of regions introduces divergences in intermediate steps by Taylor expanding the integrand.
The integral can be computed for general $M$ and $m$,
\begin{align}
I&=
\frac{1}{m^2-M^2}
+\frac{M^2}{(m^2-M^2)^2}
\log\frac{M^2}{m^2}
+O(\varepsilon)
\nn\\&\approx
-\frac{1}{M^2}\left(  \log\frac{m^2}{M^2} +1
+\frac{2\,m^2}{M^2}\left(\log\frac{m^2}{M^2}+\frac12 \right)+\ldots
\right)+O(\eps)
\,.
\label{ref-145}
\end{align}
In this one-loop example we display each region through $O(\eps^0)$.
When a lower-order integral multiplies a pole at higher orders, its positive powers of $\eps$ must be retained through the order that contributes to the finite part.
We will reproduce the leading-order terms in the expansion in $m^2/M^2$ using the method of regions.
The relevant regions are $\ell \sim M$ and $\ell \sim m$, which define the hard and soft regions, respectively.

In the hard region, $\ell \sim M \gg m$, the light propagator is expanded in the small parameter $m^2/\ell^2$, resulting in simpler integrals,
\begin{align}
    I_h &=
    \mu_\text{MS}^{\eps}\int_\ell \frac{1}{\ell^2+M^2}\left(\frac{1}{\ell^4}-\frac{2\,m^2}{\ell^6}+\ldots \right) \nn \\
    &=
    -\frac{1}{M^2}\left(
    \frac{2}{\eps_{\rm IR}} + \log \frac{\mu^2}{M^2}+1 \right)
    - \frac{2\,m^2}{M^4}\left(\frac{2}{\eps_{\rm IR}} + \log \frac{\mu^2}{M^2} + 1 \right)
    +\ldots\,,
    \label{ref-146}
\end{align}
where we have introduced the
modified minimal subtraction scale $\mu^2$ through
$\mu_\text{MS}^2 = \frac{e^{\gamma_E}}{4\pi}\mu^2$. (Since we work in momentum space here, this scheme choice is different from the one used in the main text, which is adapted to simplify position-space results.)
The hard-region expansion makes the integrand divergent for small $\ell$, generating an IR divergence in each term, even though such a divergence is absent in the full integral, $I$, in Eq.~\eqref{ref-145}.
To emphasize the infrared nature of this divergence, we have labeled $\eps=\eps_\text{IR}$, and we will similarly label $\eps=\eps_\text{UV}$ below, while we emphasize that these correspond to the same parameter, $\eps$.
The IR divergence is an artifact of the hard region expansion and it arises because the expansion is integrated in the range $\ell \sim m$ where the expansion in $m^2/\ell^2$ is not valid.

In the soft region, $\ell \sim m \ll M$, the heavy propagator is expanded, giving
\begin{align}
    I_s &=
    \frac{\mu_\text{MS}^{\eps}}{M^2}\int_\ell \frac{1}{(\ell^2+m^2)^2}\left( 1 - \frac{\ell^2}{M^2}+\ldots \right)\nn \\
    &=
    -\frac{1}{M^2}\left( \frac{-2}{\eps_{\rm UV}} + \log \frac{m^2}{\mu^2} \right)
    -\frac{2\,m^2}{M^4} \left( \frac{-2}{\eps_{\rm UV}} + \log \frac{m^2}{\mu^2}  -\frac12\right)
    + \ldots\,,
    \label{ref-147}
\end{align}
The soft expansion generates a UV pole. Since $\eps_{\rm UV}=\eps_{\rm IR}=\eps$, the poles in \eqref{ref-146} and \eqref{ref-147} cancel at each power of $m^2/M^2$. As an equality of asymptotic expansions we obtain
\begin{equation}
    I = I_h + I_s\,,
\end{equation}
and similarly the logarithms combine into
$\log\frac{m^2}{M^2}=\log\frac{m^2}{\mu^2} + \log\frac{\mu^2}{M^2}$\,.

It is an important property of this method that the
asymptotic expansion of the full integral is reproduced by adding the contributions from all regions. This may seem surprising, since each expanded integrand is integrated over the entire range of momenta, seemingly counting the same momentum region twice.
However, double counting is avoided because the overlap between the expansions is scaleless and vanishes in dimensional regularization.
This argument similarly extends to higher loop orders (and integrals with more scales), leading to mixed regions in which some loop momenta are hard and others soft.

This example illustrates two general features of the method of regions that we want to highlight.
First,
expanding all loop momenta in the hard region reduces multiscale integrals to integrals with fewer scales. In this case, and in all of our OPE calculations, the hard-region integrals only depend on a single physical scale, and are therefore typically much simpler to evaluate.
This contribution is analytic in the low-energy scales and
determines the Wilson coefficients of local operators in the EFT.
The remaining regions correspond to calculations within the EFT, reproducing matrix elements of these local operators.
This feature is also essential in our framework for computing OPE coefficients.

Second,
contributions from individual regions can contain spurious $1/\eps$ poles that are absent in the full integral.
For an IR-finite full-theory amplitude, UV renormalization leaves only the spurious poles introduced by Taylor expansions in the method of regions.
These cancel in the sum over hard, soft and mixed regions. At one loop the artificial IR pole in the hard contribution fixes the EFT counterterm that subtracts the soft UV pole. At higher orders the matching also involves subdivergence subtractions and products of lower-order Wilson coefficients with EFT counterterms, as the two-loop example below illustrates.
This mechanism is well-illustrated in Ref.~\cite[Fig.\,17]{Isidori:2023pyp}.
We used this property of the method of regions in the OPE context to efficiently compute five-loop scaling dimensions of twist-two operators in Sec.~\ref{ref-119}.

\subsection{EFT matching example}\label{ref-148}

We will illustrate the method of regions up to two loops through a simple matching calculation.
This example has been constructed to highlight the similarities with the calculation of OPE coefficients in Sec.~\ref{ref-036}.
We take the UV theory at the matching scale to be
\begin{align}
    \mathcal{L}_\text{UV} =
    \frac12 \partial_\mu \phi \partial^\mu \phi
    + \frac12 \partial_\mu \Phi \partial^\mu \Phi
    + \frac12 M^2 \Phi^2
    + \frac12 m^2 \phi^2
    + g^2\phi\Phi
    + \frac{16\pi^2}{4!} \lambda\,\phi^4 \,,
\end{align}
where all three- and four-point couplings other than $\lambda$ are tuned to vanish at the matching scale. We take $M^2\gg g^2,m^2$ and work at order $g^4$. The heavy exchange then plays the role of a local insertion in the soft theory, as in Sec.~\ref{ref-036}, while the light mass also allows tadpole contributions.
We will match the UV theory to the EFT given by
\begin{align}
    \mathcal{L}_\text{IR} =
    \frac12 \partial_\mu \phi \partial^\mu \phi
    +\frac12 m_\text{IR}^2 \phi^2
    + \frac{16\pi^2}{4!} \lambda_\text{IR}\,\phi^4 \,,
\end{align}
and determine the order-$g^4$ threshold $\Delta m^2\equiv m_{\rm IR}^2-m^2$ at leading power in $1/M$.  We use the notation
\begin{equation}
    \Delta m^2 = m^2_\text{LO} + m^2_\text{NLO} + m^2_\text{N$^2$LO}+\ldots \,.
\end{equation}
For the quartic vertex in $d=4-\eps$ the factor $\mu_{\rm MS}^{\eps}$ is understood in both Lagrangians.

For off-shell light fields the matching equation reads
\begin{align}\label{ref-149}
    \langle \phi^\R(p) \phi^\R(-p) \rangle_\text{UV} = \langle \phi^\R(p) \phi^\R(-p) \rangle_\text{IR}\,,
\end{align}
as an expansion in $g/M$, $m/M$ and $p_i/M$.
We extract $\Delta m^2$ from the order $g^4$ hard contribution to the inverse light propagator at $p=0$, keeping the leading term in $1/M$ (cf.\ Eq.~\eqref{ref-039}).
While there are in general also relevant matching corrections to the field $\phi$,
this is not the case at the low orders in $1/M$ that we consider.

\paragraph{Leading order.}

At leading order, order $g^4\lambda^0$, there is one diagram,
\begin{align}\label{ref-150}
	\EFTgraph{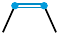} = \frac{g^4}{M^2}+\ldots
    = -m_\text{LO}^2 \left( \EFTgraph{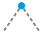}
     \right) + \ldots\,,
\end{align}
where the matching condition determines
\begin{equation} m_\text{LO}^2=-g^4/M^2
\end{equation}
at leading order.
In the diagrams, the blue vertex is the $g^2 \phi \Phi$ interaction, while $\lambda \phi^4$ interactions will be given black vertices, and the double blue lines have heavy mass $M$.
We denote this matching diagrammatically as
\begin{align}
 	\EFTgraph{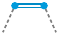} \  =  \ -m_\text{LO}^2 \left( \EFTgraph{vertex-1-mass}
     \right)
	,
\end{align}
to be used in subdiagrams at higher orders.
Here, dashed lines are soft propagators, while hard propagators will remain solid in diagrammatic matching equations.

\paragraph{Next-to-leading order.}
At order $g^4\lambda^1$, there is one diagram in the UV,
\begin{align}\label{ref-151}
	\EFTgraph{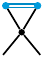} \ = -
    \frac{g^4\lambda}{2} \int_\ell \frac{1}{
    (\ell^2+m^2)^2 (\ell^2+M^2)}\,,
\end{align}
which is proportional to the integral we studied in detail in the previous section.
We split this integral into the soft and hard regions of $\ell$. The soft region is
\begin{align}\label{ref-152}
	\EFTgraph{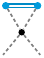} = -
    \frac{g^4\lambda}{2\,M^2} \int_\ell \frac{
		1}{(\ell^2+m^2)^2}+ \ldots
	\, = -m^2_\text{LO}
	\EFTgraph{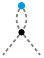} \, + \, \ldots\,,
\end{align}
with the leading-order mass as determined before. Here we observe the spurious UV divergence introduced in the soft region, requiring a counterterm
\begin{align}
	Z_{\phi^2}=1+\delta Z_{\phi^2}^{(1)}+O(\lambda^2)
    = 1 + \frac{\lambda}{\varepsilon} + O(\lambda^2)\,.
\end{align}
Starting at two loops, both mass and field renormalization contribute to the $\phi^2$ counterterm considered here.

The hard region integral is
\begin{align}
	\EFTgraph{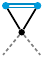} \ = \
	-
    \frac{g^4\lambda}{2} \int_\ell \frac{1}{\ell^4(\ell^2+M^2)}+O(m^2)\,,
	\label{ref-153}
\end{align}
which determines the matching condition at NLO,
\begin{align}
    \EFTgraph{graph-2-region-2} =
-\left(m^2_\text{NLO}+\delta Z^{(1)}_{\phi^2}\,m^2_\text{LO}\right)
    \left(
    \EFTgraph{vertex-1-mass}
    \right).
\end{align}

\paragraph{Next-to-next-to-leading order.}

At order $g^4 \lambda^2$, we display the regions of the following two diagrams,
\begin{align}
	\EFTgraph{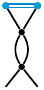}
    + \EFTgraph{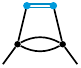}
    \longrightarrow
	\EFTgraph{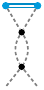}+
	\EFTgraph{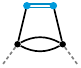}+
    2\,\EFTgraph{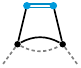}+
    \EFTgraph{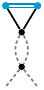}+
	\EFTgraph{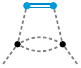}
    \,,
    \label{ref-154}
\end{align}
where we have omitted regions that result in scaleless integrals.
In addition to the diagrams in \eqref{ref-154}, there is an order $\lambda^2$ contribution from the
quartic counterterm in the one-loop diagram,
\begin{align}
	\EFTgraph{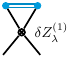} \longrightarrow
	\EFTgraph{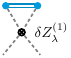} +
	\EFTgraph{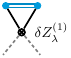}\,,
\end{align}
which subtracts the quartic subdivergences. For $m\ne0$ a light tadpole can also be inserted on either light arm of Eq.~\eqref{ref-151}. At leading power its contribution and the corresponding light-mass counterterm are reproduced in the EFT and are omitted from the diagrams.

We inspect different combinations of diagrams separately.
The fully soft regions directly match up between the UV and the IR,
\begin{align}
	 \EFTgraph{graph-4-region-1}
    + \EFTgraph{graph-3-region-1}
	+ \EFTgraph{graph-2-region-1-ct}
	=
	-m^2_\text{LO} \left(
    \EFTgraph{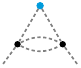}
   +\EFTgraph{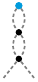}
    +
    \EFTgraph{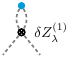} \right) ,
\end{align}
relying only on the leading-order matching and providing no information on the mass matching at order $\lambda^2$.
Similarly, the next-to-leading-order matching gives
\begin{align}
	\EFTgraph{graph-3-region-2} =
-\left(m^2_\text{NLO}+\delta Z^{(1)}_{\phi^2}\,m^2_\text{LO}\right)
    \EFTgraph{vertex-2-mass}\,,
\end{align}
while the diagram
\begin{align}
	\EFTgraph{graph-4-region-2} \ \, \propto \EFTgraph{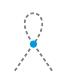}
\end{align}
involves the order $\lambda^2$ matching onto a $\phi^4$ operator.

Finally, the new correction to the mass is obtained by the fully hard diagrams,
\begin{align}
	\EFTgraph{graph-4-region-3}+
	\EFTgraph{graph-2-region-2-ct} =
-\left(m^2_\text{N$^2$LO}+\delta Z^{(1)}_{\phi^2}\,m^2_\text{NLO}+\delta Z^{(2)}_{\phi^2}\,m^2_\text{LO}\right)
     \EFTgraph{vertex-1-mass}\,.
\end{align}

In summary, up to order $\lambda^2$, we have illustrated that the mass correction can be obtained from
\begin{align}
	\EFTgraph{graph-1-region}
	+ \EFTgraph{graph-2-region-2} + &
	\EFTgraph{graph-4-region-3}+
	\EFTgraph{graph-2-region-2-ct}
		= -Z_{\phi^2}\,\Delta m^2
        \left( \EFTgraph{vertex-1-mass}
        \right)
		,
\end{align}
and the soft regions agree by lower-order matching.

\section{Computation of
	\texorpdfstring{\boldmath $\phi^{i} \phi^{j}\phi^{k}$}{phi\textasciicircum{}i phi\textasciicircum{}j phi\textasciicircum{}k}
	OPE coefficients up to order \texorpdfstring{\boldmath $\eps^2$}{eps\textasciicircum2}}
\label{ref-155}
In this appendix, we discuss the matrix-element computation of the
$\phi^i\phi^j\phi^k$ OPE coefficients given by \cref{ref-108} in the main text in more detail. In particular, we will work through two examples which illustrate some technical aspects of the methods used to obtain the general formula.
Firstly, we describe on-shell matching (example $C_{\phi^2\phi^2\phi^6}$ below) using 1SPR diagrams, which is a complementary method to off-shell matching in \cref{ref-076}. Next, we discuss the matrix-element approach for scalars with dimension eight or higher, for which there is more than one scalar primary operator ($C_{\phi^2\phi^2\phi^8}$ example).

\begin{figure}[h!]
\centering
       \begin{subfigure}[t]{0.29\textwidth}
        \centering
        \scalebox{\graphscaleEFT}{\includegraphics{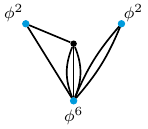}}
        \caption{}\label{ref-156}
    \end{subfigure}~
    \begin{subfigure}[t]{0.29\textwidth}
        \centering
        \scalebox{\graphscaleEFT}{\includegraphics{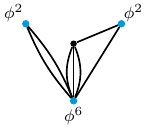}}
        \caption{}\label{ref-157}
    \end{subfigure}~
    \begin{subfigure}[t]{0.29\textwidth}
        \centering
        \scalebox{\graphscaleEFT}{\includegraphics{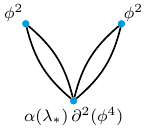}}
        \caption{}\label{ref-158}
    \end{subfigure}
    \caption{Three-point function diagrams for $\cO_{\phi^2}\cO_{\phi^2}\cO_{\phi^6}$ insertions at order $\lambda$. Here $\alpha(\lambda_*)$ denotes the relevant level-one mixing coefficient for $\cO_{\phi^6}$ defined in \cref{ref-099}.}\label{ref-159}
\end{figure}

\paragraph{\boldmath Example 1: $C_{\phi^2\phi^2\phi^6}$.}
For a simple case of on-shell matching with 1SPR diagrams at order $\eps^1$, consider the OPE coefficient $C_{\phi^2\phi^2\phi^6}$, where the primary operator $\cO_{\phi^6}$ is defined in \cref{ref-098}. The relevant three-point function diagrams are depicted in \cref{ref-159}. The OPE coefficient can be extracted from the hard region computation in either OPE channel:
$\cO_{\phi^2}\times\cO_{\phi^6}\to\cO_{\phi^2}$ (no 1SPR diagrams), or $\cO_{\phi^2}\times\cO_{\phi^2}\to\cO_{\phi^6}$ (with 1SPR diagrams); it is instructive to consider them both in turn.

Starting with the $\cO_{\phi^2}\times \cO_{\phi^6}\to\cO_{\phi^2}$ channel (no 1SPR diagrams), we straightforwardly apply the matching procedure of Sec.~\ref{ref-036}. We evaluate the hard-region contributions to the matrix element
\begin{align}
    \langle0| \cO_{\phi^2}(x) \,
    \cO_{\phi^6}(0)|p_1,p_2\rangle\,,
\end{align}
where the soft momenta $p_i$ are effectively set to zero ($p_1=p_2=0$) in the hard region, since we only need to keep $O(p_i^0)$ terms in order to match onto the $\phi^2$ operator on the right-hand side of \cref{ref-048}.
The relevant diagrams in the matrix-element approach can be obtained from the three-point function diagrams in \cref{ref-159}.
Firstly, \cref{ref-156} corresponds to
\begin{align}
    \vcenter{\hbox{\scalebox{\graphscaleEFT}{\includegraphics{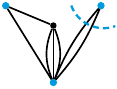}}}}
    &\qquad\longrightarrow\qquad
    \vcenter{\hbox{\scalebox{\graphscaleEFT}{\includegraphics{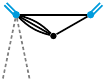}}}}\,,
\end{align}
where the dashed line represents soft legs, and the blue dots are insertions of $\phi^6$ and $\phi^2$, respectively. On the other hand, from \cref{ref-157} we will obtain a diagram with soft loops, so this diagram will not contribute to matching.
Finally, from the mixing contribution \cref{ref-158} we have
\begin{align}
    \alpha_6^{(2)}(\lambda_*)\vcenter{\hbox{\scalebox{\graphscaleEFT}{\includegraphics{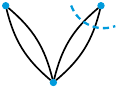}}}}
    &\qquad\longrightarrow\qquad \alpha_6^{(2)}(\lambda_*)\quad
    \vcenter{\hbox{\scalebox{\graphscaleEFT}{\includegraphics{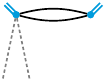}}}}\,,
\end{align}
where the blue dots represent insertions of $\partial^2(\phi^4)$ and $\phi^2$, with the mixing coefficient $\alpha_6^{(2)}(\lambda_*)$ given by \cref{ref-099}. Combining the two non-zero diagrams and including normalization factors, we obtain the normalized OPE coefficient at the Wilson--Fisher fixed point as
\begin{align}
\label{ref-160}
\cOPE_{\phi^2\phi^2\phi^6}=\frac{2\sqrt{5}}{9}\eps+O(\eps^2)\,.
\end{align}

Equivalently, we can extract the OPE coefficient from the channel $\cO_{\phi^2}\times \cO_{\phi^2}\to\cO_{\phi^6}$, which includes 1SPR diagrams. In this channel, we need to compute the hard-region contributions to
\begin{align}
    \langle 0|\cO_{\phi^2}(x) \,
    \cO_{\phi^2}(0)|p_1,\ldots,p_6\rangle\,,
\end{align}
where we impose total momentum conservation $\sum^6_{i=1}p_i=0$.
To find the OPE coefficient,
we match this to the tree-level amplitude generated by an insertion of $\cO_{\phi^6}$, as in \cref{ref-048}, which means that we work at $O(p^0)$ in soft momenta. The diagram in \cref{ref-156} now prescribes a disconnected diagram in which one of the connected components is 1SPR, with the following soft scaling
\begin{align}
    \vcenter{\hbox{\scalebox{\graphscaleEFT}{\includegraphics{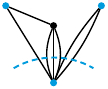}}}}
    \quad\!\longrightarrow\quad
    \vcenter{\hbox{\scalebox{\graphscaleEFT}{\includegraphics{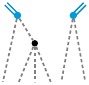}}}}
    \quad\sim\quad O\!\left(\frac{1}{p^2}\right)+O\!\left(\frac{(p\cdot x)}{p^2}\right)+O\!\left(\frac{(p\cdot x)^2}{p^2}\right)+\ldots\,,
\end{align}
and there is an analogous class of diagrams for \cref{ref-157}.
Since we are collecting $O(p_i^0)$ terms, we need to expand the above diagram to higher orders in soft momenta. After projecting onto scalar (trace) contributions, we will have terms of the form
\begin{align}
    \frac{(p_{1234}\cdot x)^2}{p_{123}^2}\to\frac{x^2}{d}\frac{p^2_{1234}}{p^2_{123}}\,,
\end{align}
where $p_{ij\cdots k}=p_i+p_j+\cdots+p_k$. Such contributions can \emph{pinch} a propagator to yield $O(p_i^0)$ contact terms.

In a generic $\phi^4$ scalar EFT, matching such contributions onto operators in a matrix element is not unique: insertions of both $\phi^2(\partial\phi)^2$ and $\phi^6$ would enter on the same footing at order $\lambda$ in tree-level diagrams.\footnote{As before, using momentum conservation automatically excludes contributions from total derivative operators.} Different choices in the matching procedure correspond to different operator bases in the EFT. However, in our case, the Wilson--Fisher CFT basis provides the unique choice of basis. In particular, there are no scalar primaries with two derivatives, so all of the pinch contributions are matched onto the $\phi^6$ contact term, which in turn contributes to the OPE coefficient. Indeed, after including normalization factors, we recover \cref{ref-160} at the Wilson--Fisher fixed point, as expected.

\paragraph{\boldmath Example 2: $C_{\phi^2\phi^2\phi^8}$.} Starting at dimension eight, the Wilson--Fisher CFT, has more than one scalar primary.
The three-point function approach takes full advantage of the orthogonal property of primary operators in \cref{ref-067} to project directly onto the OPE coefficient of interest. In contrast,
while working with matrix elements, one inserts a state with $n$ spectator fields which in general has a non-trivial overlap with all primary operators of relevant dimension. Thus extracting the desired OPE coefficient will require additional data about other scalar primary operators in Wilson--Fisher theory, which we illustrate with the $C_{\phi^2\phi^2\phi^8}$ example at order $\eps^2$.

In the $\cO_{\phi^2}\times\cO_{\phi^2}\to\cO_{\phi^8}$ channel, the left-hand side of the matching equation \cref{ref-048} is at order $\lambda^2$, which we can compute using either on-shell or off-shell kinematics. We will match this contribution onto a basis of scalar primary operators with dimension eight on the right-hand side of \cref{ref-048}. In free theory, in addition to $\phi^8$, we have a primary with four fields and four derivatives, which we will schematically denote by $\phi^4\partial^4$ (representing a particular linear combination of four-derivative operators). Meanwhile, we find the interacting primary operators by diagonalizing the mixing matrix, as explained in \cref{ref-069}. This procedure yields the interacting $\cO_{\phi^8}$ operator as given in \cref{ref-098}. For the interacting $\cO_{\phi^4\partial^4}$, focusing on the mixing with the $\cO^R_{\phi^8}$ operator, we find
\begin{align}
\label{ref-161}
    \cO_{\phi^4\partial^4}\supset a_8 \lambda_*^2 \phi^8+O(\lambda_*^3),
\end{align}
where $a_8$ is a numerical coefficient. We see that this mixing enters at order $\lambda_*^2$; to lighten the notation, we simply use $\phi^8$ for the operator since we will only work to order $\eps^2$.

Thus on the right-hand side of the matching equation \cref{ref-048} we now have, focusing  only on scalar dimension eight operators, schematically
\begin{align}
    \sum_k \tilde C_{\phi^2\phi^2}{}^{\cO_k}\langle 0 |\cO_k|p_1,\ldots,p_8\rangle
    \to&\,\tilde C_{\phi^2\phi^2}{}^{\phi^4\partial^4}\langle 0 |\cO_{\phi^4\partial^4}|p_1,\ldots,p_8\rangle
    +\tilde C_{\phi^2\phi^2}{}^{\phi^8}\langle 0 |\cO_{\phi^8}|p_1,\ldots,p_8\rangle
    \nn\\
    \to&\,\tilde C_{\phi^2\phi^2}{}^{\phi^4\partial^4}\Big( \ldots+a_8 \lambda_*^2\langle 0 |\phi^8|p_1,\ldots,p_8\rangle\nn+\ldots\Big)
     \nn\\&
    +\tilde C_{\phi^2\phi^2}{}^{\phi^8}\Big(\langle 0 |\phi^8|p_1,\ldots,p_8\rangle+\ldots\Big)+O(\lambda_*^3)\,,
\end{align}
where in the second line we only kept the $\phi^8$ contact terms. This illustrates the point of our discussion: to extract the OPE coefficient $\tilde C_{\phi^2\phi^2}{}^{\phi^8}$ at order $\lambda_*^2$ correctly, we need to take into account the contribution $a_8 \lambda_*^2$ multiplying the free-theory OPE coefficient $\tilde C_{\phi^2\phi^2}{}^{\phi^4\partial^4}$, which is readily computable. Combining everything together, and including normalization factors, at the Wilson--Fisher fixed point we obtain $C_{\phi^2\phi^2\phi^8}$. As a cross-check, we verify that we obtain the same OPE coefficient in the $\cO_{\phi^2} \times \cO_{\phi^8}\to \cO_{\phi^2}$ channel.

As we just reviewed, to obtain OPE coefficients $C_{\phi^i\phi^j\phi^k}$ at order $\lambda$ in on-shell matching using the matrix-element approach, one needs to consider hard-region diagrams with a single interaction insertion, include the 1SPR diagrams and account for level-one mixing contributions. Proceeding to order $\lambda^2$, we will simply have diagrams with two interaction insertions, 1SPR diagrams (at most two soft propagators), level-one mixing contributions with a single interaction insertion (including 1SPR diagrams with one soft propagator), and finally level-two mixing contributions. We work with general $\lambda$ and verify that $\eps$ poles cancel (see the discussion in \cref{ref-076}) in each OPE channel before going to the Wilson--Fisher fixed point. After including normalization factors, we obtain the properly normalized OPE coefficients $C_{\phi^i\phi^j\phi^k}$ and check consistency between different OPE channels, when applicable.

\section{Results at higher orders}
\label{ref-162}
In this appendix, we collect explicit results of some OPE coefficients at higher orders.

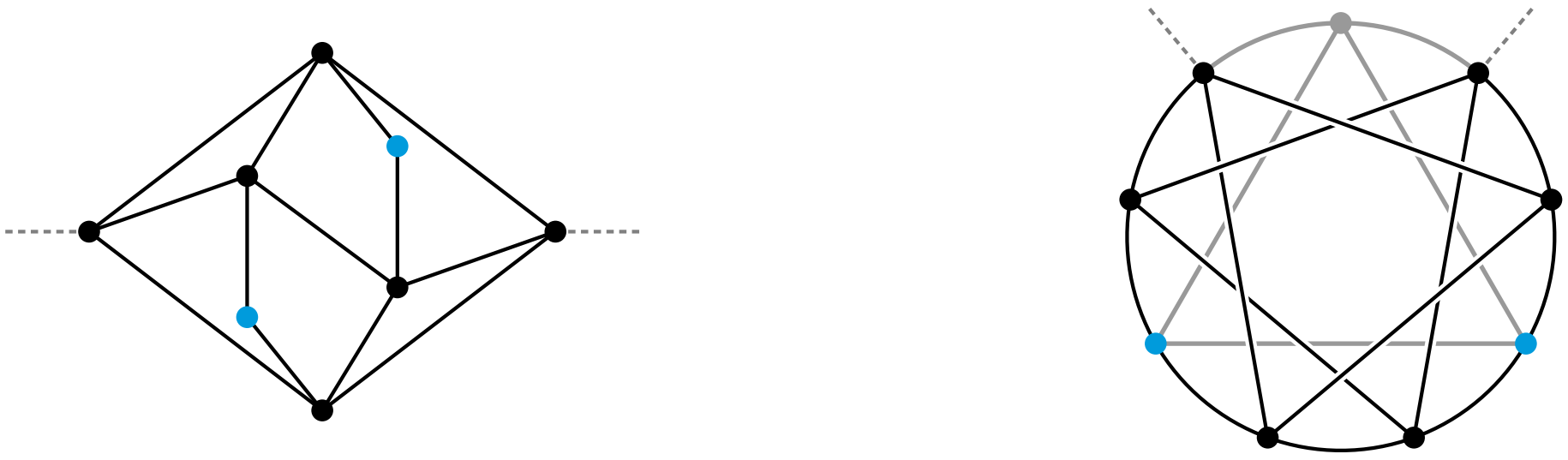
\begin{figure}[t]
    \centering

    \begin{subfigure}[t]{0.48\linewidth}
      \centering
      \begin{minipage}[c][3.8cm][c]{\linewidth}
        \centering
        \begin{tikzpicture}[
          propagator/.style={line width=0.8pt,line cap=round},
          quartic/.style={circle,fill=black,inner sep=1.7pt},
          operator/.style={circle,fill=insertionblue,inner sep=1.7pt}
        ]
          \coordinate (v8) at (-1.80, 0);
          \coordinate (v5) at (0, 1.38);
          \coordinate (v9) at ( 1.80, 0);
          \coordinate (v7) at (0,-1.38);
          \coordinate (v6) at (-.58, .43);
          \coordinate (v4) at ( .58,-.43);
          \coordinate (o0) at ( .58, .66);
          \coordinate (o1) at (-.58,-.66);

          \draw[propagator]
            (v8)--(v5)--(v9)--(v7)--cycle
            (v5)--(v6)--(v8)
            (v7)--(v4)--(v9)
            (v4)--(v6);

          \draw[propagator]
            (o0)--(v4) (o0)--(v5)
            (o1)--(v6) (o1)--(v7);

          \draw[propagator,draw=black!50,
            line cap=butt,
                dash pattern=on 1.6pt off 1.2pt]
            (v8)--(-2.45,0)
            (v9)--(2.45,0);

          \foreach \v in {v4,v5,v6,v7,v8,v9}
            \node[quartic] at (\v) {};
          \foreach \v in {o0,o1}
            \node[operator] at (\v) {};
        \end{tikzpicture}
      \end{minipage}
      \caption{Six-loop diagram.}
      \label{ref-164}
    \end{subfigure}
    \hfill
    \begin{subfigure}[t]{0.48\linewidth}
      \centering
      \begin{minipage}[c][3.8cm][c]{\linewidth}
        \centering
        \begin{tikzpicture}[
          rotate=-120,
          original/.style={draw=black,line width=0.8pt,line cap=round},
          added/.style={draw=black!40,line width=1pt,line cap=round},
          overblack/.style={original,
            preaction={draw=white,line width=2.4pt,line cap=round}},
          quartic/.style={circle,fill=black,inner sep=1.7pt},
          operator/.style={circle,fill=insertionblue,inner sep=1.7pt},
          completion/.style={circle,fill=black!40,inner sep=1.7pt}
        ]
          \foreach \i in {0,...,8}
            \coordinate (n\i) at ({90-40*\i}:1.65cm);

          \draw[original]
            (n0) arc[start angle=90,end angle=50,radius=1.65cm]
            (n1) arc[start angle=50,end angle=10,radius=1.65cm]
            (n2) arc[start angle=10,end angle=-30,radius=1.65cm]
            (n3) arc[start angle=-30,end angle=-70,radius=1.65cm]
            (n4) arc[start angle=-70,end angle=-110,radius=1.65cm]
            (n7) arc[start angle=-190,end angle=-230,radius=1.65cm]
            (n8) arc[start angle=-230,end angle=-270,radius=1.65cm];

          \draw[added]
            (n5) arc[start angle=-110,end angle=-150,radius=1.65cm]
            (n6) arc[start angle=-150,end angle=-190,radius=1.65cm];

          \draw[added]
            (n0)--(n3) (n0)--(n6) (n3)--(n6);

\foreach \i in {5,7}{
  \draw[draw=black!50,line width=0.8pt,
        line cap=butt,dash pattern=on 1.6pt off 1.2pt]
    (n\i) -- ({90-40*\i}:2.30cm);
}

          \foreach \a/\b in {1/4,1/7,2/5,2/8,4/7,5/8}
            \draw[overblack] (n\a)--(n\b);

          \foreach \i in {1,2,4,5,7,8}
            \node[quartic] at (n\i) {};
          \foreach \i in {0,3}
            \node[operator] at (n\i) {};
          \node[completion] at (n6) {};
        \end{tikzpicture}
      \end{minipage}
      \caption{The gray lines and extra vertex complete this graph to the circulant graph $C_{1,3}^{9}$.}
      \label{ref-165}
    \end{subfigure}
    \caption{The six-loop diagram (a) contributing to the
    $\phi^2\times\phi^2\to\phi^2$ OPE that gives rise to the period $P_{7,11}$. In (b), black lines and dots are the original internal
    propagators and vertices, respectively. The solid gray lines and dots are the additional pieces coming from the graph completion; see \cite{Schnetz:2016fhy} for the definition. The completed graph is the circulant graph $C_{1,3}^9$, whose period is $P_{7,11}$; see \cite[Fig.~2]{Panzer:2016snt}.}
    \label{ref-166}
  \end{figure}

\paragraph{Ising model.}
The higher orders of Eq.~\eqref{ref-085} are
\begin{align}
\cOPE^2_{\phi^2\phi^2\phi^2} ={}& \continuedotsbelow{ref-085}
+\frac{\eps^5}{744017400}\Bigl(
  426707575-2002518000\zeta_3-19419750\pi^4+5287558500\zeta_5
\nonumber\\
&\hspace{0.6cm}
  -667472400\zeta_3^2-6868800\pi^6+16271936100\zeta_7-33067440\pi^4\zeta_3
\nonumber\\
&\hspace{0.6cm}
  -3306744000\zeta_3\zeta_5+7037766\pi^8-9920232000\zeta_{5,3}-76765449600\zeta_9
\nonumber\\
&\hspace{0.6cm}
  -3527193600\zeta_3^3\Bigr)
\nonumber\displaybreak[0]\\[1mm]
&+\frac{\eps^6}{10312081164000}\Bigl(
  -3448781326375-1895455485000\zeta_3-231290829000\pi^4
\nonumber\\
&\hspace{0.6cm}
  +87094519281000\zeta_5-34141643613000\zeta_3^2+90455211000\pi^6
\nonumber\\
&\hspace{0.6cm}
  -267808213480500\zeta_7-154186124400\pi^4\zeta_3+127611415008000\zeta_3\zeta_5
\nonumber\\
&\hspace{0.6cm}
  +67635437562\pi^8-53317278907200\zeta_{5,3}-745635295944000\zeta_9
\nonumber\\
&\hspace{0.6cm}
  -99414686448000\zeta_3^3+5347005048000\pi^4\zeta_5-60623640000\pi^6\zeta_3
\nonumber\\
&\hspace{0.6cm}
  -306858678588000\zeta_3\zeta_7-898830336096000\zeta_5^2-1222172582400\pi^4\zeta_3^2
\nonumber\\
&\hspace{0.6cm}
  -28363348800\pi^{10}+30772559664000\zeta_{7,3}+40962107821635000\zeta_{11}
\nonumber\\
&\hspace{0.6cm}
  +616178676960000\zeta_3^2\zeta_5-3671610132960000\pi^2\zeta_9-16318267257600\pi^4\zeta_7
\nonumber\\
&\hspace{0.6cm}
  +1295100576000\pi^6\zeta_5-61259514624\pi^8\zeta_3+239545826150400\zeta_3\zeta_{5,3}
\nonumber\\
&\hspace{0.6cm}
  -489548017728000\zeta_{5,3,3}+226328256000P_{7,11}\Bigr)+O(\eps^7)\,,
\label{ref-163}
\end{align}
where the MZVs are defined in Eq.~\eqref{ref-084}. Here at order $\eps^6$, the constant $P_{7,11}$ appears. It is a $\phi^4$ period at seven loops~\cite{Schnetz:2008mp,Panzer:2016snt}, and the only period up to seven loops that is conjectured not to be an MZV. Instead, it is a linear combination of multiple polylogarithms at weight eleven evaluated at a sixth root of unity~\cite{Panzer:2015ida}, with the numerical value $P_{7,11} = 200.35756642927544697\ldots$. In our calculation of the OPE coefficient $C_{\phi^2\phi^2\phi^2}$, it arises from the six-loop diagram in Fig.~\ref{ref-166}.

The term proportional to $\zeta_2 \zeta_9$ at order $\eps^6$ may seem surprising since $\zeta_2$ cancels in all other cases. However, its coefficient is not independent: it is exactly $45$ times that of $\zeta_{5,3,3}$ so that the two terms appear only in the combination $\zeta_{5,3,3}+45 \zeta_2 \zeta_9$. This is precisely the $\zeta_2$ dependence of the hatted MZV~\cite{Baikov:2019zmy,Volchanskiy:2026kep}
\begin{equation}
\label{ref-167}
 \hat{\zeta}_{5,3,3} = \zeta_{5,3,3} + 45\,\zeta_2\zeta_9 + 3\,\zeta_4\zeta_7 - \tfrac52\,\zeta_5\zeta_6 +O(\eps)\,.
\end{equation}
Likewise, the coefficients $\zeta_4\zeta_7$ and $\zeta_5\zeta_6$ in \eqref{ref-163} appear with exactly the relative weights of this combination.
Written in terms of hatted MZVs, the OPE coefficient contains no independent even zeta values, which is consistent with the result in \cite{Baikov:2019zmy} that $\zeta_2$ and all other even zeta values up to weight eleven are absent for a proper choice of the basis of transcendental generators. The hatted MZVs were introduced in the context of massless propagator-type integrals, but the $\eps$-independent part of \eqref{ref-167} also has an interpretation in terms of the $f$-alphabet decomposition of MZVs~\cite{Brown:2011ik,Brown:2015fyf}. With the canonical choice of $f$-alphabet map of Refs.~\cite{Dorigoni:2024oft,Dorigoni:2024iyt}, \cref{ref-167} at $\eps=0$ is the combination whose image contains no $f_2$ (i.e.\ no $\zeta_2$) up to a term proportional to $f_{11}$.\footnote{We thank Oliver Schlotterer for pointing this out to us.}

\paragraph{Critical $O(n)$ model.}
The full expressions for the OPE coefficients obtained in the $O(n)$ model are
\begingroup
\begin{align}
\cOPE_{\phi\phi\phi^2_S}^2&={}\frac{2}{n}\bigg[1
+(n+2)\bigg(
-\frac{\eps}{n+8}-\frac{3(3n+14)}{(n+8)^3}\,\eps^2
\nn\displaybreak[0]\\&
+\frac{\eps^3}{4(n+8)^5}\Big(19n^3-46n^2-1216n-4256
+(n+8)(n^3+14n^2+344n+1504)\,\zeta_3\Big)
\nn\displaybreak[0]\\&
+\frac{\eps^4}{480(n+8)^7}\Big(-30(19n^5-1140n^4
-13704n^3-83176n^2-170688n+73344)
\nn\\&\hspace{30mm}
-120(n+8)(n^5+4n^4+632n^3+2256n^2-14160n-47296)\,\zeta_3
\nn\\&\hspace{30mm}
+(n+8)^3(n^3+14n^2+344n+1504)\,\pi^4
\nn\\&\hspace{30mm}
-1200(n+8)^2(47n^2+1066n+3504)\,\zeta_5\Big)\bigg)\bigg]+O(\eps^5)\,,
\end{align}
\begin{align}
\cOPE_{\phi\phi\phi^2_T}^2&={}2\bigg[1-\frac{2\,\eps}{n+8}-\frac{6(3n+14)}{(n+8)^3}\,\eps^2
+\frac{\eps^3}{2(n+8)^5}\Big(n^4+27n^3-110n^2-1728n-4256 \nn\\
&+2(n+8)(7n^2+204n+752)\,\zeta_3\Big)
+\frac{\eps^4}{120(n+8)^7}\Big(15(4n^6+209n^5+4028n^4 \nn\\
&+21704n^3+41704n^2+2752n-73344)-60(n-4)(n+8)(n^4+40n^3+1100n^2 \nn\\
&+6880n+11824)\,\zeta_3+(n+8)^3(7n^2+204n+752)\,\pi^4 \nn\\
&-600(n+8)^2(47n^2+1066n+3504)\,\zeta_5\Big)\bigg]+O(\eps^5)\,,
\end{align}

\begin{align}
\cOPE_{\phi^2_S\phi^2_S\phi^2_S}^2&={}
\frac{8}{n}\bigg[1
+(n+2)\bigg(
-\frac{3\,\eps}{n+8}
+\frac{\eps^2}{(n+8)^3}\Big(3(n^2+n-26)+18(n+8)\,\zeta_3\Big) \nn\\*
&+\frac{\eps^3}{20(n+8)^5}\Big(-5(4n^4-193n^3-2502n^2-8608n-2336) \nn\\
&+5(n+8)(n^3-234n^2-696n+3008)\,\zeta_3+3(n+8)^3\pi^4-800(n+8)^3\zeta_5\Big) \nn\\
&+\frac{\eps^4}{30240(n+8)^7}\Big(-5670(315n^5+2268n^4-17288n^3-255528n^2 \nn\\
&-890688n-750976)-22680(n+8)(n^5-74n^4+1196n^3+17544n^2 \nn\\
&+54000n+19808)\,\zeta_3+63(n+8)^3(n^3-234n^2-696n+3008)\,\pi^4 \nn\\
&+15120(n+8)^2(418n^3+4797n^2+3306n-36304)\,\zeta_5 \nn\\
&-30240(n+8)^2(8n^3-69n^2+654n+5968)\,\zeta_3^2-1600(n+8)^5\pi^6 \nn\\
&+10001880(n+8)^3(5n+22)\,\zeta_7\Big)\bigg)\bigg]+O(\eps^5)\,,
\end{align}

\begin{align}
\cOPE_{\phi^2_S\phi^2_T\phi^2_T}^2&={}\frac{8}{n}\bigg[1-\frac{n+6}{n+8}\,\eps
+\frac{\eps^2}{(n+8)^3}\Big(-(5n^2+52n+156)+6(n+6)(n+8)\,\zeta_3\Big) \nn\displaybreak[0]\\
&+\frac{\eps^3}{20(n+8)^5}\Big(5(23n^4+372n^3+2476n^2+6560n+4672) \nn\\
&\qquad +5(n+8)(n^4-32n^3-92n^2+2000n+6016)\,\zeta_3
\nn\\
&\qquad+(n+6)(n+8)^3\pi^4 
-3200(n+4)(n+8)^2\zeta_5\Big)
\nn\displaybreak[0]\\&
+\frac{\eps^4}{30240(n+8)^7}\Big(-1890(19n^6-1010n^5-29312n^4 \nn\\
&-320536n^3-1692976n^2-4380928n-4505856)-7560(n+2)(n+8)(n^5 \nn\\
&-12n^4+1092n^3+14072n^2+49776n+59424)\,\zeta_3+63(n+8)^3(n^4-32n^3 \nn\\
&-92n^2+2000n+6016)\,\pi^4+15120(n+8)^2(6n^4+645n^3+556n^2 \nn\\
&-25916n-72608)\,\zeta_5+30240(n+8)^2(13n^3-460n^2-5356n-11936)\,\zeta_3^2 \nn\\
&-6400(n+4)(n+8)^4\pi^6+6667920(n+8)^3(n^2+21n+66)\,\zeta_7\Big)
\bigg]+O(\eps^5)\,,
\end{align}

\begin{align}
\cOPE_{\phi^2_T\phi^2_T\phi^2_T}^2&={}8\bigg[1-\frac{6\,\eps}{n+8}
+\frac{\eps^2}{(n+8)^3}\Big(-6(7n+26)+36(n+8)\,\zeta_3\Big) \nn\displaybreak[0]\\
&+\frac{\eps^3}{10(n+8)^5}\Big(5(3n^4+81n^3+86n^2+32n+2336) \nn\\
&-10(n+8)(9n^2-548n-1504)\,\zeta_3+3(n+8)^3\pi^4-400(n+8)^2(n+16)\,\zeta_5\Big) \nn\\
&+\frac{\eps^4}{7560(n+8)^7}\Big(2835(4n^6+193n^5+3468n^4+22024n^3+116456n^2 \nn\\
&+462144n+750976)-11340(n+8)(n^5+40n^4+1212n^3+4600n^2 \nn\\
&+7792n+19808)\,\zeta_3-63(n+8)^3(9n^2-548n-1504)\,\pi^4 \nn\\
&+3780(n+8)^2(181n^3+1424n^2-24028n-72608)\,\zeta_5 \nn\\
&-30240(n+8)^2(2n^3+46n^2+1099n+2984)\,\zeta_3^2-400(n+8)^4(n+16)\,\pi^6 \nn\\
&+2500470(n+8)^3(5n+44)\,\zeta_7\Big)\bigg]+O(\eps^5)\,.
\end{align}
\endgroup

\bibliographystyle{JHEP}
\bibliography{references}

\providecommand{\href}[2]{#2}\begingroup\raggedright\begin{thebibliography}{100}

\bibitem{Appelquist:1974tg}
T.~Appelquist and J.~Carazzone, \emph{{Infrared Singularities and Massive Fields}}, \href{https://doi.org/10.1103/PhysRevD.11.2856}{\emph{Phys. Rev. D} {\bfseries 11} (1975) 2856}.

\bibitem{Wilson:1969zs}
K.G.~Wilson, \emph{{Nonlagrangian models of current algebra}}, \href{https://doi.org/10.1103/PhysRev.179.1499}{\emph{Phys. Rev.} {\bfseries 179} (1969) 1499}.

\bibitem{Zimmermann:1972tv}
W.~Zimmermann, \emph{{Normal products and the short distance expansion in the perturbation theory of renormalizable interactions}}, \href{https://doi.org/10.1016/0003-4916(73)90430-2}{\emph{Annals Phys.} {\bfseries 77} (1973) 570}.

\bibitem{Wilson:1972ee}
K.G.~Wilson and W.~Zimmermann, \emph{{Operator product expansions and composite field operators in the general framework of quantum field theory}}, \href{https://doi.org/10.1007/BF01878448}{\emph{Commun. Math. Phys.} {\bfseries 24} (1972) 87}.

\bibitem{Smirnov:1990rz}
V.A.~Smirnov, \emph{{Asymptotic expansions in limits of large momenta and masses}}, \href{https://doi.org/10.1007/BF02102092}{\emph{Commun. Math. Phys.} {\bfseries 134} (1990) 109}.

\bibitem{Beneke:1997zp}
M.~Beneke and V.A.~Smirnov, \emph{Asymptotic expansion of feynman integrals near threshold}, \href{https://doi.org/10.1016/S0550-3213(98)00138-2}{\emph{Nucl. Phys. B} {\bfseries 522} (1998) 321} [\href{https://arxiv.org/abs/hep-ph/9711391}{{\ttfamily hep-ph/9711391}}].

\bibitem{Smirnov:2002pj}
V.A.~Smirnov, \emph{{Applied asymptotic expansions in momenta and masses}}, {\emph{Springer Tracts Mod. Phys.} {\bfseries 177} (2002) 1}.

\bibitem{Collins:1989gx}
J.C.~Collins, D.E.~Soper and G.F.~Sterman, \emph{{Factorization of Hard Processes in QCD}}, \href{https://doi.org/10.1142/9789814503266_0001}{\emph{Adv. Ser. Direct. High Energy Phys.} {\bfseries 5} (1989) 1} [\href{https://arxiv.org/abs/hep-ph/0409313}{{\ttfamily hep-ph/0409313}}].

\bibitem{Gribov:1972ri}
V.N.~Gribov and L.N.~Lipatov, \emph{{Deep inelastic e p scattering in perturbation theory}}, {\emph{Sov. J. Nucl. Phys.} {\bfseries 15} (1972) 438}.

\bibitem{Altarelli:1977zs}
G.~Altarelli and G.~Parisi, \emph{{Asymptotic Freedom in Parton Language}}, \href{https://doi.org/10.1016/0550-3213(77)90384-4}{\emph{Nucl. Phys. B} {\bfseries 126} (1977) 298}.

\bibitem{Dokshitzer:1977sg}
Y.L.~Dokshitzer, \emph{{Calculation of the Structure Functions for Deep Inelastic Scattering and e+ e- Annihilation by Perturbation Theory in Quantum Chromodynamics}}, {\emph{Sov. Phys. JETP} {\bfseries 46} (1977) 641}.

\bibitem{Vermaseren:2005qc}
J.A.M.~Vermaseren, A.~Vogt and S.~Moch, \emph{{The Third-order QCD corrections to deep-inelastic scattering by photon exchange}}, \href{https://doi.org/10.1016/j.nuclphysb.2005.06.020}{\emph{Nucl. Phys. B} {\bfseries 724} (2005) 3} [\href{https://arxiv.org/abs/hep-ph/0504242}{{\ttfamily hep-ph/0504242}}].

\bibitem{Moch:2004pa}
S.~Moch, J.A.M.~Vermaseren and A.~Vogt, \emph{{The three-loop splitting functions in QCD: The non-singlet case}}, \href{https://doi.org/10.1016/j.nuclphysb.2004.03.030}{\emph{Nucl. Phys. B} {\bfseries 688} (2004) 101} [\href{https://arxiv.org/abs/hep-ph/0403192}{{\ttfamily hep-ph/0403192}}].

\bibitem{Vogt:2004mw}
A.~Vogt, S.~Moch and J.A.M.~Vermaseren, \emph{{The three-loop splitting functions in QCD: The singlet case}}, \href{https://doi.org/10.1016/j.nuclphysb.2004.04.024}{\emph{Nucl. Phys. B} {\bfseries 691} (2004) 129} [\href{https://arxiv.org/abs/hep-ph/0404111}{{\ttfamily hep-ph/0404111}}].

\bibitem{Moch:2022frw}
S.-O.~Moch, B.~Ruijl, T.~Ueda, J.A.M.~Vermaseren and A.~Vogt, \emph{{DIS coefficient functions at four loops in QCD and beyond}}, \href{https://doi.org/10.22323/1.416.0047}{\emph{PoS} {\bfseries LL2022} (2022) 047} [\href{https://arxiv.org/abs/2208.11067}{{\ttfamily 2208.11067}}].

\bibitem{Basdew-Sharma:2022vya}
A.~Basdew-Sharma, A.~Pelloni, F.~Herzog and A.~Vogt, \emph{{Four-loop large-n$_{f}$ contributions to the non-singlet structure functions F$_{2}$ and F$_{L}$}}, \href{https://doi.org/10.1007/JHEP03(2023)183}{\emph{JHEP} {\bfseries 03} (2023) 183} [\href{https://arxiv.org/abs/2211.16485}{{\ttfamily 2211.16485}}].

\bibitem{Gehrmann:2026qbl}
T.~Gehrmann, A.~von Manteuffel, V.~Sotnikov and T.-Z.~Yang, \emph{{The four-loop non-singlet splitting functions in QCD}},  \href{https://arxiv.org/abs/2604.09534}{{\ttfamily 2604.09534}}.

\bibitem{Gehrmann:2026dai}
T.~Gehrmann, A.~von Manteuffel, V.~Sotnikov and T.-Z.~Yang, \emph{{The four-loop quark-to-quark splitting function in QCD}},  \href{https://arxiv.org/abs/2609.37563}{{\ttfamily 2609.37563}}.

\bibitem{Falcioni:2025hfz}
G.~Falcioni, F.~Herzog, S.~Moch, A.~Pelloni and A.~Vogt, \emph{{Additional results on the four-loop flavour-singlet splitting functions in QCD}}, \href{https://doi.org/10.1016/j.physletb.2026.140278}{\emph{Phys. Lett. B} {\bfseries 875} (2026) 140278} [\href{https://arxiv.org/abs/2512.10783}{{\ttfamily 2512.10783}}].

\bibitem{Pappadopulo:2012jk}
D.~Pappadopulo, S.~Rychkov, J.~Espin and R.~Rattazzi, \emph{{OPE Convergence in Conformal Field Theory}}, \href{https://doi.org/10.1103/PhysRevD.86.105043}{\emph{Phys. Rev. D} {\bfseries 86} (2012) 105043} [\href{https://arxiv.org/abs/1208.6449}{{\ttfamily 1208.6449}}].

\bibitem{Hogervorst:2014rta}
M.~Hogervorst, S.~Rychkov and B.C.~van Rees, \emph{{Truncated conformal space approach in d dimensions: A cheap alternative to lattice field theory?}}, \href{https://doi.org/10.1103/PhysRevD.91.025005}{\emph{Phys. Rev. D} {\bfseries 91} (2015) 025005} [\href{https://arxiv.org/abs/1409.1581}{{\ttfamily 1409.1581}}].

\bibitem{Hogervorst:2015akt}
M.~Hogervorst, S.~Rychkov and B.C.~van Rees, \emph{{Unitarity violation at the Wilson-Fisher fixed point in $4-\epsilon$ dimensions}}, \href{https://doi.org/10.1103/PhysRevD.93.125025}{\emph{Phys. Rev. D} {\bfseries 93} (2016) 125025} [\href{https://arxiv.org/abs/1512.00013}{{\ttfamily 1512.00013}}].

\bibitem{Rattazzi:2008pe}
R.~Rattazzi, V.S.~Rychkov, E.~Tonni and A.~Vichi, \emph{{Bounding scalar operator dimensions in 4D CFT}}, \href{https://doi.org/10.1088/1126-6708/2008/12/031}{\emph{JHEP} {\bfseries 12} (2008) 031} [\href{https://arxiv.org/abs/0807.0004}{{\ttfamily 0807.0004}}].

\bibitem{Poland:2018epd}
D.~Poland, S.~Rychkov and A.~Vichi, \emph{{The Conformal Bootstrap: Theory, Numerical Techniques, and Applications}}, \href{https://doi.org/10.1103/RevModPhys.91.015002}{\emph{Rev. Mod. Phys.} {\bfseries 91} (2019) 015002} [\href{https://arxiv.org/abs/1805.04405}{{\ttfamily 1805.04405}}].

\bibitem{Rychkov:2023wsd}
S.~Rychkov and N.~Su, \emph{{New developments in the numerical conformal bootstrap}}, \href{https://doi.org/10.1103/RevModPhys.96.045004}{\emph{Rev. Mod. Phys.} {\bfseries 96} (2024) 045004} [\href{https://arxiv.org/abs/2311.15844}{{\ttfamily 2311.15844}}].

\bibitem{Kos:2016ysd}
F.~Kos, D.~Poland, D.~Simmons-Duffin and A.~Vichi, \emph{{Precision Islands in the Ising and $O(N)$ Models}}, \href{https://doi.org/10.1007/JHEP08(2016)036}{\emph{JHEP} {\bfseries 08} (2016) 036} [\href{https://arxiv.org/abs/1603.04436}{{\ttfamily 1603.04436}}].

\bibitem{Simmons-Duffin:2016wlq}
D.~Simmons-Duffin, \emph{{The Lightcone Bootstrap and the Spectrum of the 3d Ising CFT}}, \href{https://doi.org/10.1007/JHEP03(2017)086}{\emph{JHEP} {\bfseries 03} (2017) 086} [\href{https://arxiv.org/abs/1612.08471}{{\ttfamily 1612.08471}}].

\bibitem{Chester:2019ifh}
S.M.~Chester, W.~Landry, J.~Liu, D.~Poland, D.~Simmons-Duffin, N.~Su et~al., \emph{{Carving out OPE space and precise $O(2)$ model critical exponents}}, \href{https://doi.org/10.1007/JHEP06(2020)142}{\emph{JHEP} {\bfseries 06} (2020) 142} [\href{https://arxiv.org/abs/1912.03324}{{\ttfamily 1912.03324}}].

\bibitem{Chester:2020iyt}
S.M.~Chester, W.~Landry, J.~Liu, D.~Poland, D.~Simmons-Duffin, N.~Su et~al., \emph{{Bootstrapping Heisenberg magnets and their cubic instability}}, \href{https://doi.org/10.1103/PhysRevD.104.105013}{\emph{Phys. Rev. D} {\bfseries 104} (2021) 105013} [\href{https://arxiv.org/abs/2011.14647}{{\ttfamily 2011.14647}}].

\bibitem{Chang:2024whx}
C.-H.~Chang, V.~Dommes, R.S.~Erramilli, A.~Homrich, P.~Kravchuk, A.~Liu et~al., \emph{{Bootstrapping the 3d Ising stress tensor}}, \href{https://doi.org/10.1007/JHEP03(2025)136}{\emph{JHEP} {\bfseries 03} (2025) 136} [\href{https://arxiv.org/abs/2411.15300}{{\ttfamily 2411.15300}}].

\bibitem{Zhu:2022gjc}
W.~Zhu, C.~Han, E.~Huffman, J.S.~Hofmann and Y.-C.~He, \emph{{Uncovering Conformal Symmetry in the 3D Ising Transition: State-Operator Correspondence from a Quantum Fuzzy Sphere Regularization}}, \href{https://doi.org/10.1103/PhysRevX.13.021009}{\emph{Phys. Rev. X} {\bfseries 13} (2023) 021009} [\href{https://arxiv.org/abs/2210.13482}{{\ttfamily 2210.13482}}].

\bibitem{Hu:2023xak}
L.~Hu, Y.-C.~He and W.~Zhu, \emph{{Operator Product Expansion Coefficients of the 3D Ising Criticality via Quantum Fuzzy Spheres}}, \href{https://doi.org/10.1103/PhysRevLett.131.031601}{\emph{Phys. Rev. Lett.} {\bfseries 131} (2023) 031601} [\href{https://arxiv.org/abs/2303.08844}{{\ttfamily 2303.08844}}].

\bibitem{Dey:2026cso}
A.~Dey, L.~Herviou, C.~Mudry, S.~Rychkov and A.M.~L{\"a}uchli, \emph{{Conformal data for the $O(2)$ Wilson-Fisher CFT in $(2+1)$-dimensional spacetime from exact diagonalization and matrix product states on the fuzzy sphere}}, \href{https://doi.org/10.21468/scipostphys.21.4.094}{\emph{SciPost Phys.} {\bfseries 21} (2026) 094} [\href{https://arxiv.org/abs/2604.18705}{{\ttfamily 2604.18705}}].

\bibitem{Fardelli:2026zas}
G.~Fardelli, A.L.~Fitzpatrick and E.~Katz, \emph{{Improving 3d Ising OPE Coefficients with Fuzzy Sphere Conformal Generators}},  \href{https://arxiv.org/abs/2602.04958}{{\ttfamily 2602.04958}}.

\bibitem{Fitzpatrick:2026ldc}
A.L.~Fitzpatrick and N.~Ring, \emph{{From CFT Data to Thermal Observables and Back Again in 3d Ising}},  \href{https://arxiv.org/abs/2611.35090}{{\ttfamily 2611.35090}}.

\bibitem{Caselle:2015csa}
M.~Caselle, G.~Costagliola and N.~Magnoli, \emph{{Numerical determination of the operator-product-expansion coefficients in the 3D Ising model from off-critical correlators}}, \href{https://doi.org/10.1103/PhysRevD.91.061901}{\emph{Phys. Rev. D} {\bfseries 91} (2015) 061901} [\href{https://arxiv.org/abs/1501.04065}{{\ttfamily 1501.04065}}].

\bibitem{Hasenbusch:2017yxr}
M.~Hasenbusch, \emph{{Two- and three-point functions at criticality: Monte Carlo simulations of the improved three-dimensional Blume-Capel model}}, \href{https://doi.org/10.1103/PhysRevE.97.012119}{\emph{Phys. Rev. E} {\bfseries 97} (2018) 012119} [\href{https://arxiv.org/abs/1711.10946}{{\ttfamily 1711.10946}}].

\bibitem{Hasenbusch:2020yhw}
M.~Hasenbusch, \emph{{Two- and three-point functions at criticality: Monte Carlo simulations of the three-dimensional $(q+1)$-state clock model}}, \href{https://doi.org/10.1103/PhysRevB.102.224509}{\emph{Phys. Rev. B} {\bfseries 102} (2020) 224509} [\href{https://arxiv.org/abs/2010.05699}{{\ttfamily 2010.05699}}].

\bibitem{Ayyar:2023wub}
V.~Ayyar, R.C.~Brower, G.T.~Fleming, A.-M.E.~Gl{\"u}ck, E.K.~Owen, T.G.~Raben et~al., \emph{{Operator product expansion for radial lattice quantization of 3D {\ensuremath{\phi^4}} theory}}, \href{https://doi.org/10.1103/PhysRevD.109.114518}{\emph{Phys. Rev. D} {\bfseries 109} (2024) 114518} [\href{https://arxiv.org/abs/2311.01100}{{\ttfamily 2311.01100}}].

\bibitem{Wilson:1971dc}
K.G.~Wilson and M.E.~Fisher, \emph{{Critical exponents in 3.99 dimensions}}, \href{https://doi.org/10.1103/PhysRevLett.28.240}{\emph{Phys. Rev. Lett.} {\bfseries 28} (1972) 240}.

\bibitem{Wilson:1973jj}
K.G.~Wilson and J.B.~Kogut, \emph{{The Renormalization group and the epsilon expansion}}, \href{https://doi.org/10.1016/0370-1573(74)90023-4}{\emph{Phys. Rept.} {\bfseries 12} (1974) 75}.

\bibitem{Alday:2015ewa}
L.F.~Alday and A.~Zhiboedov, \emph{{An Algebraic Approach to the Analytic Bootstrap}}, \href{https://doi.org/10.1007/JHEP04(2017)157}{\emph{JHEP} {\bfseries 04} (2017) 157} [\href{https://arxiv.org/abs/1510.08091}{{\ttfamily 1510.08091}}].

\bibitem{Gopakumar:2016wkt}
R.~Gopakumar, A.~Kaviraj, K.~Sen and A.~Sinha, \emph{{Conformal Bootstrap in Mellin Space}}, \href{https://doi.org/10.1103/PhysRevLett.118.081601}{\emph{Phys. Rev. Lett.} {\bfseries 118} (2017) 081601} [\href{https://arxiv.org/abs/1609.00572}{{\ttfamily 1609.00572}}].

\bibitem{Gopakumar:2016cpb}
R.~Gopakumar, A.~Kaviraj, K.~Sen and A.~Sinha, \emph{{A Mellin space approach to the conformal bootstrap}}, \href{https://doi.org/10.1007/JHEP05(2017)027}{\emph{JHEP} {\bfseries 05} (2017) 027} [\href{https://arxiv.org/abs/1611.08407}{{\ttfamily 1611.08407}}].

\bibitem{Dey:2016mcs}
P.~Dey, A.~Kaviraj and A.~Sinha, \emph{{Mellin space bootstrap for global symmetry}}, \href{https://doi.org/10.1007/JHEP07(2017)019}{\emph{JHEP} {\bfseries 07} (2017) 019} [\href{https://arxiv.org/abs/1612.05032}{{\ttfamily 1612.05032}}].

\bibitem{Dey:2017oim}
P.~Dey and A.~Kaviraj, \emph{{Towards a Bootstrap approach to higher orders of epsilon expansion}}, \href{https://doi.org/10.1007/JHEP02(2018)153}{\emph{JHEP} {\bfseries 02} (2018) 153} [\href{https://arxiv.org/abs/1711.01173}{{\ttfamily 1711.01173}}].

\bibitem{Carmi:2020ekr}
D.~Carmi, J.~Penedones, J.A.~Silva and A.~Zhiboedov, \emph{{Applications of dispersive sum rules: $\epsilon$-expansion and holography}}, \href{https://doi.org/10.21468/SciPostPhys.10.6.145}{\emph{SciPost Phys.} {\bfseries 10} (2021) 145} [\href{https://arxiv.org/abs/2009.13506}{{\ttfamily 2009.13506}}].

\bibitem{Bissi:2022mrs}
A.~Bissi, A.~Sinha and X.~Zhou, \emph{{Selected topics in analytic conformal bootstrap: A guided journey}}, \href{https://doi.org/10.1016/j.physrep.2022.09.004}{\emph{Phys. Rept.} {\bfseries 991} (2022) 1} [\href{https://arxiv.org/abs/2202.08475}{{\ttfamily 2202.08475}}].

\bibitem{Alday:2015eya}
L.F.~Alday, A.~Bissi and T.~Lukowski, \emph{{Large spin systematics in CFT}}, \href{https://doi.org/10.1007/JHEP11(2015)101}{\emph{JHEP} {\bfseries 11} (2015) 101} [\href{https://arxiv.org/abs/1502.07707}{{\ttfamily 1502.07707}}].

\bibitem{Alday:2016njk}
L.F.~Alday, \emph{{Large Spin Perturbation Theory for Conformal Field Theories}}, \href{https://doi.org/10.1103/PhysRevLett.119.111601}{\emph{Phys. Rev. Lett.} {\bfseries 119} (2017) 111601} [\href{https://arxiv.org/abs/1611.01500}{{\ttfamily 1611.01500}}].

\bibitem{Alday:2016jfr}
L.F.~Alday, \emph{{Solving CFTs with Weakly Broken Higher Spin Symmetry}}, \href{https://doi.org/10.1007/JHEP10(2017)161}{\emph{JHEP} {\bfseries 10} (2017) 161} [\href{https://arxiv.org/abs/1612.00696}{{\ttfamily 1612.00696}}].

\bibitem{Alday:2017zzv}
L.F.~Alday, J.~Henriksson and M.~van Loon, \emph{{Taming the $\epsilon$-expansion with large spin perturbation theory}}, \href{https://doi.org/10.1007/JHEP07(2018)131}{\emph{JHEP} {\bfseries 07} (2018) 131} [\href{https://arxiv.org/abs/1712.02314}{{\ttfamily 1712.02314}}].

\bibitem{Henriksson:2018myn}
J.~Henriksson and M.~Van~Loon, \emph{{Critical O(N) model to order $\epsilon^4$ from analytic bootstrap}}, \href{https://doi.org/10.1088/1751-8121/aaf1e2}{\emph{J. Phys. A} {\bfseries 52} (2019) 025401} [\href{https://arxiv.org/abs/1801.03512}{{\ttfamily 1801.03512}}].

\bibitem{Caron-Huot:2017vep}
S.~Caron-Huot, \emph{{Analyticity in Spin in Conformal Theories}}, \href{https://doi.org/10.1007/JHEP09(2017)078}{\emph{JHEP} {\bfseries 09} (2017) 078} [\href{https://arxiv.org/abs/1703.00278}{{\ttfamily 1703.00278}}].

\bibitem{Cardy:1996xt}
J.L.~Cardy, \emph{{Scaling and renormalization in statistical physics}}, Cambridge University Press (1996).

\bibitem{Codello:2017hhh}
A.~Codello, M.~Safari, G.P.~Vacca and O.~Zanusso, \emph{{Functional perturbative RG and CFT data in the $\epsilon$-expansion}}, \href{https://doi.org/10.1140/epjc/s10052-017-5505-2}{\emph{Eur. Phys. J. C} {\bfseries 78} (2018) 30} [\href{https://arxiv.org/abs/1705.05558}{{\ttfamily 1705.05558}}].

\bibitem{Pagani:2020ejb}
C.~Pagani and H.~Sonoda, \emph{{Operator product expansion coefficients in the exact renormalization group formalism}}, \href{https://doi.org/10.1103/PhysRevD.101.105007}{\emph{Phys. Rev. D} {\bfseries 101} (2020) 105007} [\href{https://arxiv.org/abs/2001.07015}{{\ttfamily 2001.07015}}].

\bibitem{Rose:2021zdk}
F.~Rose, C.~Pagani and N.~Dupuis, \emph{{Operator product expansion coefficients from the nonperturbative functional renormalization group}}, \href{https://doi.org/10.1103/PhysRevD.105.065020}{\emph{Phys. Rev. D} {\bfseries 105} (2022) 065020} [\href{https://arxiv.org/abs/2110.13174}{{\ttfamily 2110.13174}}].

\bibitem{Lang:1991kp}
K.~Lang and W.~Ruhl, \emph{{The Critical O(N) sigma model at dimension 2 {\ensuremath{<}} d {\ensuremath{<}} 4 and order {\ensuremath{1/n^2}}: Operator product expansions and renormalization}}, \href{https://doi.org/10.1016/0550-3213(92)90028-A}{\emph{Nucl. Phys. B} {\bfseries 377} (1992) 371}.

\bibitem{Lang:1993ct}
K.~Lang and W.~Ruhl, \emph{{Critical nonlinear O(N) sigma models at 2 {\ensuremath{<}} d {\ensuremath{<}} 4: The Degeneracy of quasiprimary fields and it resolution}}, \href{https://doi.org/10.1007/BF01413189}{\emph{Z. Phys. C} {\bfseries 61} (1994) 495}.

\bibitem{Petkou:1994ad}
A.~Petkou, \emph{{Conserved currents, consistency relations and operator product expansions in the conformally invariant O(N) vector model}}, \href{https://doi.org/10.1006/aphy.1996.0068}{\emph{Annals Phys.} {\bfseries 249} (1996) 180} [\href{https://arxiv.org/abs/hep-th/9410093}{{\ttfamily hep-th/9410093}}].

\bibitem{Goykhman:2019kcj}
M.~Goykhman and M.~Smolkin, \emph{{Vector model in various dimensions}}, \href{https://doi.org/10.1103/PhysRevD.102.025003}{\emph{Phys. Rev. D} {\bfseries 102} (2020) 025003} [\href{https://arxiv.org/abs/1911.08298}{{\ttfamily 1911.08298}}].

\bibitem{Alday:2019clp}
L.F.~Alday, J.~Henriksson and M.~van Loon, \emph{{An alternative to diagrams for the critical O(N) model: dimensions and structure constants to order 1/N$^{2}$}}, \href{https://doi.org/10.1007/JHEP01(2020)063}{\emph{JHEP} {\bfseries 01} (2020) 063} [\href{https://arxiv.org/abs/1907.02445}{{\ttfamily 1907.02445}}].

\bibitem{Bertucci:2022ptt}
F.~Bertucci, J.~Henriksson and B.~McPeak, \emph{{Analytic bootstrap of mixed correlators in the O(n) CFT}}, \href{https://doi.org/10.1007/JHEP10(2022)104}{\emph{JHEP} {\bfseries 10} (2022) 104} [\href{https://arxiv.org/abs/2205.09132}{{\ttfamily 2205.09132}}].

\bibitem{Cuomo:2020rgt}
G.~Cuomo, \emph{{A note on the large charge expansion in 4d CFT}}, \href{https://doi.org/10.1016/j.physletb.2020.136014}{\emph{Phys. Lett. B} {\bfseries 812} (2021) 136014} [\href{https://arxiv.org/abs/2010.00407}{{\ttfamily 2010.00407}}].

\bibitem{Cuomo:2021ygt}
G.~Cuomo, \emph{{OPE meets semiclassics}}, \href{https://doi.org/10.1103/PhysRevD.103.085005}{\emph{Phys. Rev. D} {\bfseries 103} (2021) 085005} [\href{https://arxiv.org/abs/2103.01331}{{\ttfamily 2103.01331}}].

\bibitem{Badel:2022fya}
G.~Badel, A.~Monin and R.~Rattazzi, \emph{{Identifying Large Charge operators}}, \href{https://doi.org/10.1007/JHEP02(2023)119}{\emph{JHEP} {\bfseries 02} (2023) 119} [\href{https://arxiv.org/abs/2207.08919}{{\ttfamily 2207.08919}}].

\bibitem{Chetyrkin:1982zq}
K.G.~Chetyrkin, F.V.~Tkachov and S.G.~Gorishny, \emph{{Operator product expansion in the minimal subtraction scheme}}, \href{https://doi.org/10.1016/0370-2693(82)90701-8}{\emph{Phys. Lett. B} {\bfseries 119} (1982) 407}.

\bibitem{Chetyrkin:1983qlc}
K.G.~Chetyrkin, \emph{{Infrared R{\ensuremath{^*}}-operation and operator product expansion in the minimal subtraction scheme}}, \href{https://doi.org/10.1016/0370-2693(83)90183-1}{\emph{Phys. Lett. B} {\bfseries 126} (1983) 371}.

\bibitem{Tkachov:1983st}
F.V.~Tkachov, \emph{{On the operator product expansion in the MS scheme}}, \href{https://doi.org/10.1016/0370-2693(83)91438-7}{\emph{Phys. Lett. B} {\bfseries 124} (1983) 212}.

\bibitem{Gorishnii:1983su}
S.G.~Gorishny, S.A.~Larin and F.V.~Tkachov, \emph{{The algorithm for OPE coefficient functions in the MS scheme}}, \href{https://doi.org/10.1016/0370-2693(83)91439-9}{\emph{Phys. Lett. B} {\bfseries 124} (1983) 217}.

\bibitem{Gorishnii:1986gn}
S.G.~Gorishny and S.A.~Larin, \emph{{Coefficient Functions of Asymptotic Operator Expansions in Minimal Subtraction Scheme}}, \href{https://doi.org/10.1016/0550-3213(87)90283-5}{\emph{Nucl. Phys. B} {\bfseries 283} (1987) 452}.

\bibitem{LlewellynSmith:1987jx}
C.H.~Llewellyn~Smith and J.P.~de~Vries, \emph{{The Operator Product Expansion for Minimally Subtracted Operators}}, \href{https://doi.org/10.1016/0550-3213(88)90407-5}{\emph{Nucl. Phys. B} {\bfseries 296} (1988) 991}.

\bibitem{Gorishnii:1989dd}
S.G.~Gorishny, \emph{{Construction of Operator Expansions and Effective Theories in the MS Scheme}}, \href{https://doi.org/10.1016/0550-3213(89)90622-6}{\emph{Nucl. Phys. B} {\bfseries 319} (1989) 633}.

\bibitem{Pivovarov:1991du}
G.B.~Pivovarov and F.V.~Tkachov, \emph{{Euclidean Asymptotic Expansions of Green Functions of Quantum Fields: II Combinatorics of the AS Operation}}, \href{https://doi.org/10.1142/S0217751X93000898}{\emph{Int. J. Mod. Phys. A} {\bfseries 8} (1993) 2241} [\href{https://arxiv.org/abs/hep-ph/9612287}{{\ttfamily hep-ph/9612287}}].

\bibitem{Bednyakov:2021ojn}
A.~Bednyakov and A.~Pikelner, \emph{{Six-loop beta functions in general scalar theory}}, \href{https://doi.org/10.1007/JHEP04(2021)233}{\emph{JHEP} {\bfseries 04} (2021) 233} [\href{https://arxiv.org/abs/2102.12832}{{\ttfamily 2102.12832}}].

\bibitem{Schnetz:2022nsc}
O.~Schnetz, \emph{{{\ensuremath{\phi^4}} theory at seven loops}}, \href{https://doi.org/10.1103/PhysRevD.107.036002}{\emph{Phys. Rev. D} {\bfseries 107} (2023) 036002} [\href{https://arxiv.org/abs/2212.03663}{{\ttfamily 2212.03663}}].

\bibitem{Derkachov:1997pf}
S.E.~Derkachov, J.A.~Gracey and A.N.~Manashov, \emph{{Four loop anomalous dimensions of gradient operators in {$\phi^4$} theory}}, \href{https://doi.org/10.1007/s100520050162}{\emph{Eur. Phys. J. C} {\bfseries 2} (1998) 569} [\href{https://arxiv.org/abs/hep-ph/9705268}{{\ttfamily hep-ph/9705268}}].

\bibitem{Manashov:2017xtt}
A.N.~Manashov, E.D.~Skvortsov and M.~Strohmaier, \emph{{Higher spin currents in the critical $O(N$) vector model at $1/N^{2}$}}, \href{https://doi.org/10.1007/JHEP08(2017)106}{\emph{JHEP} {\bfseries 08} (2017) 106} [\href{https://arxiv.org/abs/1706.09256}{{\ttfamily 1706.09256}}].

\bibitem{Henriksson:2025hwi}
J.~Henriksson, F.~Herzog, S.R.~Kousvos and J.~Roosmale~Nepveu, \emph{{Multiloop spectra in general scalar EFTs and CFTs}}, \href{https://doi.org/10.1016/j.physletb.2026.140235}{\emph{Phys. Lett. B} {\bfseries 874} (2026) 140235} [\href{https://arxiv.org/abs/2507.12518}{{\ttfamily 2507.12518}}].

\bibitem{Henriksson:2025vyi}
J.~Henriksson, S.R.~Kousvos and J.~Roosmale~Nepveu, \emph{{EFT meets CFT: multiloop renormalization of higher-dimensional operators in general {\ensuremath{\phi}}$^{4}$ theories}}, \href{https://doi.org/10.1007/JHEP05(2026)005}{\emph{JHEP} {\bfseries 05} (2026) 005} [\href{https://arxiv.org/abs/2511.16740}{{\ttfamily 2511.16740}}].

\bibitem{Schnetz:HyperlogProcedures}
O.~Schnetz, ``{HyperlogProcedures}.'' Maple package, version 0.8, 2025.

\bibitem{Schnetz:2016fhy}
O.~Schnetz, \emph{{Numbers and Functions in Quantum Field Theory}}, \href{https://doi.org/10.1103/PhysRevD.97.085018}{\emph{Phys. Rev. D} {\bfseries 97} (2018) 085018} [\href{https://arxiv.org/abs/1606.08598}{{\ttfamily 1606.08598}}].

\bibitem{Baikov:2010hf}
P.A.~Baikov and K.G.~Chetyrkin, \emph{{Four Loop Massless Propagators: An Algebraic Evaluation of All Master Integrals}}, \href{https://doi.org/10.1016/j.nuclphysb.2010.05.004}{\emph{Nucl. Phys. B} {\bfseries 837} (2010) 186} [\href{https://arxiv.org/abs/1004.1153}{{\ttfamily 1004.1153}}].

\bibitem{Lee:2011jt}
R.N.~Lee, A.V.~Smirnov and V.A.~Smirnov, \emph{{Master Integrals for Four-Loop Massless Propagators up to Transcendentality Weight Twelve}}, \href{https://doi.org/10.1016/j.nuclphysb.2011.11.005}{\emph{Nucl. Phys. B} {\bfseries 856} (2012) 95} [\href{https://arxiv.org/abs/1108.0732}{{\ttfamily 1108.0732}}].

\bibitem{Ruijl:2017cxj}
B.~Ruijl, T.~Ueda and J.A.M.~Vermaseren, \emph{{Forcer, a FORM program for the parametric reduction of four-loop massless propagator diagrams}}, \href{https://doi.org/10.1016/j.cpc.2020.107198}{\emph{Comput. Phys. Commun.} {\bfseries 253} (2020) 107198} [\href{https://arxiv.org/abs/1704.06650}{{\ttfamily 1704.06650}}].

\bibitem{Broadhurst:1999xk}
D.J.~Broadhurst, \emph{{Dimensionally continued multiloop gauge theory}},  \href{https://arxiv.org/abs/hep-th/9909185}{{\ttfamily hep-th/9909185}}.

\bibitem{Baikov:2018wgs}
P.A.~Baikov and K.G.~Chetyrkin, \emph{{The structure of generic anomalous dimensions and no-$\pi$ theorem for massless propagators}}, \href{https://doi.org/10.1007/JHEP06(2018)141}{\emph{JHEP} {\bfseries 06} (2018) 141} [\href{https://arxiv.org/abs/1804.10088}{{\ttfamily 1804.10088}}].

\bibitem{Baikov:2019zmy}
P.A.~Baikov and K.G.~Chetyrkin, \emph{{Transcendental structure of multiloop massless correlators and anomalous dimensions}}, \href{https://doi.org/10.1007/JHEP10(2019)190}{\emph{JHEP} {\bfseries 10} (2019) 190} [\href{https://arxiv.org/abs/1908.03012}{{\ttfamily 1908.03012}}].

\bibitem{Kotikov:2019bqo}
A.V.~Kotikov and S.~Teber, \emph{{Landau-Khalatnikov-Fradkin transformation and the mystery of even $\zeta$-values in Euclidean massless correlators}}, \href{https://doi.org/10.1103/PhysRevD.100.105017}{\emph{Phys. Rev. D} {\bfseries 100} (2019) 105017} [\href{https://arxiv.org/abs/1906.10930}{{\ttfamily 1906.10930}}].

\bibitem{Volchanskiy:2026kep}
N.~Volchanskiy, A.V.~Kotikov, I.A.~Kotikov and R.N.~Lee, \emph{{Transcendental structure of multi-loop massless two-point correlators and RG functions}},  \href{https://arxiv.org/abs/2611.37308}{{\ttfamily 2611.37308}}.

\bibitem{Henriksson:2020jwk}
J.~Henriksson, \emph{{Analytic bootstrap for perturbative conformal field theories}}, Ph.D. thesis, Oxford University, University of Oxford, Oxford U., 2020.
\newblock \href{https://arxiv.org/abs/2008.12600}{{\ttfamily 2008.12600}}.

\bibitem{Henriksson:2022rnm}
J.~Henriksson, \emph{{The critical O(N) CFT: Methods and conformal data}}, \href{https://doi.org/10.1016/j.physrep.2022.12.002}{\emph{Phys. Rept.} {\bfseries 1002} (2023) 1} [\href{https://arxiv.org/abs/2201.09520}{{\ttfamily 2201.09520}}].

\bibitem{Huang:2024hsn}
R.~Huang, Q.~Jin and Y.~Li, \emph{{From operator product expansion to anomalous dimensions}}, \href{https://doi.org/10.1007/JHEP06(2025)135}{\emph{JHEP} {\bfseries 06} (2025) 135} [\href{https://arxiv.org/abs/2410.03283}{{\ttfamily 2410.03283}}].

\bibitem{Huang:2025rdy}
R.~Huang, Q.~Jin and Y.~Li, \emph{{Five-loop anomalous dimensions of cubic scalar theory from operator product expansion}}, \href{https://doi.org/10.1007/JHEP02(2026)158}{\emph{JHEP} {\bfseries 02} (2026) 158} [\href{https://arxiv.org/abs/2508.13620}{{\ttfamily 2508.13620}}].

\bibitem{Zhang:2026bex}
J.~Zhang and Q.~Jin, \emph{{The OPE Approach to Renormalization: Operator Mixing}},  \href{https://arxiv.org/abs/2604.14741}{{\ttfamily 2604.14741}}.

\bibitem{Vladimirov:1979zm}
A.A.~Vladimirov, \emph{{Method for Computing Renormalization Group Functions in Dimensional Renormalization Scheme}}, \href{https://doi.org/10.1007/BF01018394}{\emph{Theor. Math. Phys.} {\bfseries 43} (1980) 417}.

\bibitem{Chetyrkin:1982nn}
K.G.~Chetyrkin and F.V.~Tkachov, \emph{{Infrared R operation and ultraviolet counterterms in the MS scheme}}, \href{https://doi.org/10.1016/0370-2693(82)90358-6}{\emph{Phys. Lett. B} {\bfseries 114} (1982) 340}.

\bibitem{Chetyrkin:1984xa}
K.G.~Chetyrkin and V.A.~Smirnov, \emph{{R$^*$ operation corrected}}, \href{https://doi.org/10.1016/0370-2693(84)91291-7}{\emph{Phys. Lett. B} {\bfseries 144} (1984) 419}.

\bibitem{Smirnov:1985yck}
V.A.~Smirnov and K.G.~Chetyrkin, \emph{{R$^*$ operation in the minimal subtraction scheme}}, \href{https://doi.org/10.1007/BF01017902}{\emph{Theor. Math. Phys.} {\bfseries 63} (1985) 462}.

\bibitem{Chala:2025crd}
M.~Chala and J.~L{\'o}pez~Miras, \emph{{New insights into two-loop running in effective field theories}},  \href{https://arxiv.org/abs/2512.04064}{{\ttfamily 2512.04064}}.

\bibitem{Kravchuk:2018htv}
P.~Kravchuk and D.~Simmons-Duffin, \emph{{Light-ray operators in conformal field theory}}, \href{https://doi.org/10.1007/JHEP11(2018)102}{\emph{JHEP} {\bfseries 11} (2018) 102} [\href{https://arxiv.org/abs/1805.00098}{{\ttfamily 1805.00098}}].

\bibitem{Caron-Huot:2022eqs}
S.~Caron-Huot, M.~Kologlu, P.~Kravchuk, D.~Meltzer and D.~Simmons-Duffin, \emph{{Detectors in weakly-coupled field theories}}, \href{https://doi.org/10.1007/JHEP04(2023)014}{\emph{JHEP} {\bfseries 04} (2023) 014} [\href{https://arxiv.org/abs/2209.00008}{{\ttfamily 2209.00008}}].

\bibitem{Bhattacharya:2026rem}
A.~Bhattacharya, J.~Cotler, A.~Dersy and M.D.~Schwartz, \emph{{Renormalon Saddles in the OPE}},  \href{https://arxiv.org/abs/2609.28638}{{\ttfamily 2609.28638}}.

\bibitem{Huang:2026jnx}
R.~Huang, Q.~Jin and Y.~Li, \emph{{Four-loop Anomalous Dimensions of Scalar-QED Theory from Operator Product Expansion}},  \href{https://arxiv.org/abs/2604.13464}{{\ttfamily 2604.13464}}.

\bibitem{Weinberg:1996kr}
S.~Weinberg, \emph{{The quantum theory of fields. Vol. 2: Modern applications}}, Cambridge University Press (8, 2013), \href{https://doi.org/10.1017/CBO9781139644174}{10.1017/CBO9781139644174}.

\bibitem{Jantzen:2011nz}
B.~Jantzen, \emph{{Foundation and generalization of the expansion by regions}}, \href{https://doi.org/10.1007/JHEP12(2011)076}{\emph{JHEP} {\bfseries 12} (2011) 076} [\href{https://arxiv.org/abs/1111.2589}{{\ttfamily 1111.2589}}].

\bibitem{Sannino:2026ena}
F.~Sannino, \emph{{Lectures on Semiclassical Methods for Composite Operators}},  \href{https://arxiv.org/abs/2606.11317}{{\ttfamily 2606.11317}}.

\bibitem{Costa:2011mg}
M.S.~Costa, J.~Penedones, D.~Poland and S.~Rychkov, \emph{{Spinning Conformal Correlators}}, \href{https://doi.org/10.1007/JHEP11(2011)071}{\emph{JHEP} {\bfseries 11} (2011) 071} [\href{https://arxiv.org/abs/1107.3554}{{\ttfamily 1107.3554}}].

\bibitem{Costa:2014rya}
M.S.~Costa and T.~Hansen, \emph{{Conformal correlators of mixed-symmetry tensors}}, \href{https://doi.org/10.1007/JHEP02(2015)151}{\emph{JHEP} {\bfseries 02} (2015) 151} [\href{https://arxiv.org/abs/1411.7351}{{\ttfamily 1411.7351}}].

\bibitem{Kaneko:1994fd}
T.~Kaneko, \emph{{A Feynman graph generator for any order of coupling constants}}, \href{https://doi.org/10.1016/0010-4655(95)00122-6}{\emph{Comput. Phys. Commun.} {\bfseries 92} (1995) 127} [\href{https://arxiv.org/abs/hep-th/9408107}{{\ttfamily hep-th/9408107}}].

\bibitem{Kaneko:2017wzd}
T.~Kaneko, \emph{{Counting the number of Feynman Graphs in QCD}}, \href{https://doi.org/10.1016/j.cpc.2017.12.020}{\emph{Comput. Phys. Commun.} {\bfseries 226} (2018) 104} [\href{https://arxiv.org/abs/1709.02067}{{\ttfamily 1709.02067}}].

\bibitem{Vermaseren:2000nd}
J.A.M.~Vermaseren, \emph{{New features of FORM}},  \href{https://arxiv.org/abs/math-ph/0010025}{{\ttfamily math-ph/0010025}}.

\bibitem{Ruijl:2017dtg}
B.~Ruijl, T.~Ueda and J.~Vermaseren, \emph{{FORM version 4.2}},  \href{https://arxiv.org/abs/1707.06453}{{\ttfamily 1707.06453}}.

\bibitem{Davies:2026cci}
J.~Davies, T.~Kaneko, C.~Marinissen, T.~Ueda and J.A.M.~Vermaseren, \emph{{FORM Version 5.0}},  \href{https://arxiv.org/abs/2601.19982}{{\ttfamily 2601.19982}}.

\bibitem{Goode:2024cfy}
J.~Goode, F.~Herzog and S.~Teale, \emph{{OPITeR: A program for tensor reduction of multi-loop Feynman integrals}}, \href{https://doi.org/10.1016/j.cpc.2025.109606}{\emph{Comput. Phys. Commun.} {\bfseries 312} (2025) 109606} [\href{https://arxiv.org/abs/2411.02233}{{\ttfamily 2411.02233}}].

\bibitem{Prakash:2026rry}
S.~Prakash and S.K.~Sinha, \emph{{$C_T$ and $C_J$ of general scalar--fermion conformal field theories in $d=4-\varepsilon$}},  \href{https://arxiv.org/abs/2611.25055}{{\ttfamily 2611.25055}}.

\bibitem{MaierSeries}
A.~Maier, ``The {series} {Rust} package for laurent series and polynomials (version 0.15.0).'' \url{https://github.com/a-maier/series-rust}, 2026.

\bibitem{maple}
{Maplesoft, a division of Waterloo Maple Inc.}, ``Maple.''

\bibitem{Henriksson:2022gpa}
J.~Henriksson, S.R.~Kousvos and M.~Reehorst, \emph{{Spectrum continuity and level repulsion: the Ising CFT from infinitesimal to finite {\ensuremath{\varepsilon}}}}, \href{https://doi.org/10.1007/JHEP02(2023)218}{\emph{JHEP} {\bfseries 02} (2023) 218} [\href{https://arxiv.org/abs/2207.10118}{{\ttfamily 2207.10118}}].

\bibitem{Georgoudis:2018olj}
A.~Georgoudis, V.~Goncalves, E.~Panzer and R.~Pereira, \emph{{Five-loop massless propagator integrals}},  \href{https://arxiv.org/abs/1802.00803}{{\ttfamily 1802.00803}}.

\bibitem{Georgoudis:2021onj}
A.~Georgoudis, V.~Gon{\c{c}}alves, E.~Panzer, R.~Pereira, A.V.~Smirnov and V.A.~Smirnov, \emph{{Glue-and-cut at five loops}}, \href{https://doi.org/10.1007/JHEP09(2021)098}{\emph{JHEP} {\bfseries 09} (2021) 098} [\href{https://arxiv.org/abs/2104.08272}{{\ttfamily 2104.08272}}].

\bibitem{tHooft:1973mfk}
G.~'t~Hooft, \emph{{Dimensional regularization and the renormalization group}}, \href{https://doi.org/10.1016/0550-3213(73)90376-3}{\emph{Nucl. Phys. B} {\bfseries 61} (1973) 455}.

\bibitem{Schnetz:2008mp}
O.~Schnetz, \emph{{Quantum periods: A Census of {$\phi^4$}-transcendentals}}, \href{https://doi.org/10.4310/CNTP.2010.v4.n1.a1}{\emph{Commun. Num. Theor. Phys.} {\bfseries 4} (2010) 1} [\href{https://arxiv.org/abs/0801.2856}{{\ttfamily 0801.2856}}].

\bibitem{Panzer:2015ida}
E.~Panzer, \emph{{Feynman integrals and hyperlogarithms}}, Ph.D. thesis, Humboldt U., 2015.
\newblock \href{https://arxiv.org/abs/1506.07243}{{\ttfamily 1506.07243}}.
\newblock 10.18452/17157.

\bibitem{Panzer:2016snt}
E.~Panzer and O.~Schnetz, \emph{{The Galois coaction on $\phi^4$ periods}}, \href{https://doi.org/10.4310/CNTP.2017.v11.n3.a3}{\emph{Commun. Num. Theor. Phys.} {\bfseries 11} (2017) 657} [\href{https://arxiv.org/abs/1603.04289}{{\ttfamily 1603.04289}}].

\bibitem{Derkachov:1997gc}
S.E.~Derkachov and A.N.~Manashov, \emph{{On the stability problem in the O(N) nonlinear sigma model}}, \href{https://doi.org/10.1103/PhysRevLett.79.1423}{\emph{Phys. Rev. Lett.} {\bfseries 79} (1997) 1423} [\href{https://arxiv.org/abs/hep-th/9705020}{{\ttfamily hep-th/9705020}}].

\bibitem{Antipin:2025nlq}
O.~Antipin, J.~Bersini, J.~Hafjall, G.~Muco and F.~Sannino, \emph{{Semiclassical spectrum of the Ising CFT}}, \href{https://doi.org/10.1103/43ck-2h6m}{\emph{Phys. Rev. D} {\bfseries 114} (2026) 065002} [\href{https://arxiv.org/abs/2511.08276}{{\ttfamily 2511.08276}}].

\bibitem{Brezin:1974zr}
E.~Brezin, C.~De~Dominicis and J.~Zinn-Justin, \emph{{Anomalous dimensions of higher-order operators in the phi-to-the-4 theory}}, \href{https://doi.org/10.1007/BF02819916}{\emph{Lett. Nuovo Cim.} {\bfseries 9S2} (1974) 483}.

\bibitem{Rychkov:2015naa}
S.~Rychkov and Z.M.~Tan, \emph{{The $\epsilon$-expansion from conformal field theory}}, \href{https://doi.org/10.1088/1751-8113/48/29/29FT01}{\emph{J. Phys. A} {\bfseries 48} (2015) 29FT01} [\href{https://arxiv.org/abs/1505.00963}{{\ttfamily 1505.00963}}].

\bibitem{Cao:2021cdt}
W.~Cao, F.~Herzog, T.~Melia and J.R.~Nepveu, \emph{{Renormalization and non-renormalization of scalar EFTs at higher orders}}, \href{https://doi.org/10.1007/JHEP09(2021)014}{\emph{JHEP} {\bfseries 09} (2021) 014} [\href{https://arxiv.org/abs/2105.12742}{{\ttfamily 2105.12742}}].

\bibitem{Gliozzi:2017hni}
F.~Gliozzi, A.L.~Guerrieri, A.C.~Petkou and C.~Wen, \emph{{The analytic structure of conformal blocks and the generalized Wilson-Fisher fixed points}}, \href{https://doi.org/10.1007/JHEP04(2017)056}{\emph{JHEP} {\bfseries 04} (2017) 056} [\href{https://arxiv.org/abs/1702.03938}{{\ttfamily 1702.03938}}].

\bibitem{Codello:2017qek}
A.~Codello, M.~Safari, G.P.~Vacca and O.~Zanusso, \emph{{Leading CFT constraints on multi-critical models in d {\ensuremath{>}} 2}}, \href{https://doi.org/10.1007/JHEP04(2017)127}{\emph{JHEP} {\bfseries 04} (2017) 127} [\href{https://arxiv.org/abs/1703.04830}{{\ttfamily 1703.04830}}].

\bibitem{Padayasi:2021sik}
J.~Padayasi, A.~Krishnan, M.A.~Metlitski, I.A.~Gruzberg and M.~Meineri, \emph{{The extraordinary boundary transition in the 3d O(N) model via conformal bootstrap}}, \href{https://doi.org/10.21468/SciPostPhys.12.6.190}{\emph{SciPost Phys.} {\bfseries 12} (2022) 190} [\href{https://arxiv.org/abs/2111.03071}{{\ttfamily 2111.03071}}].

\bibitem{Vermaseren:1998uu}
J.A.M.~Vermaseren, \emph{{Harmonic sums, Mellin transforms and integrals}}, \href{https://doi.org/10.1142/S0217751X99001032}{\emph{Int. J. Mod. Phys. A} {\bfseries 14} (1999) 2037} [\href{https://arxiv.org/abs/hep-ph/9806280}{{\ttfamily hep-ph/9806280}}].

\bibitem{Blumlein:1998if}
J.~Blumlein and S.~Kurth, \emph{{Harmonic sums and Mellin transforms up to two loop order}}, \href{https://doi.org/10.1103/PhysRevD.60.014018}{\emph{Phys. Rev. D} {\bfseries 60} (1999) 014018} [\href{https://arxiv.org/abs/hep-ph/9810241}{{\ttfamily hep-ph/9810241}}].

\bibitem{LenstraLenstraLovasz1982}
A.K.~Lenstra, J.~Lenstra, H.~W. and L.~Lov{\'a}sz, \emph{Factoring polynomials with rational coefficients}, \href{https://doi.org/10.1007/BF01457454}{\emph{Mathematische Annalen} {\bfseries 261} (1982) 515}.

\bibitem{Velizhanin:2012nm}
V.N.~Velizhanin, \emph{{Three loop anomalous dimension of the non-singlet transversity operator in QCD}}, \href{https://doi.org/10.1016/j.nuclphysb.2012.06.010}{\emph{Nucl. Phys. B} {\bfseries 864} (2012) 113} [\href{https://arxiv.org/abs/1203.1022}{{\ttfamily 1203.1022}}].

\bibitem{Velizhanin:2013vla}
V.N.~Velizhanin, \emph{{Twist-2 at five loops: Wrapping corrections without wrapping computations}}, \href{https://doi.org/10.1007/JHEP06(2014)108}{\emph{JHEP} {\bfseries 06} (2014) 108} [\href{https://arxiv.org/abs/1311.6953}{{\ttfamily 1311.6953}}].

\bibitem{Marboe:2014sya}
C.~Marboe, V.~Velizhanin and D.~Volin, \emph{{Six-loop anomalous dimension of twist-two operators in planar $ \mathcal{N}=4 $ SYM theory}}, \href{https://doi.org/10.1007/JHEP07(2015)084}{\emph{JHEP} {\bfseries 07} (2015) 084} [\href{https://arxiv.org/abs/1412.4762}{{\ttfamily 1412.4762}}].

\bibitem{Marboe:2016igj}
C.~Marboe and V.~Velizhanin, \emph{{Twist-2 at seven loops in planar $ \mathcal{N} $ = 4 SYM theory: full result and analytic properties}}, \href{https://doi.org/10.1007/JHEP11(2016)013}{\emph{JHEP} {\bfseries 11} (2016) 013} [\href{https://arxiv.org/abs/1607.06047}{{\ttfamily 1607.06047}}].

\bibitem{Chakraborty:2026efj}
M.~Chakraborty and L.A.~Shumilov, \emph{{Three-loop anomalous dimensions of leading-twist operators in the Gross-Neveu-Yukawa model}},  \href{https://arxiv.org/abs/2609.34323}{{\ttfamily 2609.34323}}.

\bibitem{Fitzpatrick:2012yx}
A.L.~Fitzpatrick, J.~Kaplan, D.~Poland and D.~Simmons-Duffin, \emph{{The Analytic Bootstrap and AdS Superhorizon Locality}}, \href{https://doi.org/10.1007/JHEP12(2013)004}{\emph{JHEP} {\bfseries 12} (2013) 004} [\href{https://arxiv.org/abs/1212.3616}{{\ttfamily 1212.3616}}].

\bibitem{Komargodski:2012ek}
Z.~Komargodski and A.~Zhiboedov, \emph{{Convexity and Liberation at Large Spin}}, \href{https://doi.org/10.1007/JHEP11(2013)140}{\emph{JHEP} {\bfseries 11} (2013) 140} [\href{https://arxiv.org/abs/1212.4103}{{\ttfamily 1212.4103}}].

\bibitem{Dokshitzer:2005bf}
Y.L.~Dokshitzer, G.~Marchesini and G.P.~Salam, \emph{{Revisiting parton evolution and the large-x limit}}, \href{https://doi.org/10.1016/j.physletb.2006.02.023}{\emph{Phys. Lett. B} {\bfseries 634} (2006) 504} [\href{https://arxiv.org/abs/hep-ph/0511302}{{\ttfamily hep-ph/0511302}}].

\bibitem{Basso:2006nk}
B.~Basso and G.P.~Korchemsky, \emph{{Anomalous dimensions of high-spin operators beyond the leading order}}, \href{https://doi.org/10.1016/j.nuclphysb.2007.03.044}{\emph{Nucl. Phys. B} {\bfseries 775} (2007) 1} [\href{https://arxiv.org/abs/hep-th/0612247}{{\ttfamily hep-th/0612247}}].

\bibitem{Manashov:2025kgf}
A.N.~Manashov, S.~Moch and L.A.~Shumilov, \emph{{Anomalous dimensions at small spins}}, \href{https://doi.org/10.1007/JHEP09(2025)106}{\emph{JHEP} {\bfseries 09} (2025) 106} [\href{https://arxiv.org/abs/2506.05132}{{\ttfamily 2506.05132}}].

\bibitem{Alday:2015ota}
L.F.~Alday and A.~Zhiboedov, \emph{{Conformal Bootstrap With Slightly Broken Higher Spin Symmetry}}, \href{https://doi.org/10.1007/JHEP06(2016)091}{\emph{JHEP} {\bfseries 06} (2016) 091} [\href{https://arxiv.org/abs/1506.04659}{{\ttfamily 1506.04659}}].

\bibitem{Costa:2012cb}
M.S.~Costa, V.~Goncalves and J.~Penedones, \emph{{Conformal Regge theory}}, \href{https://doi.org/10.1007/JHEP12(2012)091}{\emph{JHEP} {\bfseries 12} (2012) 091} [\href{https://arxiv.org/abs/1209.4355}{{\ttfamily 1209.4355}}].

\bibitem{Ablinger:2014rba}
J.~Ablinger, \emph{{The package HarmonicSums: Computer Algebra and Analytic aspects of Nested Sums}}, \href{https://doi.org/10.22323/1.211.0019}{\emph{PoS} {\bfseries LL2014} (2014) 019} [\href{https://arxiv.org/abs/1407.6180}{{\ttfamily 1407.6180}}].

\bibitem{Caron-Huot:2020ouj}
S.~Caron-Huot, Y.~Gobeil and Z.~Zahraee, \emph{{The leading trajectory in the 2+1D Ising CFT}}, \href{https://doi.org/10.1007/JHEP02(2023)190}{\emph{JHEP} {\bfseries 02} (2023) 190} [\href{https://arxiv.org/abs/2007.11647}{{\ttfamily 2007.11647}}].

\bibitem{Kompaniets:2017yct}
M.V.~Kompaniets and E.~Panzer, \emph{{Minimally subtracted six loop renormalization of $O(n)$-symmetric $\phi^4$ theory and critical exponents}}, \href{https://doi.org/10.1103/PhysRevD.96.036016}{\emph{Phys. Rev. D} {\bfseries 96} (2017) 036016} [\href{https://arxiv.org/abs/1705.06483}{{\ttfamily 1705.06483}}].

\bibitem{Artico:2026mfc}
D.~Artico and J.~Roosmale~Nepveu, \emph{{Constraints on the $O(n)$ model from a negative number of flavors}},  \href{https://arxiv.org/abs/2608.12481}{{\ttfamily 2608.12481}}.

\bibitem{Pelissetto:2000ek}
A.~Pelissetto and E.~Vicari, \emph{{Critical phenomena and renormalization group theory}}, \href{https://doi.org/10.1016/S0370-1573(02)00219-3}{\emph{Phys. Rept.} {\bfseries 368} (2002) 549} [\href{https://arxiv.org/abs/cond-mat/0012164}{{\ttfamily cond-mat/0012164}}].

\bibitem{Manohar:2018aog}
A.V.~Manohar, \emph{{Introduction to Effective Field Theories}},  \href{https://arxiv.org/abs/1804.05863}{{\ttfamily 1804.05863}}.

\bibitem{Isidori:2023pyp}
G.~Isidori, F.~Wilsch and D.~Wyler, \emph{{The standard model effective field theory at work}}, \href{https://doi.org/10.1103/RevModPhys.96.015006}{\emph{Rev. Mod. Phys.} {\bfseries 96} (2024) 015006} [\href{https://arxiv.org/abs/2303.16922}{{\ttfamily 2303.16922}}].

\bibitem{Brown:2011ik}
F.~Brown, \emph{{On the decomposition of motivic multiple zeta values}},  \href{https://arxiv.org/abs/1102.1310}{{\ttfamily 1102.1310}}.

\bibitem{Brown:2015fyf}
F.~Brown, \emph{{Feynman amplitudes, coaction principle, and cosmic Galois group}}, \href{https://doi.org/10.4310/CNTP.2017.v11.n3.a1}{\emph{Commun. Num. Theor. Phys.} {\bfseries 11} (2017) 453} [\href{https://arxiv.org/abs/1512.06409}{{\ttfamily 1512.06409}}].

\bibitem{Dorigoni:2024oft}
D.~Dorigoni, M.~Doroudiani, J.~Drewitt, M.~Hidding, A.~Kleinschmidt, O.~Schlotterer et~al., \emph{{Non-holomorphic modular forms from zeta generators}}, \href{https://doi.org/10.1007/JHEP10(2024)053}{\emph{JHEP} {\bfseries 10} (2024) 053} [\href{https://arxiv.org/abs/2403.14816}{{\ttfamily 2403.14816}}].

\bibitem{Dorigoni:2024iyt}
D.~Dorigoni, M.~Doroudiani, J.~Drewitt, M.~Hidding, A.~Kleinschmidt, O.~Schlotterer et~al., \emph{{Canonicalizing Zeta Generators: Genus Zero and Genus One}}, \href{https://doi.org/10.1007/s00220-025-05489-x}{\emph{Commun. Math. Phys.} {\bfseries 407} (2026) 12} [\href{https://arxiv.org/abs/2406.05099}{{\ttfamily 2406.05099}}].

\end{thebibliography}\endgroup
\end{document}